# Computational Insights into $Rb_2AgBiBr_6/FASnI_3$ Dual-Absorber Perovskite Solar Cells for Efficient Lead-Free Photovoltaics

Abdullah Saleh, Md Bin Yeamin, Md Tashfiq Bin Kashem[*]

*Department of Electrical and Electronic Engineering, Ahsanullah University of Science and Technology, Dhaka 1208, Bangladesh*

*Corresponding author. E-mail addresses: abdullah.eee@aust.edu (A. Saleh), tashfiq.eee@aust.edu (M. T. B. Kashem)

**ABSTRACT**

The development of efficient lead-free perovskite solar cells remains challenging owing to the limited spectral utilization of inorganic double perovskites and the unfavorable recombination and stability characteristics of tin-based perovskites. Here, a dual-absorber architecture integrating rubidium silver bismuth bromide ($Rb_2AgBiBr_6$) and formamidinium tin iodide ($FASnI_3$) within a common junction is investigated to exploit their complementary optoelectronic properties. A physics-based numerical framework implemented in Silvaco ATLAS and benchmarked against two experimentally demonstrated lead-free perovskite solar cells is employed to elucidate the interplay between optical absorption, carrier transport, and recombination. Incorporating $FASnI_3$ beneath $Rb_2AgBiBr_6$ broadens the spectral response, increasing the short-circuit current density from 10.0 to 30.42 mA $cm^{-2}$ and the power conversion efficiency (PCE) from 9.27% to 26.22%, despite a reduction in photovoltage. Systematic parametric investigations reveal that a thinner $Rb_2AgBiBr_6$ layer combined with a thicker $FASnI_3$ layer and low acceptor concentrations favors efficient carrier collection. Bulk recombination within $FASnI_3$ and interfacial recombination at the $Rb_2AgBiBr_6/FASnI_3$ and $FASnI_3/Cu_2O$ junctions are identified as the dominant recombination-related constraints. Contact energetics, parasitic resistances, and operating temperature further govern voltage and power-extraction losses. With optimized material and device parameters, the proposed architecture achieves a predicted open-circuit voltage of 1.086 V, short-circuit current density of 32.05 mA $cm^{-2}$, fill factor of 85.21%, and PCE of 29.65% under standard operating conditions. Beyond efficiency optimization, this work establishes design guidelines for integrating inorganic double perovskites with tin-based absorbers, identifying critical material and interfacial requirements for experimental realization and opening avenues for combined spectral management and interface engineering in lead-free perovskite photovoltaics.

## 1. Introduction

The growing demand for energy, together with the environmental consequences of fossil fuel consumption, has intensified the development of sustainable energy technologies. Solar photovoltaics (PV) offer a particularly attractive route towards low-carbon electricity generation owing to the abundance of solar energy, scalability of photovoltaic systems, and their increasingly competitive generation costs. Although crystalline silicon continues to dominate the photovoltaic market, considerable research has been devoted to alternative technologies, including CdTe- and $Cu(In,Ga)Se_2$-based thin-film solar cells, organic photovoltaics, dye-sensitized solar cells, and, more recently, metal halide perovskite solar cells. Among these emerging technologies, perovskite solar cells have attracted considerable attention owing to their tunable bandgaps, strong optical absorption, favorable charge-transport properties, and compatibility with relatively low-temperature fabrication processes [1],[2].

Despite substantial progress in photovoltaic materials and device engineering, conventional single-absorber solar cells remain constrained by the trade-off between optical absorption and photovoltage. A narrow-bandgap semiconductor can harvest a larger fraction of the incident solar spectrum but generally delivers a lower open-circuit voltage, whereas a wide-bandgap absorber offers greater voltage potential at the expense of photocurrent. Furthermore, photons with energies below the absorber bandgap remain unabsorbed, while the excess energy of above-bandgap photons is predominantly dissipated through carrier thermalization. These fundamental losses, together with radiative recombination, establish the detailed-balance efficiency limit of conventional single-junction solar cells, as described by Shockley and Queisser [3]. Although multijunction and tandem architectures offer a route towards overcoming this limitation, their implementation introduces additional challenges associated with interconnection layers, current matching in two-terminal configurations, material compatibility, and fabrication complexity [4].

An alternative approach involves integrating two semiconductor absorbers with complementary optoelectronic properties within a single-junction architecture. Unlike conventional tandem solar cells, a dual-absorber single-junction device employs a common pair of charge-selective contacts without requiring an intermediate recombination junction or current matching between independently operating subcells. In a suitably designed structure, the wider-bandgap front absorber preferentially harvests higher-energy photons, while the narrower-bandgap rear absorber extends the spectral response towards longer wavelengths. Beyond complementary absorption, the additional semiconductor heterointerface provides opportunities to engineer the internal band alignment, spatial distribution of photocarrier generation, and carrier-extraction pathways. Recent numerical investigations have demonstrated the potential of dual-absorber architectures based on both conventional inorganic semiconductors and metal halide perovskites [5–9]. Nevertheless, incorporating a second absorber does not necessarily translate into improved photovoltaic performance, as unfavorable band discontinuities and additional interfacial recombination may offset the benefits of enhanced optical absorption. Moreover, since both absorbers contribute to a common terminal voltage, such an architecture does not inherently circumvent the detailed-balance limit of a single-junction device. The effectiveness of a dual-absorber architecture therefore depends not only on the complementary absorption characteristics of the constituent materials but also on their electronic compatibility and the resulting carrier transport and recombination processes.

While lead-based halide perovskites have achieved remarkable photovoltaic performance, concerns regarding lead toxicity and the potential environmental consequences of material degradation have motivated the search for lead-free alternatives [2,10–12]. Among the proposed material families, inorganic halide double perovskites with the general formula $A_2B'B''X_6$ have emerged as promising candidates, in which two divalent $Pb^{2+}$ cations are replaced by a combination of monovalent and trivalent metal cations [13,14]. Silver-bismuth-based double perovskites are of particular interest because of their lead-free composition and the favorable structural and environmental stability demonstrated by representative members of this family. For instance, $Cs_2AgBiBr_6$ has exhibited relatively long carrier recombination lifetimes and encouraging thin-film stability, highlighting the potential of inorganic double perovskites for photovoltaic applications [15],[16],[17]. However, the relatively wide and frequently indirect bandgaps of Ag-Bi-based double perovskites, together with weak near-band-edge absorption, have restricted their photocurrent generation and consequently their performance as standalone photovoltaic absorbers [18,19]. Rather than precluding their photovoltaic applications, these optical limitations motivate their integration as front absorbers in multilayer architectures, where transmitted photons can be harvested by a complementary narrow-bandgap semiconductor.

Within this material family, rubidium silver bismuth bromide ($Rb_2AgBiBr_6$) represents a comparatively less-explored lead-free double perovskite. Substitution of the A-site cation with $Rb^+$ modifies the structural environment of the metal-halide framework, potentially influencing octahedral distortions and the resulting optoelectronic properties [20–22]. Recent first-principles and device-level investigations have identified $Rb_2AgBiBr_6$ as a potential photovoltaic absorber [23,24]. In the present study, $Rb_2AgBiBr_6$ is considered with an electronic bandgap of 1.66 eV [24]. However, the adopted wavelength-dependent optical constants indicate appreciable absorption primarily at photon energies above approximately 2 eV [24], revealing a distinction between the electronic bandgap and the effective optical absorption onset. Such a distinction is particularly important for double perovskites, for which the electronic bandgap alone may not adequately describe the spectral absorption characteristics [18],[25]. Consequently, a substantial fraction of the visible and near-infrared radiation remains available for absorption in an underlying semiconductor. This mismatch between the electronic bandgap and effective optical absorption onset provides a material-specific motivation for integrating $Rb_2AgBiBr_6$ with a complementary narrow-bandgap absorber.

Formamidinium tin iodide ($FASnI_3$: $HC(NH_2)_2SnI_3$) is selected as the rear absorber owing to its relatively narrow direct bandgap, strong optical absorption, and favorable charge-transport characteristics [26,27]. Its adopted electronic bandgap of 1.40 eV corresponds to a nominal absorption-edge wavelength of approximately 886 nm [28], making $FASnI_3$ particularly attractive for harvesting lower-energy photons transmitted through $Rb_2AgBiBr_6$. Tin-based halide perovskites have received considerable attention as alternatives to their lead-based counterparts because of their promising optoelectronic properties and the successful demonstration of photovoltaic devices based on these materials [29–31]. However, the practical implementation of $FASnI_3$ remains hindered by its susceptibility to oxidation, particularly the conversion of $Sn^{2+}$ to $Sn^{4+}$, and the associated formation of electrically active defects and unintended p-type self-doping [27,32,33]. Excessive background hole concentrations and defect-mediated recombination can substantially impair carrier lifetimes, charge collection, and photovoltage. Furthermore, oxidation-related degradation pathways, including the formation of $SnI_4$, represent a major obstacle to the long-term operational stability of tin-based perovskite solar cells [34–36]. These limitations underscore the importance of understanding how the favorable optical properties of $FASnI_3$ can be exploited while minimizing carrier losses associated with bulk and interfacial defects.

The complementary optical and electronic characteristics of $Rb_2AgBiBr_6$ and $FASnI_3$ provide the primary motivation for their integration within a common-junction architecture. Positioning the inorganic double perovskite ahead of $FASnI_3$ could reduce the exposure of the latter to ultraviolet and higher-energy visible photons while retaining the possibility of converting a portion of this radiation into useful photocurrent. Previous experimental investigations have demonstrated the detrimental influence of ultraviolet irradiation on perovskite solar cells and the potential benefits of optical shielding and interfacial modification [37,38]. Moreover, heterogeneous absorber engineering has been shown to improve the photovoltaic performance and operational stability of $FASnI_3$-based devices [30]. Although the potential optical protection and associated stability benefits of the proposed architecture remain to be experimentally established, its immediate scientific interest lies in the coupled optical and electrical response of the two absorbers. Introducing $Rb_2AgBiBr_6$ between the electron-transport layer and $FASnI_3$ alters the spatial distribution of photogeneration and introduces a distinct semiconductor heterointerface through which photogenerated carriers must be transported. Understanding the competition between enhanced photon harvesting and additional carrier-transport and recombination losses is therefore essential for assessing the effectiveness of this material combination. Despite recent computational investigations of $Rb_2AgBiBr_6$-based photovoltaic devices [23,24], to the best of our knowledge, its integration with a complementary absorber within a single-junction architecture has not yet been investigated. In particular, the optoelectronic interplay between $Rb_2AgBiBr_6$ and $FASnI_3$ and the physical mechanisms governing their combined photovoltaic response remain unexplored.

Technology computer-aided design (TCAD) provides a useful framework for investigating such multilayer photovoltaic devices by coupling optical generation with the underlying semiconductor transport and recombination processes. Among the available device simulation platforms [39] , Silvaco ATLAS offers considerable flexibility in defining multilayer semiconductor heterostructures, material-specific physical parameters, contact boundary conditions, and recombination models within a self-consistent numerical framework [40],[41],[42]. Its optical modelling capabilities allow wavelength-dependent complex refractive indices to be incorporated for the individual constituent layers, enabling the evaluation of optical reflection, transmission, parasitic absorption, and spatially resolved photocarrier generation. This capability is particularly valuable for the proposed $Rb_2AgBiBr_6/FASnI_3$ heterostructure, where the effective optical absorption onset of the front absorber differs substantially from its assigned electronic bandgap. Furthermore, the self-consistent solution of Poisson's equation and the electron and hole continuity equations allows the optical generation profile to be related to the internal electrostatic potential, carrier distributions, transport, and recombination processes. By linking spatially resolved optical and electrical quantities with terminal photovoltaic characteristics, this framework enables a detailed examination of how enhanced spectral absorption translates into useful photocurrent and how carrier-transport and recombination losses constrain the resulting device performance.

Motivated by these considerations, the present work proposes and systematically investigates a lead-free dual-absorber single-junction solar cell comprising an ITO/$SnO_2$/$Rb_2AgBiBr_6$/$FASnI_3$/$Cu_2O$/metal architecture using the Silvaco ATLAS TCAD platform. $SnO_2$ and $Cu_2O$ are employed as inorganic electron- and hole-selective layers, respectively, based on their established applicability in perovskite photovoltaics and favorable band alignment with the adjacent absorbers [43–46]. The numerical methodology is benchmarked against experimentally reported $Cs_2AgBiBr_6$- and $FASnI_3$-based photovoltaic devices [17,30]. The novelty of this work lies in the integration of the relatively unexplored $Rb_2AgBiBr_6$ double perovskite with $FASnI_3$ and the systematic investigation of the optoelectronic interplay governing their combined photovoltaic response. Rather than focusing exclusively on maximizing power conversion efficiency, this study seeks to establish the physical factors governing the performance of the proposed heterostructure. Comparative investigations of single- and dual-absorber configurations are conducted through illuminated current-voltage characteristics, external quantum efficiency, and spatially resolved photogeneration and recombination profiles to identify the respective roles of the two absorbers and the trade-off between photocurrent enhancement and photovoltage. The coupled influences of absorber thickness and doping concentration are subsequently examined, together with the properties of the charge-selective layers, bulk and interfacial recombination, rear-contact work function, parasitic resistances, and operating temperature. Particular emphasis is placed on identifying the material and interfacial parameters that impose the most significant constraints on carrier collection and photovoltaic performance. By connecting material-specific optoelectronic properties with device-level photovoltaic behavior, this work provides a physical basis for assessing the suitability of $Rb_2AgBiBr_6$/$FASnI_3$ heterostructures and establishes design guidelines for integrating inorganic double perovskites with tin-based absorbers in future lead-free photovoltaic technologies.

## 2. Device structure and material parameters

Fig. 1(a) illustrates the schematic architecture of the proposed lead-free $Rb_2AgBiBr_6$/$FASnI_3$ dual-absorber solar cell, comprising indium tin oxide (ITO), tin oxide ($SnO_2$), $Rb_2AgBiBr_6$, $FASnI_3$, cuprous oxide ($Cu_2O$), and a platinum (Pt) rear electrode. ITO serves as the transparent conducting electrode, while $SnO_2$ and $Cu_2O$ function as the electron-transport layer (ETL) and hole-transport layer (HTL), respectively. The wider-bandgap $Rb_2AgBiBr_6$ is positioned as the front absorber, followed by the relatively narrow-bandgap $FASnI_3$ as the rear absorber. Both absorbers are incorporated within a common-junction architecture, allowing photogenerated electrons and holes to be selectively extracted through $SnO_2$ and $Cu_2O$, respectively.

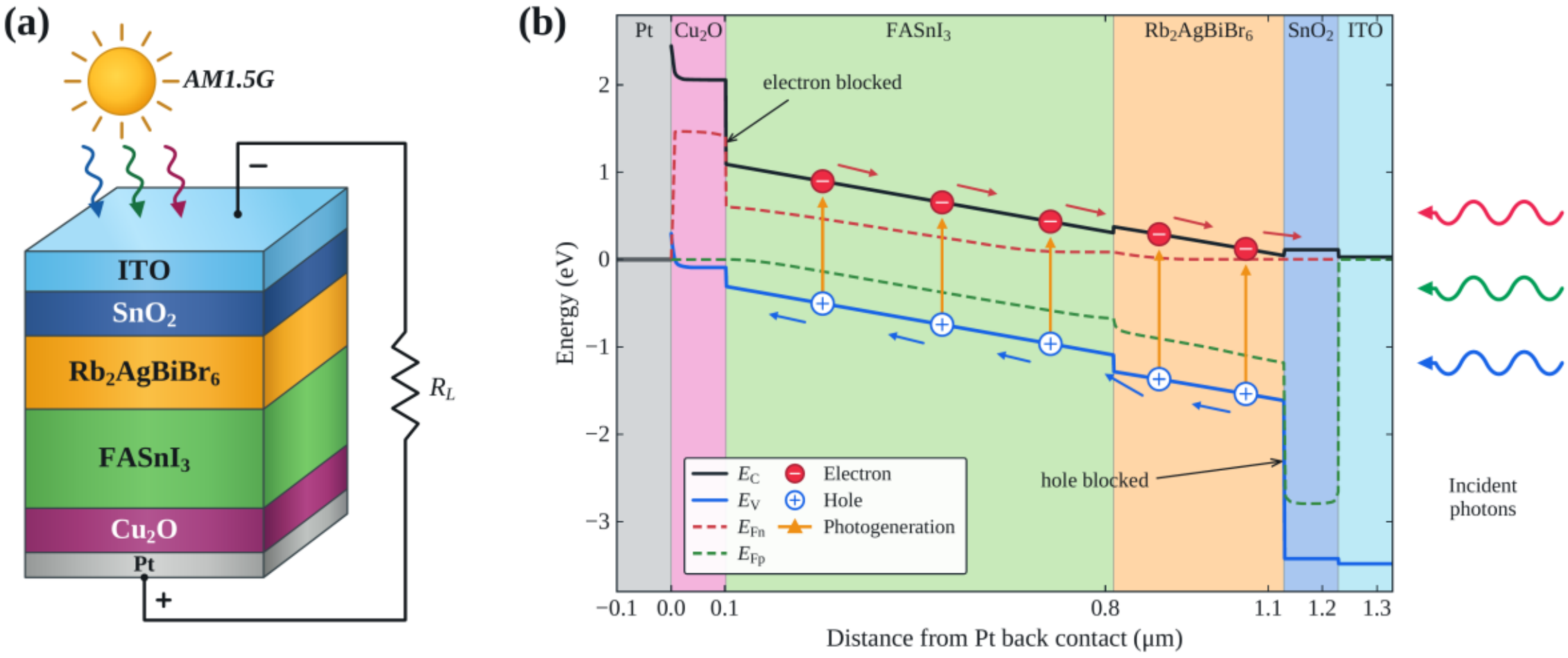

**Fig. 1.** (a) Schematic illustration of the proposed $Rb_2AgBiBr_6/FASnI_3$ dual-absorber solar cell and (b) corresponding simulated energy-band diagram under short-circuit condition illustrating the band alignment, photogeneration, and selective charge-carrier transport pathways.

Fig. 1(b) illustrates the energy-band alignment and the intended charge-carrier transport pathways within the proposed heterostructure. Based on the adopted electron affinities and bandgaps, the $Rb_2AgBiBr_6/FASnI_3$ heterointerface exhibits a relatively small conduction-band offset of 0.07 eV, which is favorable for electron transfer between the absorber layers. Furthermore, the relatively large valence-band offset at the $SnO_2/Rb_2AgBiBr_6$ interface (1.84 eV) and conduction-band offset at the $FASnI_3/Cu_2O$ interface (0.97 eV) provide energetic barriers against undesired hole and electron transport, respectively. The corresponding band alignment is therefore intended to promote selective carrier extraction while suppressing minority-carrier leakage at the charge-selective interfaces [45].

The electronic and physical parameters adopted for the constituent layers are summarized in Table 1, including the layer thicknesses, bandgaps, electron affinities, relative permittivities, effective densities of states, carrier mobilities, and doping concentrations. These parameters were selected based on the available literature and the adopted numerical material descriptions. The intrinsic material parameters (bandgap, electron affinity, relative dielectric permittivity, effective density of states in the conduction and valence bands, electron and hole mobility) were adopted from the cited references and kept fixed throughout this work, whereas the layer thicknesses, doping concentrations and defect densities were treated as device-design variables. Tables 1 and 2 list their baseline values, from which they were varied in the parametric investigations of Section 4. The reference bulk defect densities and effective interfacial recombination settings are presented separately in Table 2. These parameters establish the initial device configuration for the subsequent parametric investigations.

To account for the wavelength-dependent optical response of the constituent materials, the refractive index (n) and extinction coefficient (k) spectra of $SnO_2$ [47], $Rb_2AgBiBr_6$ [24], $FASnI_3$ [28], and $Cu_2O$ [48] are incorporated into the optical simulation, as shown in Fig. 2. While the refractive index governs light propagation and reflection at material interfaces, the extinction coefficient determines the attenuation of light within the respective layers. Incorporating these optical constants enables the spatially and spectrally resolved evaluation of photogeneration within the dual-absorber architecture, accounting for the optical response of both the absorbing and charge-selective layers. The above material and optical parameters constitute the basis of the numerical device model, whose governing equations, physical models, and experimental benchmarking are described in the following section.

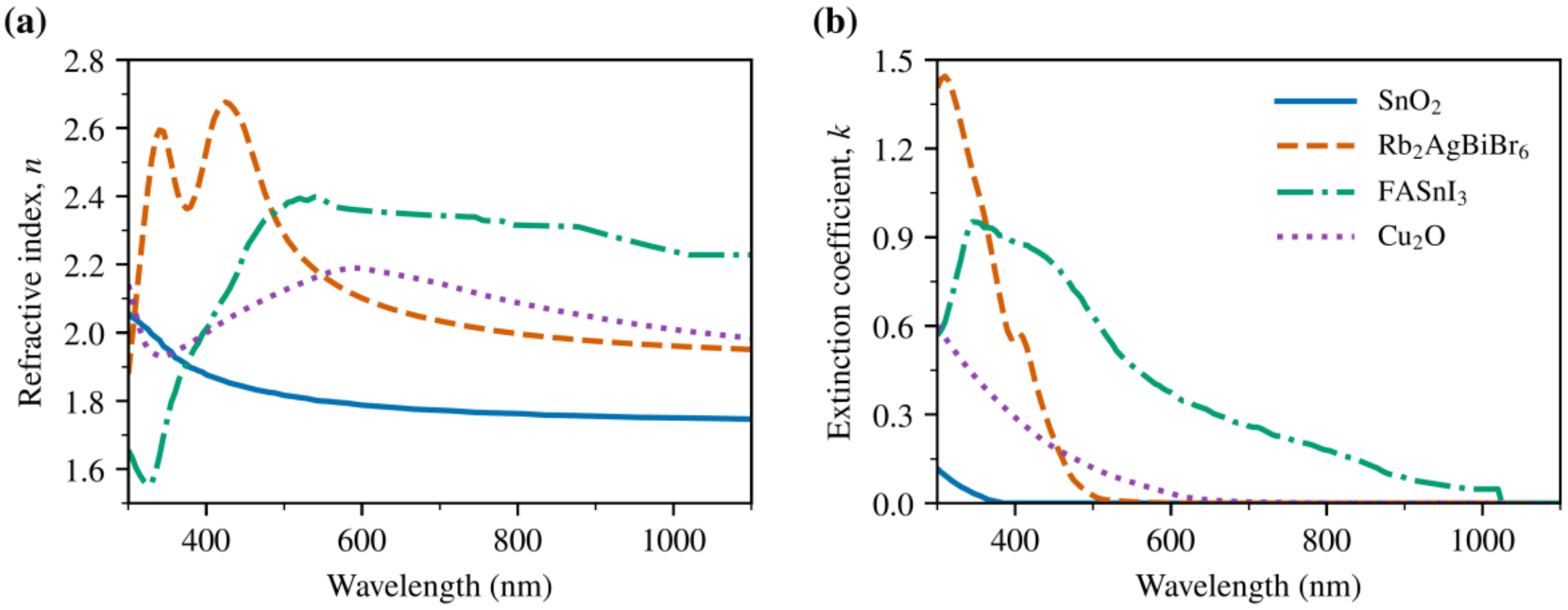

**Fig. 2.** Wavelength-dependent (a) refractive index (n) and (b) extinction coefficient (k) of $SnO_2$, $Rb_2AgBiBr_6$, $FASnI_3$, and $Cu_2O$ adopted in the optical simulation.

**Table 1**
Input parameters of the materials: band gap ($E_g$), electron affinity ($\chi$), relative dielectric permittivity ($\varepsilon_r$), effective density of states in the conduction band ($N_C$), effective density of states in the valence band ($N_V$), electron mobility ($\mu_n$), and hole mobility ($\mu_p$).

| **Parameter** | **ITO** | $\mathbf{SnO_2}$ | $\mathbf{Rb_2AgBiBr_6}$ | $\mathbf{FASnI_3}$ | $\mathbf{Cu_2O}$ |
| --- | --- | --- | --- | --- | --- |
| Thickness (nm) | 100 | 100 | 300 | 700 | 100 |
| $E_g$ (eV) | 3.50 | 3.60 | 1.66 | 1.40 | 2.17 |
| $\chi$ (eV) | 4.000 | 4.000 | 4.100 | 4.170 | 3.200 |
| $\varepsilon_r$ | 9.0 | 9.0 | 9.0 | 8.2 | 7.11 |
| $N_C$ ($cm^{-3}$) | $2.20 \times 10^{18}$ | $2.00 \times 10^{20}$ | $1.30 \times 10^{16}$ | $1.00 \times 10^{18}$ | $2.02 \times 10^{17}$ |
| $N_V$ ($cm^{-3}$) | $1.80 \times 10^{19}$ | $1.00 \times 10^{20}$ | $1.00 \times 10^{19}$ | $1.00 \times 10^{18}$ | $1.10 \times 10^{19}$ |
| $\mu_n$ ($cm^2\ V^{-1}\ s^{-1}$) | 20 | 20 | 118.1 | 22 | 200 |
| $\mu_p$ ($cm^2\ V^{-1}\ s^{-1}$) | 10 | 10 | 0.49 | 22 | 80 |
| Doping type | $n$ | $n$ | $p$ | $p$ | $p$ |
| Doping ($cm^{-3}$) (Variable) | $1.00 \times 10^{18}$ | $3.00 \times 10^{18}$ | $1.00 \times 10^{14}$ | $1.00 \times 10^{14}$ | $3.388 \times 10^{17}$ |
| Reference (material parameters) | [49] | [50] | [24] | [26,28] | [6] |

**Table 2**
Input parameters for bulk and interface defects.

| **Parameters** | $\mathbf{Rb_2AgBiBr_6}$ **(bulk)** | $\mathbf{FASnI_3}$ **(bulk)** | $\mathbf{SnO_2/Rb_2AgBiBr_6}$ **interface** | $\mathbf{Rb_2AgBiBr_6/FASnI_3}$ **interface** | $\mathbf{FASnI_3/Cu_2O}$ **interface** |
| --- | --- | --- | --- | --- | --- |
| Defect type | Neutral | Neutral | Neutral | Neutral | Neutral |
| Electron capture cross section ($cm^2$) | $10^{-15}$ | $10^{-15}$ | $10^{-15}$ | $10^{-15}$ | $10^{-15}$ |
| Hole capture cross section ($cm^2$) | $10^{-15}$ | $10^{-15}$ | $10^{-15}$ | $10^{-15}$ | $10^{-15}$ |
| Thermal velocity ($cm\ s^{-1}$) | $10^7$ | $10^7$ | $10^7$ | $10^7$ | $10^7$ |
| Energetic distribution | Single | Single | Single | Single | Single |
| Reference for defect energy level | Intrinsic level ($E_i$) | Intrinsic level ($E_i$) | Intrinsic level ($E_i$) | Intrinsic level ($E_i$) | Intrinsic level ($E_i$) |
| Energy with respect to reference (eV) | 0 | 0 | 0 | 0 | 0 |
| Total density range investigated (bulk: $cm^{-3}$; interface: $cm^{-2}$) | $10^{12}$–$10^{17}$ | $10^{12}$–$10^{17}$ | $10^4$–$10^{20}$ | $10^4$–$10^{20}$ | $10^4$–$10^{20}$ |
| Carrier lifetime, $\tau_n = \tau_p$ (s) | $3.0 \times 10^{-10}$ | $1.2 \times 10^{-6}$ | $7.5 \times 10^{-7}$ | $7.5 \times 10^{-7}$ | $7.5 \times 10^{-7}$ |

## 3. Simulation framework

### *3.1. Methodology*

The optoelectronic characteristics of the proposed $Rb_2AgBiBr_6/FASnI_3$ dual-absorber solar cell were investigated using the Silvaco ATLAS TCAD platform, which self-consistently solves Poisson’s equation and the electron and hole continuity equations within a drift-diffusion framework [51]. The device was constructed on a two-dimensional rectangular mesh with a lateral width of 10 µm. Spatially uniform doping and illumination were considered along the lateral direction, such that carrier transport predominantly occurs along the device depth. A non-uniform mesh with finer discretization near the heterointerfaces and regions of pronounced photogeneration was employed to adequately resolve spatial variations in electrostatic potential, carrier concentrations, and recombination rates. Fig. 3 illustrates the overall simulation workflow adopted in this study.

The electrostatic potential ($\psi$) within the device is governed by Poisson’s equation:

$$\nabla \cdot (\varepsilon \nabla \psi) = -q(p - n + N_{\mathrm{D}}^{+} - N_{\mathrm{A}}^{-}) \pm \rho_{\mathrm{t}} \tag{1}$$

where $\varepsilon$ is the permittivity, $q$ is the elementary charge, $n$ and $p$ are the electron and hole concentrations, respectively, $N_{\mathrm{D}}^{+}$ and $N_{\mathrm{A}}^{-}$ denote the ionized donor and acceptor concentrations, and $\rho_{\mathrm{t}}$ represents the net trapped-charge density.

Carrier transport is described by the drift-diffusion equations:

$$J_{\mathrm{n}} = q\mu_{\mathrm{n}} n E + q D_{\mathrm{n}} \nabla n \tag{2}$$

$$J_{\mathrm{p}} = q\mu_{\mathrm{p}} p E - q D_{\mathrm{p}} \nabla p \tag{3}$$

where $J_{\mathrm{n}}$ and $J_{\mathrm{p}}$ are the electron and hole current densities, $\mu_{\mathrm{n}}$ and $\mu_{\mathrm{p}}$ are the corresponding carrier mobilities, $D_{\mathrm{n}}$ and $D_{\mathrm{p}}$ are the diffusion coefficients, and $E$ is the electric field. Under steady-state conditions, the electron and hole continuity equations are expressed as

$$\nabla \cdot J_{\mathrm{n}} = q(R - G) \tag{4}$$

$$\nabla \cdot J_{\mathrm{p}} = q(G - R) \tag{5}$$

where $G$ and $R$ represent the local carrier-generation and recombination rates, respectively. The governing equations were discretized using the Scharfetter-Gummel scheme [52], while Gummel and Newton iterative methods were employed to obtain self-consistent numerical solutions [39]. To account for the relevant carrier-transport and recombination mechanisms, appropriate physical models were incorporated into the simulation, as summarized in Table 3. Fermi-Dirac statistics were employed to describe carrier populations over a broad range of doping concentrations. Doping-dependent bandgap narrowing was considered using the Slotboom-de Graaff formulation [53]. Carrier recombination was described through Shockley-Read-Hall (SRH), radiative, and Auger mechanisms [51,54,55], while trap-assisted tunnelling was incorporated to account for electric-field-assisted carrier transitions through localized defect states [56,57].

The SRH recombination mechanism is particularly relevant to the defect-sensitivity analysis undertaken in this study. For a midgap recombination center, the SRH recombination rate is expressed as [54,55]

$$R_{\mathrm{SRH}} = \frac{np - n_{\mathrm{i}}^{2}}{\tau_{\mathrm{p}}(n + n_1) + \tau_{\mathrm{n}}(p + p_1)} \tag{6}$$

**Table 3**
Physical models employed in the Silvaco ATLAS simulation of the present work [51].

| ATLAS model | Physical mechanism | Relevance to the proposed device |
| --- | --- | --- |
| FERMI | Fermi-Dirac carrier statistics | Describes carrier populations, particularly in heavily doped regions where the Boltzmann approximation may become inadequate. |
| BGN | Bandgap narrowing | Accounts for doping-induced bandgap reduction and its influence on carrier concentrations and recombination. |
| TRAP.TUNNEL | Trap-assisted tunnelling | Incorporates electric-field-assisted carrier tunnelling through localized defect states. |
| SRH | Shockley-Read-Hall recombination | Describes defect-mediated non-radiative recombination. |
| OPTR | Radiative recombination | Accounts for radiative electron-hole recombination through photon emission. |
| AUGER | Auger recombination | Describes non-radiative recombination involving energy transfer to a third carrier, particularly at elevated carrier concentrations. |

$$n_1 = n_{\mathrm{i}}\exp(\frac{E_{\mathrm{t}} - E_{\mathrm{i}}}{k_{\mathrm{B}}T}), \; p_1 = n_{\mathrm{i}}\exp(\frac{E_{\mathrm{i}} - E_{\mathrm{t}}}{k_{\mathrm{B}}T}) \tag{7}$$

where $n_{\mathrm{i}}$ is the intrinsic carrier concentration, $\tau_{\mathrm{n}}$ and $\tau_{\mathrm{p}}$ are the electron and hole recombination lifetimes, respectively, $E_{\mathrm{t}}$ is the defect energy level, $E_{\mathrm{i}}$ is the intrinsic energy level, $k_{\mathrm{B}}$ is the Boltzmann constant and T is the temperature. The effective carrier lifetimes are related to the bulk defect concentration ($N_{\mathrm{t}}$) through

$$\tau_{\mathrm{n,p}} = \frac{1}{\sigma_{\mathrm{n,p}} v_{\mathrm{th,n,p}} N_{\mathrm{t}}} \tag{8}$$

where $\sigma_{\mathrm{n,p}}$ and $v_{\mathrm{th,n,p}}$ denote the corresponding carrier-capture cross sections and thermal velocities, respectively and the subscripts n and p indicate n-type and p-type doped materials respectively. Interface-related recombination was investigated through effective SRH recombination parameters, enabling a comparative assessment of the recombination sensitivity of the constituent heterointerfaces [58,59]. The nominal interface-defect densities therefore represent effective numerical recombination settings rather than experimentally calibrated sheet-trap concentrations.

Optical modelling was performed using wavelength-dependent complex refractive-index data for the constituent materials, thereby accounting for their individual spectral absorption characteristics. The complex refractive index is expressed as $\tilde{n}(\lambda) = n(\lambda) + j\kappa(\lambda)$, where $n$ and $\kappa$ are the refractive index and extinction coefficient, respectively. The wavelength-dependent absorption coefficient is consequently given by

$$\alpha(\lambda) = \frac{4\pi\kappa(\lambda)}{\lambda} \tag{9}$$

The device was illuminated from the ITO side at normal incidence under the standard AM1.5G solar spectrum [60], with an incident power density of 100 mW $cm^{-2}$ and a reference operating temperature of 300 K. Spectral photogeneration was incorporated into the carrier continuity equations to establish the coupling between optical absorption, carrier transport, and recombination. Quantum-efficiency characteristics were subsequently evaluated through wavelength-dependent simulations.

The photovoltaic performance parameters, namely the open-circuit voltage ($V_{\mathrm{OC}}$), short-circuit current density ($J_{\mathrm{SC}}$), fill factor (FF), and power conversion efficiency (PCE), were extracted from the illuminated current density–voltage (J–V) characteristics using the following relationships [61]:

$$J(V = V_{\mathrm{OC}}) = 0 \tag{10}$$

$$J_{\mathrm{SC}} = |J(V = 0)| \tag{11}$$

$$\mathrm{FF} = \frac{V_{\mathrm{mp}} J_{\mathrm{mp}}}{V_{\mathrm{OC}} J_{\mathrm{SC}}} \tag{12}$$

$$\mathrm{PCE}(\%) = \frac{V_{\mathrm{OC}} J_{\mathrm{SC}} \mathrm{FF}}{P_{\mathrm{in}}} \times 100 \tag{13}$$

where $V_{\mathrm{mp}}$ and $J_{\mathrm{mp}}$ are the voltage and current density magnitude at the maximum power point, respectively, and $P_{\mathrm{in}}$ is the incident optical power density.

The spectral response was further characterized in terms of external quantum efficiency (EQE), and internal quantum efficiency (IQE), defined as

$$\mathrm{EQE}(\lambda) = \frac{\Phi_{\mathrm{col}}(\lambda)}{\Phi_{\mathrm{inc}}(\lambda)} \tag{14}$$

$$\mathrm{IQE}(\lambda) = \frac{\Phi_{\mathrm{col}}(\lambda)}{\Phi_{\mathrm{abs}}(\lambda)} \tag{15}$$

where $\Phi_{\mathrm{col}}$, $\Phi_{\mathrm{inc}}$, and $\Phi_{\mathrm{abs}}$ represent the collected carrier flux, incident photon flux, and absorbed photon flux, respectively. These spectral quantities, together with the spatial photon-absorption profiles, facilitate the assessment of optical absorption and photogenerated carrier collection.

Finally, systematic parametric investigations were conducted to explore the individual and coupled influences of absorber thicknesses, doping concentrations, charge-transport-layer properties, bulk and interfacial recombination, rear-electrode work function, parasitic resistances, and operating temperature. During each investigation, the parameters not under consideration were maintained at their respective reference values. This approach enables the identification of dominant performance-governing mechanisms and favourable design regimes, providing the basis for subsequent device optimization and performance benchmarking.

### *3.2. Experimental becnhmarking of the simulation model*

Prior to investigating the proposed dual-absorber architecture, the Silvaco ATLAS simulation framework was benchmarked against experimentally demonstrated lead-free perovskite solar cells. In the absence of an experimentally reported $Rb_2AgBiBr_6$-based photovoltaic device, to the best of our knowledge, two experimental reference architectures were selected to represent the respective absorber families considered in this work. The first is the hydrogenated $Cs_2AgBiBr_6$ cell reported by Zhang et al. [17], which serves as a representative inorganic double-perovskite photovoltaic device. The material belongs to the same $A_2AgBiBr_6$ double-perovskite family as the proposed front absorber and exhibits a bandgap of 1.64 eV, comparable to the value of 1.66 eV adopted for $Rb_2AgBiBr_6$ in this work. The second is the gradient $FASnI_3$ cell reported by Wu et al. [30], an inverted ITO/PEDOT:PSS/$FASnI_3$/$C_{60}$/BCP/Ag device selected to assess the ability of the simulation framework to reproduce the photovoltaic response of the rear absorber material. In both cases, the layer sequence, thicknesses, bandgaps, and band-edge positions were taken from the original papers and kept fixed. Parameters for which experimentally determined values were unavailable were calibrated to reproduce the reported photovoltaic characteristics. These included the bulk and interface carrier lifetimes, effective densities of states of the absorbers, near-band-edge extinction coefficients (adjusted against the reported quantum efficiency), and lumped series and shunt resistances accounting for additional resistive and leakage losses not explicitly resolved in the device model.

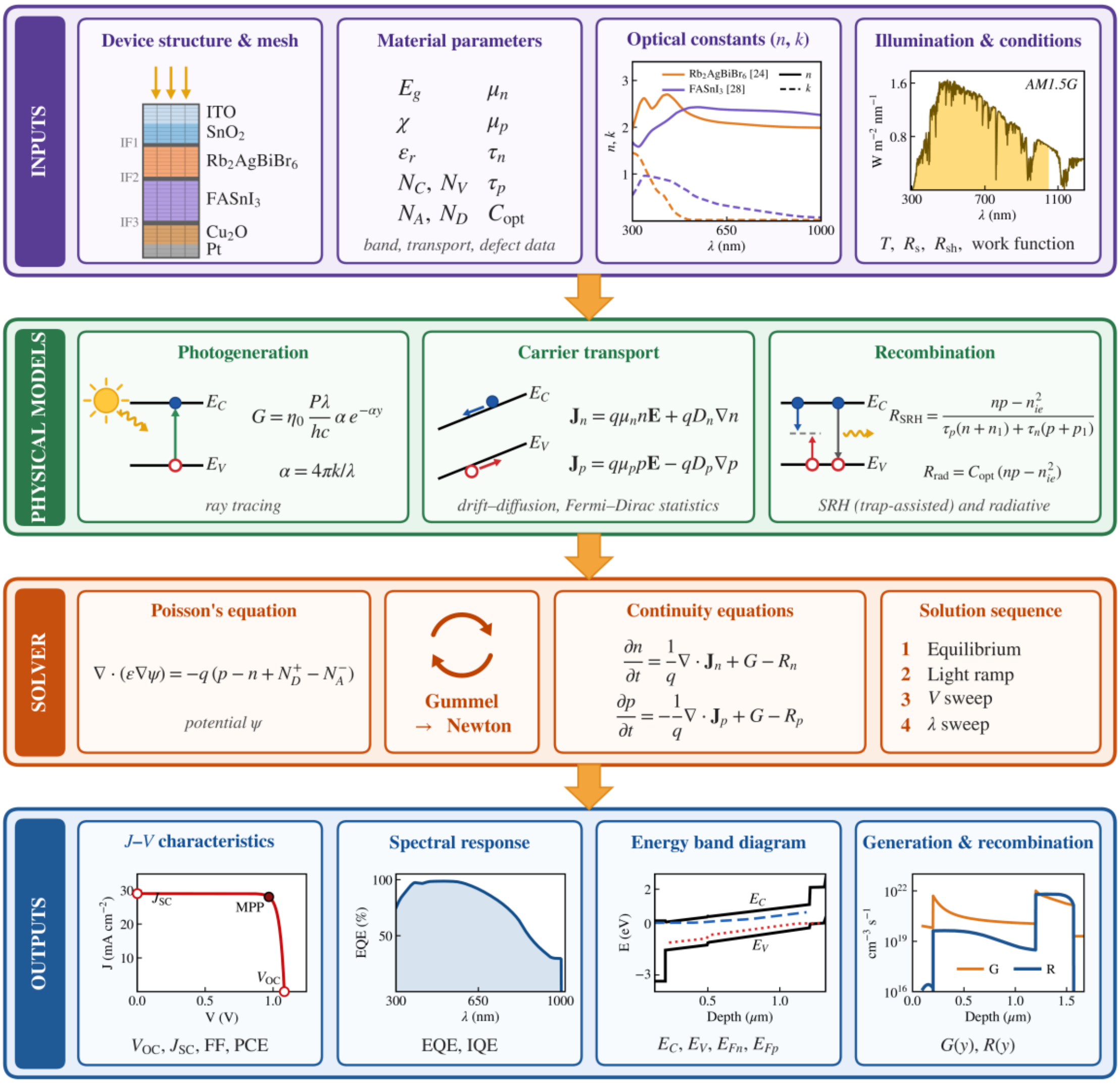

**Fig. 3.** Schematic representation of the Silvaco ATLAS-based optoelectronic simulation workflow adopted in this work.

Fig. 4 compares the simulated and measured J–V curves. For both reference devices, the simulated characteristics exhibit close agreement with the experimental data across the investigated voltage range, including the short-circuit and open-circuit conditions and the transition around the maximum power point. Reproducing the overall shape of the illuminated J–V characteristics provides a more comprehensive assessment of the simulation framework than matching the individual photovoltaic parameters alone, as it additionally reflects the voltage-dependent interplay between carrier transport, recombination, and resistive losses. As summarized in Table 4, the relative deviations in $V_{OC}$, $J_{SC}$, FF, and PCE remain below 1.2% for the hydrogenated $Cs_2AgBiBr_6$ device and within 0.3% for the gradient $FASnI_3$ device. The close agreement obtained for two distinct absorber materials and charge-selective layer configurations using a consistent set of physical models supports the applicability of the adopted simulation framework to lead-free perovskite photovoltaic architectures. These results provide a physically grounded basis for the subsequent investigation of the proposed $Rb_2AgBiBr_6/FASnI_3$ dual-absorber solar cell.

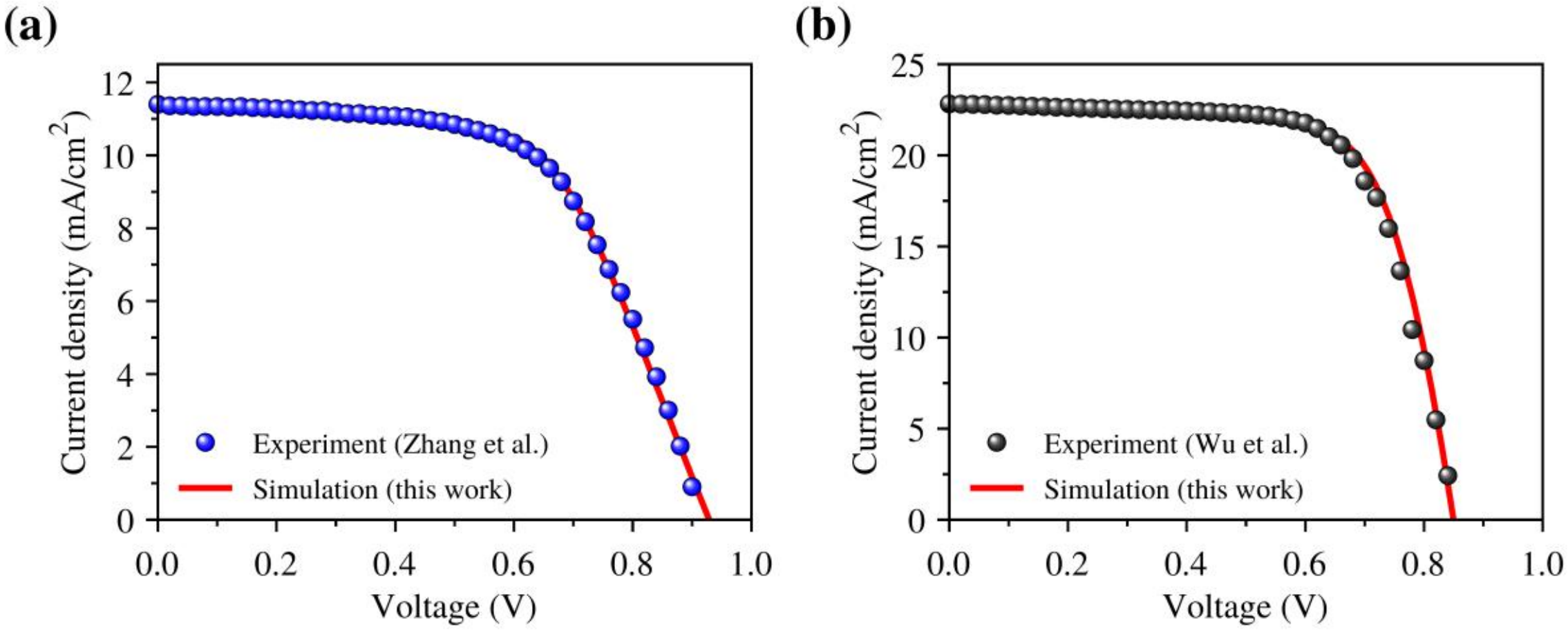

**Fig. 4.** Comparison of experimental (symbols) and simulated (solid lines) current density–voltage (J–V) characteristics under AM1.5G illumination for (a) the hydrogenated $Cs_2AgBiBr_6$ solar cell reported by Zhang et al. [17] and (b) the gradient $FASnI_3$ solar cell reported by Wu et al. [30].

**Table 4**
Comparison of experimentally reported and simulated photovoltaic parameters for the two reference solar cells, together with their relative deviations.

| Device | Case | $V_{OC}$ (V) | $J_{SC}$ (mA cm$^{-2}$) | FF (%) | PCE (%) |
| --- | --- | --- | --- | --- | --- |
| | Experiment | 0.920 | 11.40 | 60.93 | 6.37 |
| $Cs_2AgBiBr_6$ (Zhang et al. [17]) | Simulation | 0.929 | 11.51 | 60.23 | 6.44 |
| | Deviation | +1.0% | +1.0% | −1.1% | +1.1% |
| | Experiment | 0.850 | 22.74 | 71.5 | 13.82 |
| $FASnI_3$ (Wu et al. [30]) | Simulation | 0.850 | 22.68 | 71.6 | 13.79 |
| | Deviation | 0.0% | −0.3% | +0.1% | −0.2% |

# 4. Results and discussion

## *4.1. Single versus dual-absorber solar cell*

To assess the contribution of $FASnI_3$ to the photovoltaic response, the dual-absorber device was compared with a reference cell containing only $Rb_2AgBiBr_6$. Both configurations employ a 1.0 µm $Rb_2AgBiBr_6$ layer, whereas the dual-absorber device incorporates an additional 0.4 µm $FASnI_3$ layer. These thicknesses differ from the 300 nm/700 nm baseline in Table 1. In addition, the bulk defect densities of $Rb_2AgBiBr_6$ and $FASnI_3$ in this comparison were set to $1.0×10^{14}$ and $1.33×10^{14}$ cm$^{-3}$, respectively, instead of the reference values in Table 2. As shown in Fig. 5(a), incorporation of $FASnI_3$ increases $J_{SC}$ from ~ 10.0 to 30.42 mA cm$^{-2}$, while $V_{OC}$ decreases from ~ 1.40 to 1.09 V. The addition of $FASnI_3$ also increases the FF from 66.87% to 79.21%, reflecting the more favorable shape of the illuminated J–V characteristics. The substantial enhancement in $J_{SC}$, together with the improvement in FF, outweighs the reduction in $V_{OC}$, resulting in a nearly 2.83-fold increase in PCE from 9.27% to 26.22%.

Although the electronic bandgap of $Rb_2AgBiBr_6$ is 1.66 eV [24], the optical constants indicate appreciable absorption predominantly above 2 eV ($λ < 620$ nm). A separation between the fundamental bandgap and strong optical absorption is consistent with the weak near-edge transitions reported for related silver-bismuth double perovskites [18,19]. Consequently, photons weakly absorbed by $Rb_2AgBiBr_6$ can reach the underlying $FASnI_3$ layer. Fig. 5(b) shows that the EQE spectra nearly coincide below ~ 450 nm, reaching about 95–98% near 400–450 nm. Beyond this region, the single-absorber EQE falls sharply, approaching 10–12% before terminating near 830 nm, whereas the dual-absorber response remains substantially higher and extends to ~ 1020 nm. This extended response reflects the sub-bandgap absorption retained in the adopted $FASnI_3$ optical constants, which is well documented for tin halide perovskites: tin vacancies and partial $Sn^{2+}$ oxidation introduce shallow acceptor states and a large density of background holes, giving measurable absorption several hundred meV below the band edge [62,63].

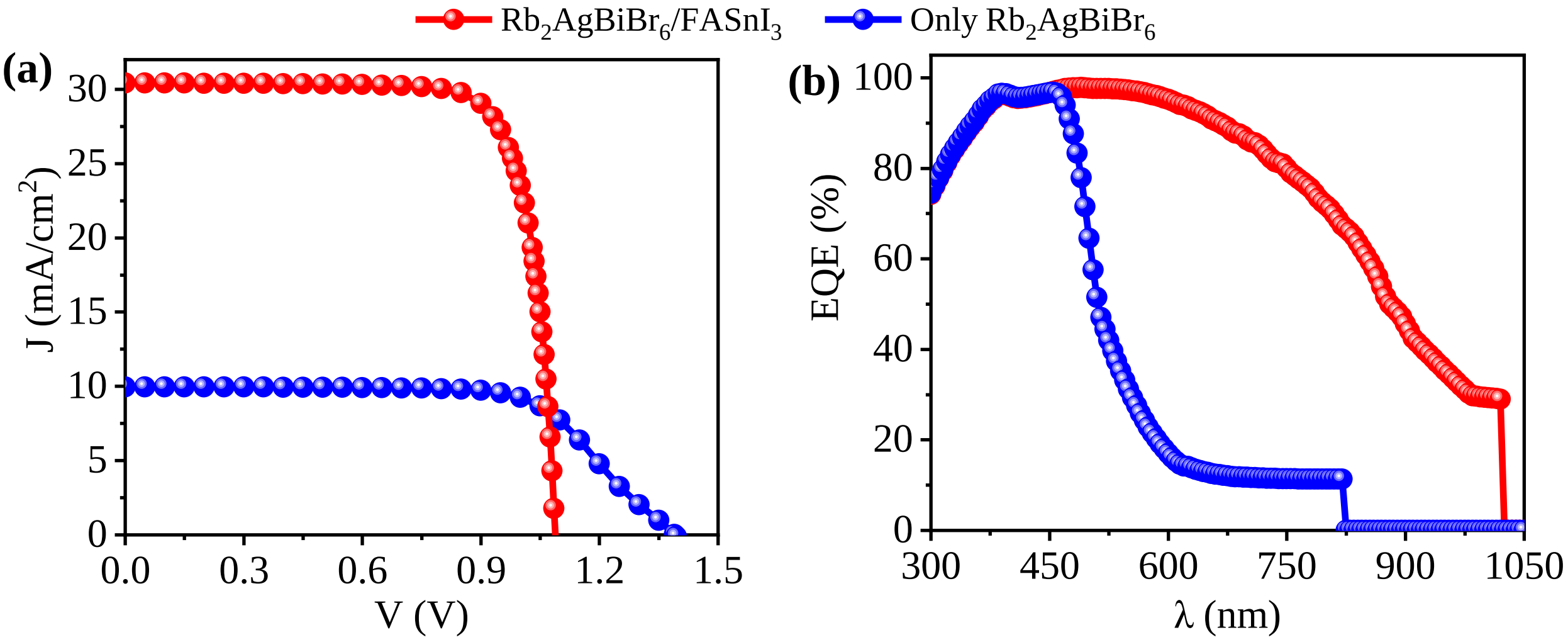

**Fig. 5.** (a) Illuminated J–V characteristics and (b) EQE spectra of the single- (only $Rb_2AgBiBr_6$) and dual-absorber ($Rb_2AgBiBr_6/FASnI_3$) devices.

The depth-dependent generation and recombination profiles in Fig. 6 clarify the spatial origin of these differences. Both devices exhibit a generation maximum near the illuminated $Rb_2AgBiBr_6$ boundary (~ 0.21 µm), followed by a decline with depth. This behavior is consistent with the Beer-Lambert law, according to which the progressive attenuation of the incident photon flux within the absorber reduces the local photogeneration rate with increasing penetration depth [64]. In the dual-absorber device, an additional generation peak of ~ $10^{22}$ $cm^{-3}$ $s^{-1}$ appears near 1.22 µm, at the onset of $FASnI_3$. This additional generation region is consistent with the enhanced long-wavelength EQE and photocurrent.

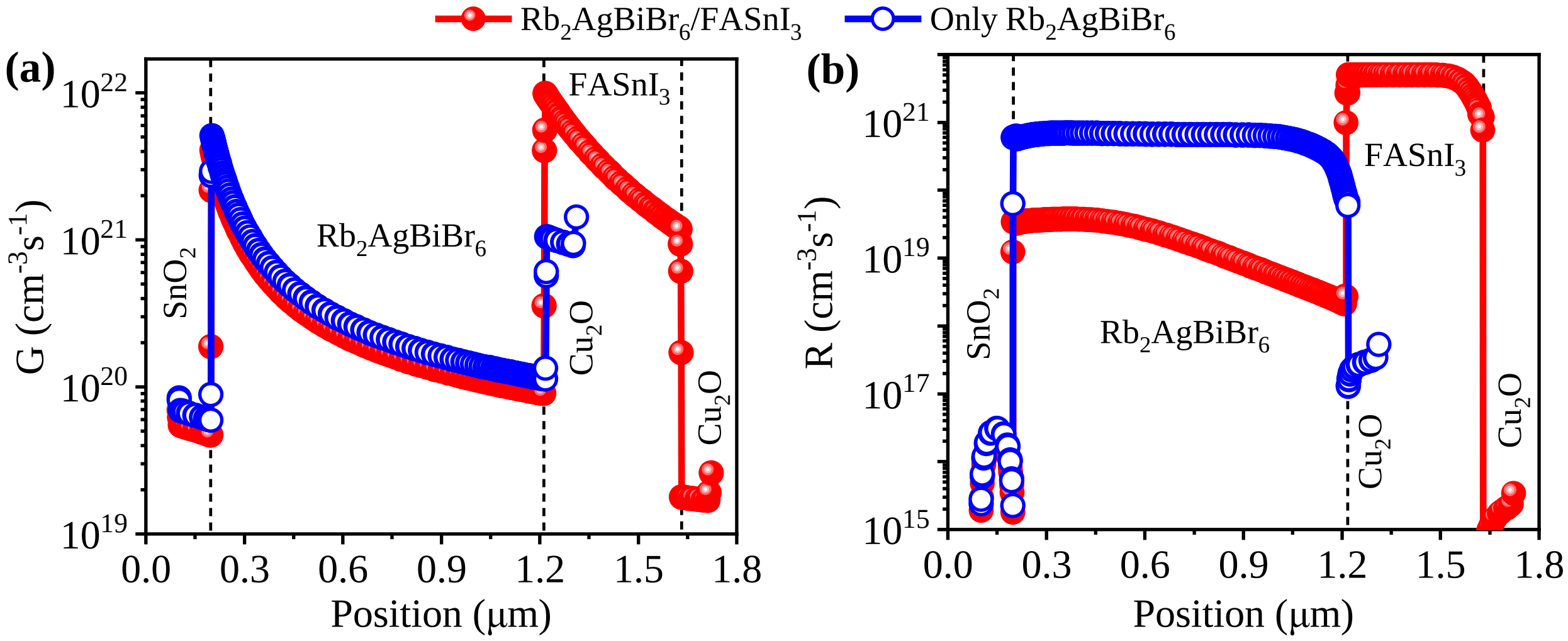

**Fig. 6.** Depth-dependent (a) photogeneration rate ($G$) and (b) recombination rate ($R$) of the single- and dual-absorber devices.

Fig. 6(b) reveals that the local recombination rate within $Rb_2AgBiBr_6$ is lower in the dual-absorber configuration, whereas a pronounced recombination region appears within $FASnI_3$, reaching the order of $10^{21}$ $cm^{-3}$ $s^{-1}$. The narrower bandgap and altered recombination landscape can contribute to the lower attainable quasi-Fermi-level splitting and terminal voltage [58]. Under steady-state short-circuit conditions, assuming selective contacts and negligible minority-carrier leakage, the net collected current density can be expressed as [65]

$$J_{\mathrm{SC}} = q \int_0^L [G(x) - R(x)]\, \mathrm{d}x \tag{16}$$

where $G$ and $R$ denote the volumetric generation and net recombination rates, respectively, and L is the device depth. Thus, additional photogeneration can increase $J_{SC}$ despite substantial recombination within the secondary absorber.

While these results demonstrate the benefits of incorporating $FASnI_3$ for enhanced spectral utilization, the overall device performance also depends critically on the optical and electronic properties of the primary $Rb_2AgBiBr_6$ absorber. In particular, its thickness and doping concentration govern the interplay between photon absorption, carrier transport, and recombination. Accordingly, the following section systematically investigates the coupled effects of these two parameters on the photovoltaic characteristics of the proposed dual-absorber device.

## *4.2. $Rb_2AgBiBr_6$ thickness and doping density*

Fig. 7(a–d) presents the variations in $V_{OC}$, $J_{SC}$, FF, and PCE over $Rb_2AgBiBr_6$ thicknesses of 0.1–1.0 µm and acceptor concentrations of $10^{13}$–$10^{16}$ $cm^{-3}$.

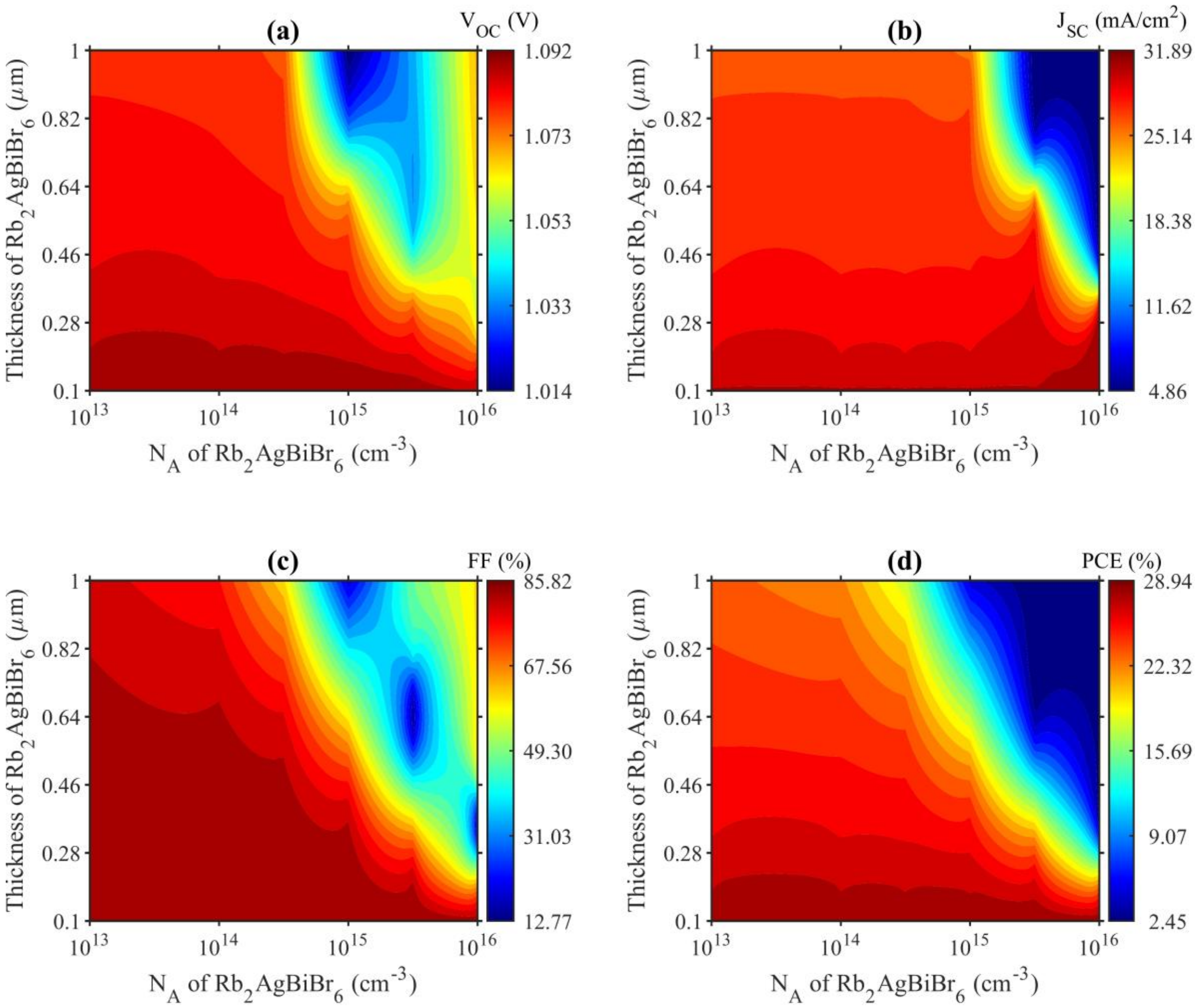

**Fig. 7.** Effects of $Rb_2AgBiBr_6$ absorber thickness and acceptor doping concentration ($N_A$) on (a) $V_{OC}$, (b) $J_{SC}$, (c) FF, and (d) PCE.

As shown in Fig. 7(a), $V_{OC}$ varies between 1.014 and 1.092 V and exhibits a thickness-dependent, non-monotonic response to acceptor doping. At low doping concentrations, the voltage remains relatively high, although a gradual reduction is observed with increasing absorber thickness, which can be attributed to the larger recombination-active volume, potentially reducing the attainable quasi-Fermi-level splitting under illumination. Increasing doping produces a more pronounced reduction for thicker absorbers, followed by partial recovery at higher concentrations. The initial voltage deterioration may be associated with doping-induced redistribution of the internal electric field and narrowing of the depletion region, which increase the susceptibility of minority carriers to recombination in the weak-field regions. At higher acceptor concentrations, however, the increased majority-carrier population may partially compensate for the reduction in minority-carrier concentration, favoring a recovery in quasi-Fermi-level splitting. The non-monotonic voltage response thus suggests competition between doping-induced changes in carrier populations and recombination losses [58].

The $J_{SC}$ distribution [Fig. 7(b)] reveals a strong coupling between thickness and doping. At low acceptor concentrations, $J_{SC}$ is relatively insensitive to doping but decreases with increasing thickness. Beyond ~ $10^{15}$ $cm^{-3}$, photocurrent deteriorates markedly, particularly for thicker absorbers, spanning 4.86–31.89 mA $cm^{-2}$. Electrons generated in $FASnI_3$ must traverse $Rb_2AgBiBr_6$ to reach the electron-selective contact; increasing the primary absorber thickness therefore increases the transport distance. At low acceptor concentrations, the relatively extended depletion region may facilitate drift-assisted carrier collection, accounting for the weak doping dependence of $J_{SC}$. Increasing the acceptor concentration reduces the expected depletion width, making electron transport increasingly dependent on diffusion. Consequently, the onset of photocurrent deterioration shifts towards lower acceptor concentrations as the absorber thickness increases.

The FF exhibits a more complex dependence on thickness and doping [Fig. 7(c)], reflecting the competing influences of carrier extraction, recombination, and the shape of the illuminated J–V characteristics. FF remains high at low doping, reaching 85.82%, but decreases substantially at elevated concentrations, reaching a minimum of 12.77%, with the onset of deterioration shifting towards lower doping as thickness increases. The pronounced FF reduction is consistent with increasingly voltage-dependent carrier collection. As the operating bias increases towards the maximum power point, the junction electric field weakens, potentially aggravating transport-related recombination within the $Rb_2AgBiBr_6$ layer. This effect is expected to become more pronounced for thicker and more heavily doped absorbers, where a greater fraction of electron transport may occur outside the depletion region. The resulting reduction in current density adversely affects the maximum output power and, consequently, FF.

Local recovery in FF is observed in parts of the parameter space. At elevated acceptor concentrations, the increased majority-carrier conductivity may partially alleviate resistive transport losses. Nevertheless, the simultaneous deterioration in $J_{SC}$ indicates that the recovery in FF does not necessarily reflect improved minority-carrier collection. Since FF is normalized to $V_{OC}J_{SC}$ (Eq. (12)), it can increase when the product $V_{OC}J_{SC}$ decreases proportionally faster than the maximum output power. The observed recovery should therefore be interpreted in conjunction with the corresponding photocurrent and efficiency distributions rather than as an isolated improvement in device performance.

Accordingly, the PCE distribution [Fig. 7(d)] favors thin, lightly doped $Rb_2AgBiBr_6$ layers, with values ranging from 2.45% to 28.94%. The efficiency deterioration at elevated doping is governed primarily by the combined losses in $J_{SC}$ and FF, rather than by voltage variations alone. Although partial recovery in $V_{OC}$ and FF occurs at higher acceptor concentrations, it is insufficient to compensate for the substantial photocurrent losses. Overall, these results favor minimizing the primary absorber thickness within the investigated range while maintaining low acceptor concentrations.

Having established the influence of $Rb_2AgBiBr_6$, the following section examines how the thickness and acceptor doping concentration of the secondary $FASnI_3$ absorber affect the photovoltaic response.

### *4.3. $FASnI_3$ thickness and doping density*

The influence of the secondary $FASnI_3$ layer was investigated by systematically varying its thickness from 0.30 to 0.90 µm and acceptor doping concentration from $10^{13}$ to $10^{17}$ $cm^{-3}$. Fig. 8(a–d) illustrates the corresponding variations in $V_{OC}$, $J_{SC}$, FF, and PCE. $FASnI_3$ plays a particularly important role in harvesting lower-energy photons transmitted through the primary absorber.

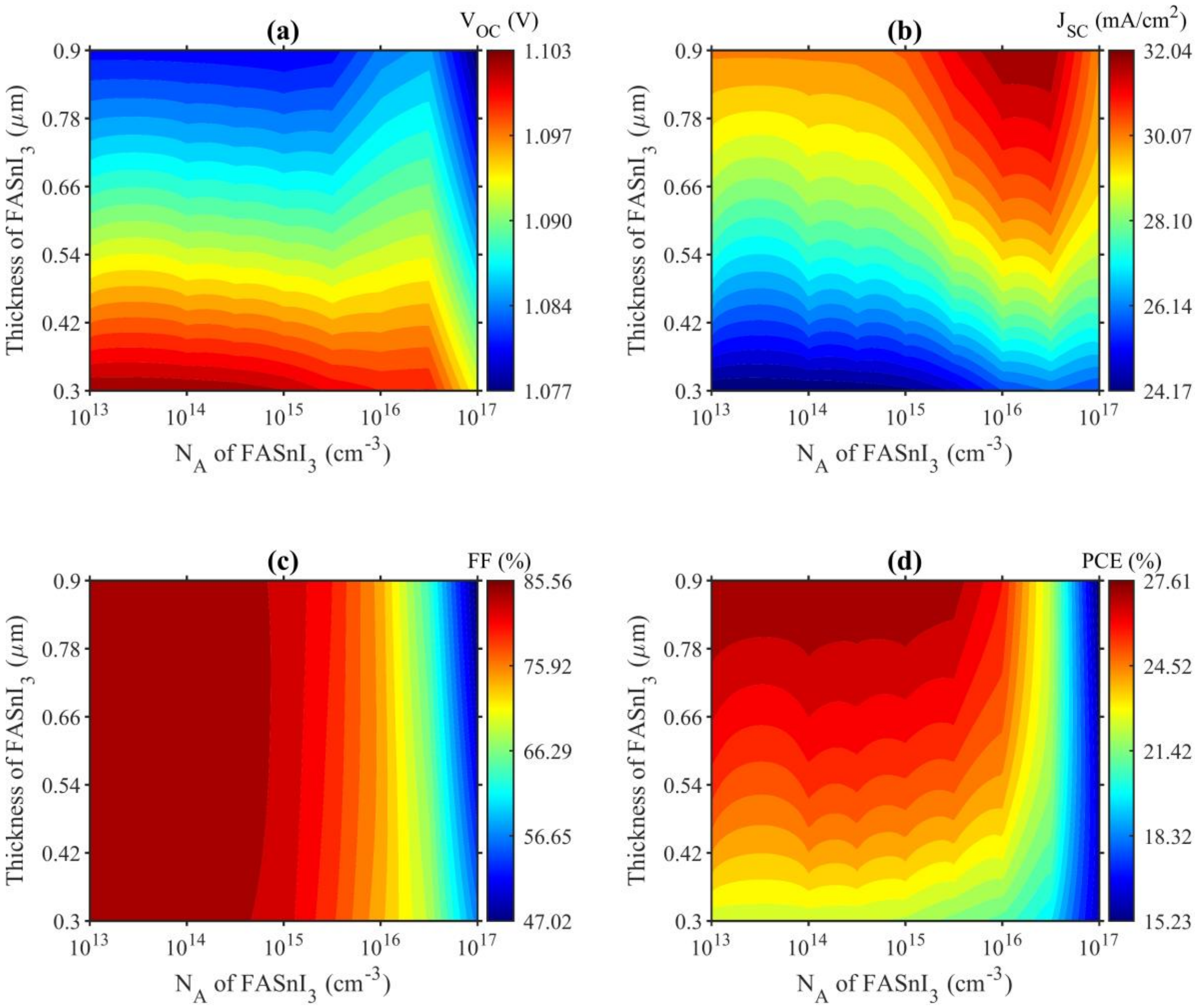

**Fig. 8.** Effects of $FASnI_3$ absorber thickness and acceptor doping concentration ($N_A$) on (a) $V_{OC}$, (b) $J_{SC}$, (c) FF, and (d) PCE.

As shown in Fig. 8(a), $V_{OC}$ varies within a narrow range of 1.077–1.103 V, generally decreasing with increasing $FASnI_3$ thickness. Although increasing the absorber thickness enhances photogeneration, it also increases the volume available for bulk recombination. The observed voltage reduction suggests that the associated increase in recombination outweighs the voltage gain expected from additional photogeneration, thereby reducing the attainable quasi-Fermi-level splitting under open-circuit conditions [58,59]. At a fixed thickness, $V_{OC}$ initially decreases slightly with acceptor concentration before recovering above ~ $3 \times 10^{15}$ $cm^{-3}$, followed by a further reduction towards $10^{17}$ $cm^{-3}$. The intermediate voltage recovery may arise from the increased equilibrium hole concentration, which favors quasi-Fermi-level splitting provided that the minority-electron population is sufficiently maintained. At higher acceptor concentrations, however, enhanced recombination and doping-induced redistribution of the internal electrostatic potential may counteract this benefit. Such competition between majority-carrier concentration and minority-carrier recombination is particularly relevant to tin-halide perovskites, whose optoelectronic properties are strongly influenced by background hole concentrations [27].

$J_{SC}$ increases with $FASnI_3$ thickness throughout the investigated doping range [Fig. 8(b)], consistent with greater absorption of photons transmitted through $Rb_2AgBiBr_6$. The resulting current density spans 24.17–32.04 mA $cm^{-2}$. The positive thickness dependence contrasts with that observed for $Rb_2AgBiBr_6$ in Section 4.2, indicating that the additional photogeneration within $FASnI_3$ outweighs the associated transport-related recombination losses. At low acceptor concentrations, the doping dependence is weak and slightly non-monotonic, whereas a pronounced increase occurs above ~ $10^{15}$ $cm^{-3}$, reaching a maximum at intermediate-to-high doping before decreasing towards $10^{17}$ $cm^{-3}$. Since the optical constants are held fixed, this doping-induced enhancement is consistent with changes in carrier collection rather than an increase in the intrinsic absorption coefficient. Increasing the $FASnI_3$ acceptor concentration may modify the electrostatic potential distribution across the absorber-absorber heterointerface, thereby favoring electron transfer towards $Rb_2AgBiBr_6$ under short-circuit conditions. At sufficiently high doping, however, the increased majority-carrier population can enhance minority-electron recombination, while redistribution of the internal electric field may limit drift-assisted collection. The resulting competition between carrier extraction and recombination provides a possible explanation for the non-monotonic photocurrent response [27,58,59].

The FF exhibits a much stronger dependence on doping than on thickness [Fig. 8(c)], remaining close to 85% at low acceptor concentrations before decreasing progressively above ~ $10^{15}$ $cm^{-3}$ and reaching 47.02% at $10^{17}$ $cm^{-3}$. The weak thickness dependence indicates that the FF deterioration is governed primarily by doping-dependent changes in carrier transport and recombination rather than by the absorber thickness alone. At intermediate doping concentrations, FF decreases despite the simultaneous increase in $J_{SC}$, indicating that the favorable short-circuit collection response is not maintained to the same extent under power-producing bias. As the operating bias increases, the junction field available for carrier separation may weaken, increasing the relative importance of diffusion and recombination. The resulting voltage-dependent collection losses reduce the current density near the maximum power point and consequently lower FF. Furthermore, the relatively small variation in $V_{OC}$ cannot independently account for the pronounced FF deterioration, suggesting substantial departures from ideal-diode behavior [65].

PCE increases with thickness but decreases at elevated doping, as the FF penalty outweighs the photocurrent gain and modest voltage recovery [Fig. 8(d)]. The efficiency spans 15.23–27.61%, with the most favorable region located at greater thickness and low-to-moderate acceptor concentrations. At the upper end of the doping range, the simultaneous deterioration in $V_{OC}$, $J_{SC}$, and FF further accentuates the efficiency loss. This sensitivity to doping is particularly relevant to tin-halide perovskites, in which $Sn^{2+}$ oxidation and tin-vacancy formation can promote unintentional p-type self-doping [32,33,66]. Experimental studies of $FASnI_3$ have linked elevated background hole concentrations to enhanced recombination and, at sufficiently high concentrations, reduced mobility [27]. Although the present doping sweep does not explicitly reproduce these chemical processes, it underscores the importance of controlling the acceptor concentration. Overall, a sufficiently thick, lightly doped $FASnI_3$ layer is favorable within the investigated range. The combined influence of the two absorber thicknesses is examined in the following section.

### *4.4. Combined effects of absorber thicknesses*

The thicknesses of $Rb_2AgBiBr_6$ and $FASnI_3$ were simultaneously varied from 0.1 to 1.0 µm and from 0.3 to 0.9 µm, respectively, while the remaining device parameters were maintained at their reference values (Fig. 9(a–d)).

The resulting response surfaces reveal that the distribution of thickness between the two absorbers is critical to photovoltaic performance. $V_{OC}$ decreases with increasing thickness of either absorber, spanning 1.076–1.111 V [Fig. 9(a)], with a generally stronger dependence on $FASnI_3$ thickness.

In contrast, $J_{SC}$ increases with $FASnI_3$ thickness and decreases with $Rb_2AgBiBr_6$ thickness, ranging from 21.76 to 32.05 mA $cm^{-2}$ [Fig. 9(b)]. The positive dependence on $FASnI_3$ thickness is consistent with enhanced absorption of photons transmitted through the primary absorber. Increasing $Rb_2AgBiBr_6$ thickness can redistribute optical generation toward the front absorber while increasing the distance over which electrons generated in $FASnI_3$ must travel to reach $SnO_2$.

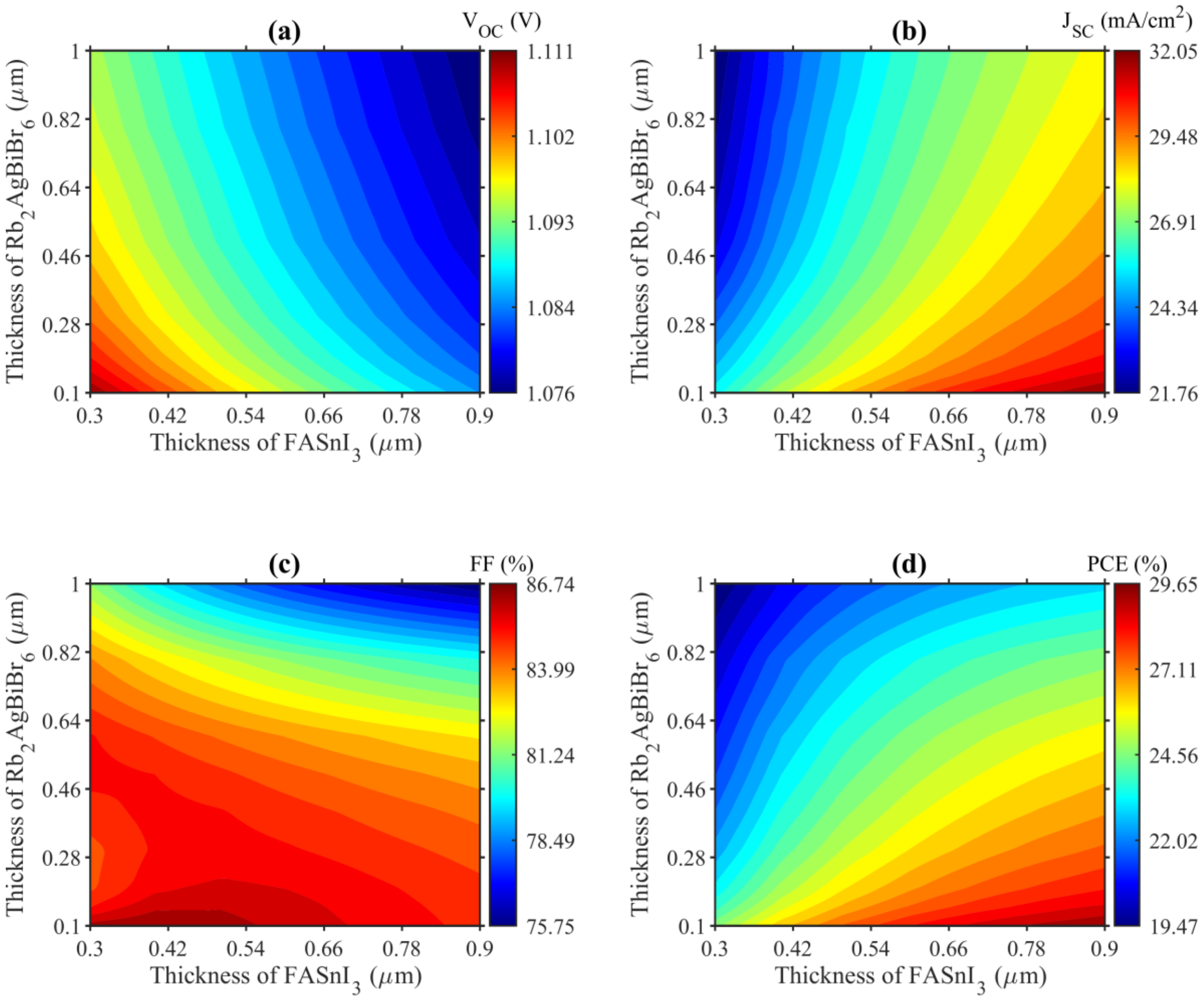

**Fig. 9.** Combined effects of the $Rb_2AgBiBr_6$ and $FASnI_3$ absorber thicknesses on (a) $V_{OC}$, (b) $J_{SC}$, (c) FF, and (d) PCE.

The FF spans 75.75–86.74% [Fig. 9(c)] and decreases predominantly with increasing $Rb_2AgBiBr_6$ thickness. Its dependence on $FASnI_3$ thickness is weaker and locally non-monotonic for thin primary absorbers. The lower FF in thicker configurations is consistent with increased transport and recombination losses under operating bias [59]. PCE increases with $FASnI_3$ thickness despite the modest voltage penalty, but decreases with $Rb_2AgBiBr_6$ thickness as both $J_{SC}$ and FF deteriorate. The efficiency gain from extending $FASnI_3$ becomes less pronounced for thicker primary absorbers. These results favor allocating a greater fraction of the photoactive thickness to $FASnI_3$ within the investigated range, rather than increasing the total absorber thickness indiscriminately.

Since the doping concentrations of both absorbers also influence their electrical characteristics, their combined effects are investigated in the following section.

### *4.5. Combined effects of absorber doping densities*

The combined influence of acceptor doping concentrations in $Rb_2AgBiBr_6$ and $FASnI_3$ was investigated by independently varying both parameters from $10^{13}$ to $10^{16}$ cm$^{-3}$ for $Rb_2AgBiBr_6$ and from $10^{13}$ to $10^{17}$ cm$^{-3}$ for $FASnI_3$, while maintaining the remaining device parameters at their reference values. Fig. 10(a–d) presents the corresponding variations in $V_{OC}$, $J_{SC}$, FF, and PCE, respectively.

As shown in Fig. 10(a), $V_{OC}$ varies between 1.057 and 1.089 V. Increasing $Rb_2AgBiBr_6$ doping reduces $V_{OC}$, particularly as the concentration approaches $10^{16}$ cm$^{-3}$, whereas increasing $FASnI_3$ doping produces a modest voltage recovery at low-to-intermediate primary-absorber doping, followed by a reduction towards $10^{17}$ cm$^{-3}$. In contrast, $J_{SC}$ generally increases with doping in either absorber over a substantial portion of the investigated parameter space, spanning 19.58–31.81 mA cm$^{-2}$ [Fig. 10(b)]. The enhancement with $FASnI_3$ doping is particularly evident above ~ $10^{15}$ cm$^{-3}$. However, $J_{SC}$ decreases when both concentrations approach their upper limits, indicating that the photocurrent benefit of increased doping is confined to a finite concentration window.

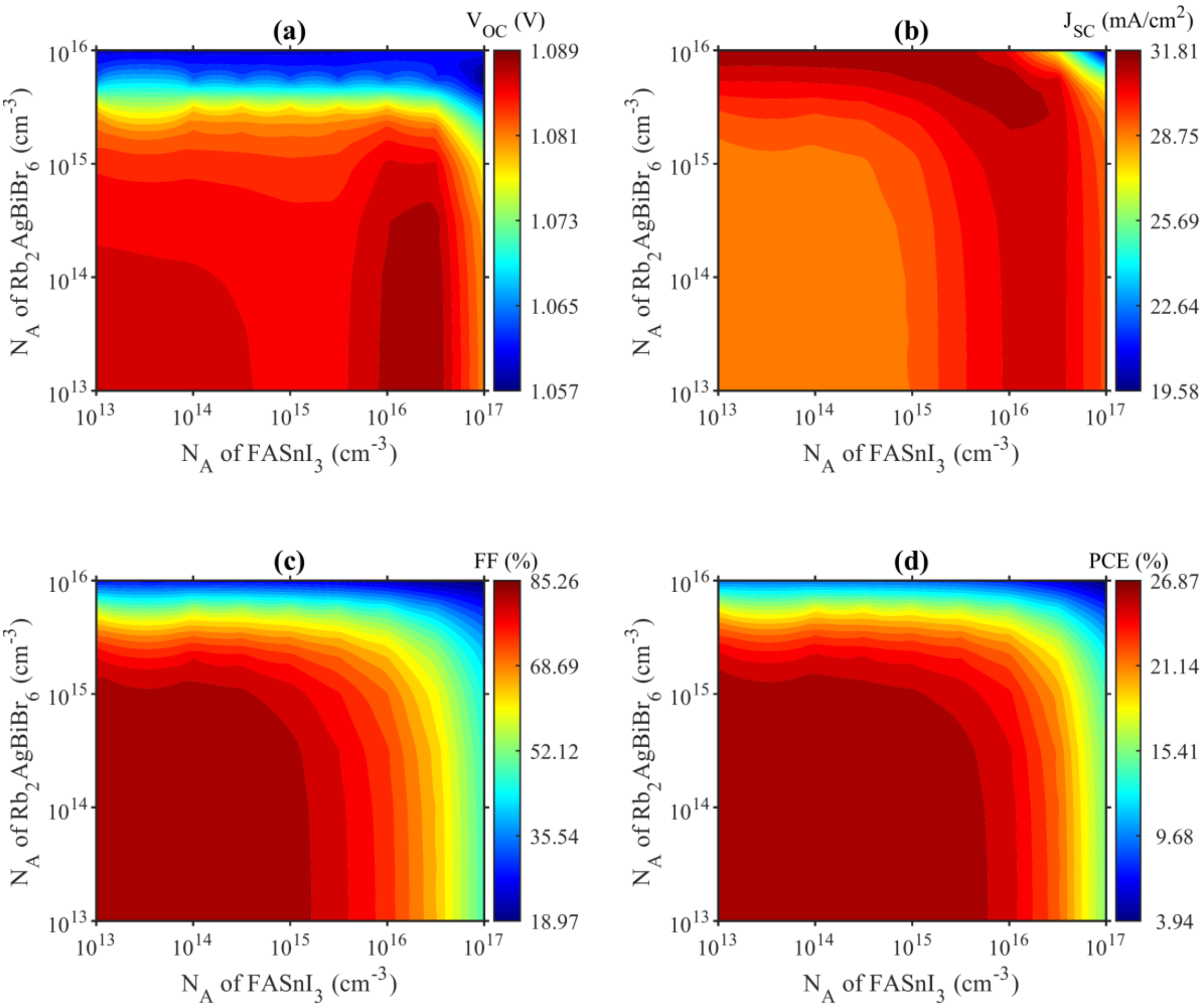

**Fig. 10.** Combined effects of the $Rb_2AgBiBr_6$ and $FASnI_3$ acceptor doping concentrations ($N_A$) on (a) $V_{OC}$, (b) $J_{SC}$, (c) FF, and (d) PCE.

The coupled response can be associated with changes in junction electrostatics and carrier transfer across the absorber-absorber heterointerface [67]. For a non-degenerate, fully ionized p-type semiconductor, the equilibrium Fermi-level position is given by

$$E_\mathrm{F} - E_\mathrm{V} = k_\mathrm{B} T \ln(\frac{N_\mathrm{V}}{N_\mathrm{A}}) \tag{17}$$

where $E_F$ and $E_V$ are the equilibrium Fermi level and valence-band edge, respectively, $N_V$ is the effective valence-band density of states, and $N_A$ is the acceptor concentration. Independent changes in the two doping densities can therefore alter the equilibrium band bending and, under illumination, the conditions for carrier extraction. The combined doping response consequently depends not only on the individual carrier concentrations but also on their influence on the electrostatic potential distribution across the heterostructure.

The FF decreases from 85.26% to 18.97% with increasing doping [Fig. 10(c)], with a particularly pronounced deterioration near the upper limit of $Rb_2AgBiBr_6$ doping. The resulting PCE spans 3.94–26.87% [Fig. 10(d)]. Over the region where $J_{SC}$ increases, the accompanying FF loss outweighs the photocurrent gain; at the highest combined doping levels, the additional reduction in $J_{SC}$ further compromises efficiency. The comparatively small variation in $V_{OC}$ contributes less to the overall efficiency response. The close correspondence between the FF and PCE distributions therefore identifies the preservation of carrier collection under power-producing conditions as a key consideration in the simultaneous optimization of absorber doping.

Overall, the results indicate that maintaining relatively low acceptor concentrations in both absorbers is beneficial for preserving FF and maximizing efficiency under the investigated conditions. The findings in Sections 4.4 and 4.5 complement the individual absorber investigations in Sections 4.2 and 4.3 and highlight the importance of jointly optimizing absorber thickness and doping. Having established the favorable absorber configurations, the following Sections 4.6 and 4.7 examine the influence of the charge-selective transport layers.

### *4.6. ETL thickness and doping density*

To evaluate the influence of ETL properties on device performance, the $SnO_2$ thickness and donor concentration ($N_D$) were varied from 0.05 to 0.9 µm and $10^{13}$ to $10^{19}$ $cm^{-3}$, respectively. Fig. 11(a–d) illustrates the corresponding variations in $V_{OC}$, $J_{SC}$, FF, and PCE.

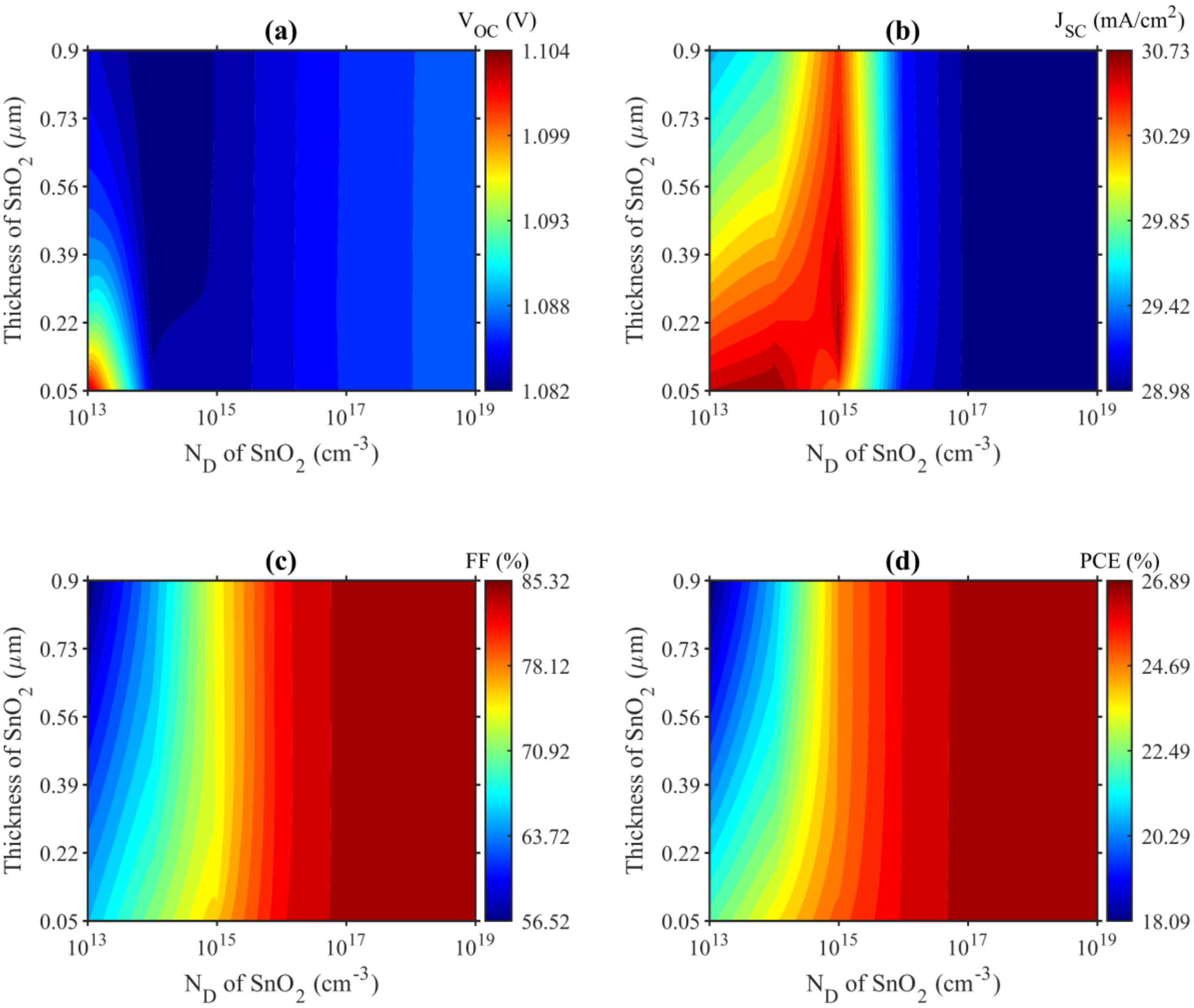

**Fig. 11.** Effects of $SnO_2$ electron-transport-layer thickness and donor doping concentration ($N_D$) on (a) $V_{OC}$, (b) $J_{SC}$, (c) FF, and (d) PCE.

As shown in Fig. 11(a), $V_{OC}$ varies between 1.082 and 1.104 V, with the highest values confined to thin, lightly doped ETLs. Increasing donor concentration initially reduces $V_{OC}$, followed by a modest recovery at higher concentrations. At low donor concentrations, increasing the ETL thickness also reduces $V_{OC}$, whereas this thickness dependence becomes negligible at elevated doping. These variations may be associated with changes in the spatial distribution of the electrostatic potential and carrier concentrations across the $SnO_2/Rb_2AgBiBr_6$ junction. Increasing donor concentration shifts the equilibrium Fermi level of $SnO_2$ towards the conduction-band edge, thereby modifying the interfacial band bending and carrier populations. The initial voltage reduction suggests that the resulting changes in recombination may outweigh the electrostatic benefit of increased doping. At higher concentrations, more favorable electron-selective contact conditions may partially suppress voltage losses, accounting for the modest recovery [67]. The relatively narrow voltage range, however, indicates that the attainable quasi-Fermi-level splitting is comparatively insensitive to the ETL properties over much of the investigated parameter space.

$J_{SC}$ ranges from 28.98 to 30.73 mA $cm^{-2}$, exhibiting a thickness-dependent maximum near $10^{15}$ $cm^{-3}$ before decreasing and approaching saturation above ~ $10^{16}$–$10^{17}$ $cm^{-3}$ [Fig. 11(b)]. At low doping, increasing ETL thickness reduces $J_{SC}$, whereas this thickness dependence largely disappears at higher doping. The wide bandgap of $SnO_2$ (3.6 eV) limits absorption across most of the visible spectrum [44,68]. Nevertheless, increasing its thickness may enhance parasitic absorption at shorter wavelengths and increase the electron transport distance. The pronounced thickness dependence at low doping, followed by its disappearance at higher concentrations, suggests that electrical transport losses also contribute to the photocurrent response. The initial enhancement in $J_{SC}$ with donor concentration is consistent with improved electron transport through $SnO_2$, whereas the subsequent reduction may arise from doping-induced redistribution of the junction electric field and associated changes in carrier collection within the absorbers. Once the ETL becomes sufficiently conductive and the junction electrostatics become less sensitive to further doping, $J_{SC}$ approaches saturation. The non-monotonic response therefore suggests competing transport and electrostatic effects rather than a direct dependence on ETL conductivity alone [44,67].

In contrast, FF increases appreciably with donor concentration, from ~ 56.52% to 85.32% [Fig. 11(c)]. The improvement is particularly pronounced between $10^{13}$ and $10^{16}$ $cm^{-3}$, with thicker ETLs exhibiting lower FF at low doping. This behavior is consistent with the conductivity and approximate area-specific resistance of a uniform, electron-dominated ETL:

$$\sigma_{\mathrm{n}} = qn\mu_{\mathrm{n}}, \quad R_{\mathrm{a}} = \frac{t}{\sigma_{\mathrm{n}}} = \frac{t}{qn\mu_{\mathrm{n}}} \tag{18}$$

where $q$ is the elementary charge, $n$ is the free-electron concentration, $\mu_{\mathrm{n}}$ is the electron mobility, and $t$ is the ETL thickness. Higher electron concentrations can reduce transport-related voltage losses, provided that mobility is not substantially degraded. At low doping, the relatively high ETL resistance becomes increasingly detrimental as thickness increases, reducing the voltage available at the terminals under power-producing conditions. Increasing donor concentration alleviates this transport limitation, thereby improving the illuminated J–V characteristics near the maximum power point. This explains the substantial FF enhancement despite the comparatively small variations in $V_{OC}$ and the slight reduction in $J_{SC}$ at higher doping. At sufficiently high doping, FF approaches saturation and becomes nearly insensitive to ETL thickness, indicating that the ETL resistance is no longer a dominant performance-limiting factor.

Consequently, the PCE increases from ~ 18.09% to 26.89%, reflecting the improvement in FF, which outweighs the relatively small variations in $J_{SC}$ and $V_{OC}$ [Fig. 11(d)]. The close correspondence between the FF and PCE distributions identifies electron-transport losses as a likely contributor to the efficiency deterioration in the lightly doped ETL regime. The broad efficiency plateau at high donor concentrations indicates diminishing returns from further doping. This response is consistent with the established role of $SnO_2$ as a transparent, electron-selective transport layer in perovskite photovoltaics [44,68].

Overall, the results indicate that adequate $SnO_2$ donor doping is more critical than increasing its thickness for achieving favorable device performance. Within the investigated range, a thin, sufficiently conductive ETL offers comparable simulated performance to thicker layers, although experimental thickness selection must also account for film continuity and contact quality. The corresponding influence of the $Cu_2O$ hole-transport layer is examined in the following section.

### *4.7. $Cu_2O$ hole-transport-layer thickness and doping density*

The influence of $Cu_2O$ HTL thickness and acceptor concentration ($N_A$) on photovoltaic performance was investigated over ranges of 0.05–0.60 µm and $10^{13}$–$10^{18}$ $cm^{-3}$, respectively. Fig. 12(a–d) presents the corresponding variations in $V_{OC}$, $J_{SC}$, FF, and PCE. Unlike the $SnO_2$ ETL, the $Cu_2O$ HTL exhibits relatively weak sensitivity to both investigated parameters.

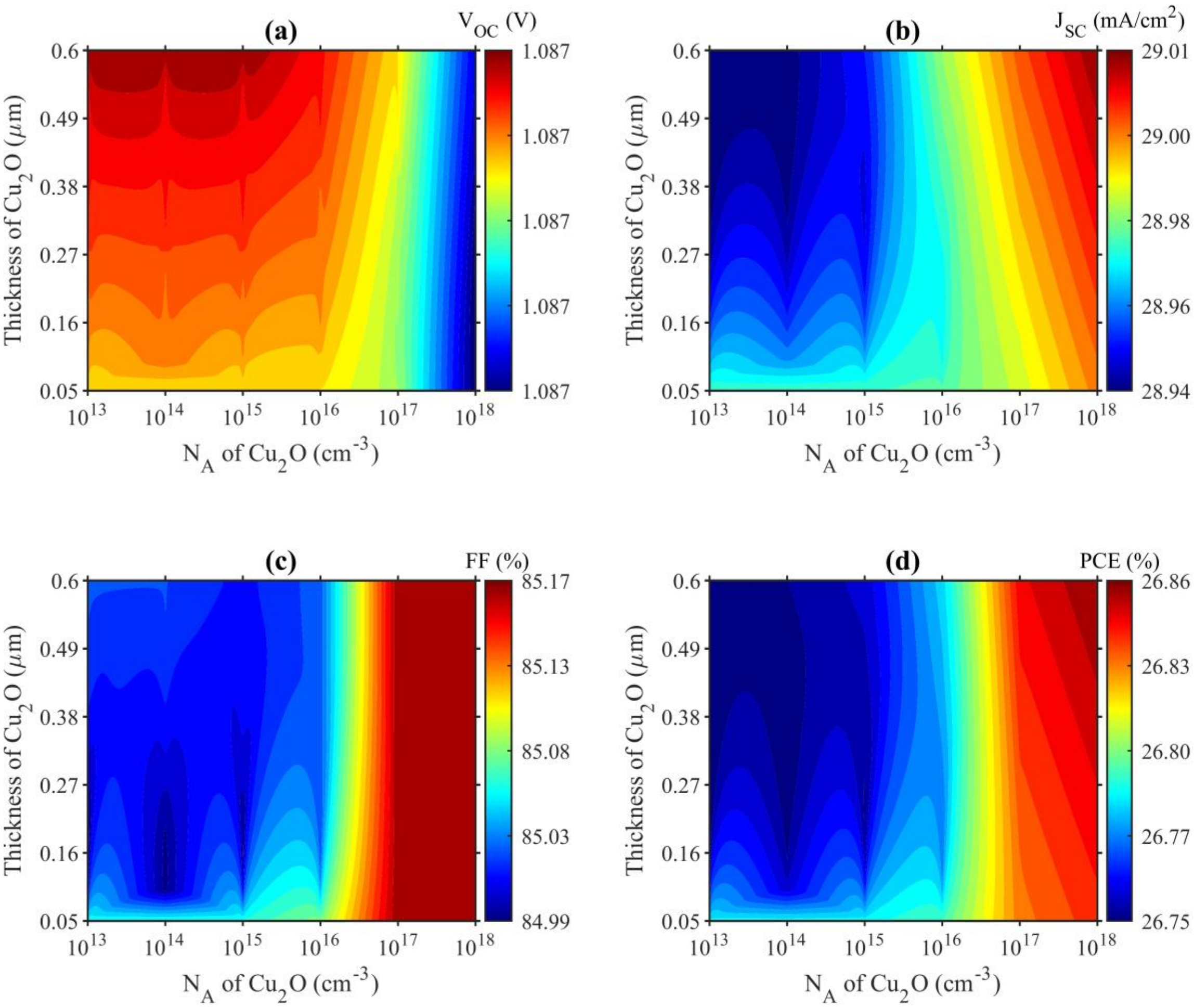

**Fig. 12.** Effects of $Cu_2O$ hole-transport-layer thickness and acceptor doping concentration ($N_A$) on (a) $V_{OC}$, (b) $J_{SC}$, (c) FF, and (d) PCE.

As shown in Fig. 12(a,b), $V_{OC}$ remains close to 1.087 V, decreasing slightly at elevated acceptor concentrations. $J_{SC}$ varies between 28.94 and 29.01 mA $cm^{-2}$, generally increasing with doping, particularly above $10^{15}$–$10^{16}$ $cm^{-3}$. The thickness dependence is weak and changes with doping: thicker HTLs tend to yield slightly lower $J_{SC}$ at low $N_A$ but slightly higher $J_{SC}$ at high $N_A$. Similarly, FF remains within a narrow range of 84.99–85.17%, increasing with doping before approaching saturation near $10^{17}$ $cm^{-3}$ [Fig. 12(c)]. The PCE consequently varies between 26.75% and 26.86% [Fig. 12(d)], a difference of only 0.11 percentage points, primarily reflecting the modest increases in $J_{SC}$ and FF. These results suggest that, under the adopted material and interface conditions, hole extraction is not a major performance-limiting process over the investigated HTL parameter space.

The weak sensitivity is consistent with the adopted energy-level alignment at the $FASnI_3/Cu_2O$ heterojunction. The nominal valence-band offset of ~ 0.20 eV is relatively small, whereas the conduction-band discontinuity of ~ 0.97 eV is favorable for suppressing minority-electron leakage toward the rear contact [67]. The rear-electrode work function (5.65 eV) also exceeds the $Cu_2O$ ionization energy (5.37 eV), providing a favorable nominal boundary condition for hole collection. For a uniform p-type layer, the area-specific transport resistance can be approximated by

$$R_{\mathrm{a}} = \frac{t}{qp\mu_{\mathrm{p}}} \tag{19}$$

where $t$, $\mu_p$ and $p$ are the HTL thickness, hole mobility and free-hole concentration, respectively. Increasing p can therefore reduce the resistive contribution of $Cu_2O$, consistent with the small FF improvement. The limited magnitude of this improvement suggests that HTL transport resistance is not dominant under the reference conditions.

In practical devices, $Cu_2O$ stoichiometry, defect chemistry, mobility and interface quality can alter charge extraction and recombination [46,69,70]. As demonstrated by the interface-defect analysis in Section 4.9, the $FASnI_3/Cu_2O$ junction is more sensitive to enhanced interfacial recombination than to the thickness and doping variations considered here. Interface engineering may therefore offer greater benefits than further adjustment of the bulk HTL parameters.

## *4.8. $Rb_2AgBiBr_6$ and $FASnI_3$ bulk defect sensitivity*

Bulk defects constitute an important source of nonradiative recombination in semiconductor absorbers and can substantially influence the carrier-collection efficiency and photovoltaic performance. The effective bulk-defect concentrations ($N_t$) in $Rb_2AgBiBr_6$ and $FASnI_3$ were independently varied from $10^{12}$ to $10^{17}$ $cm^{-3}$, with the remaining parameters fixed at their reference values. Within the SRH lifetime approximation [54,55], the defect-limited lifetime follows equation (8), and the diffusion length scales with the square root of the product of diffusivity and lifetime. At fixed capture parameters, increasing $N_t$ shortens the carrier lifetime and diffusion length, although collection also depends on the internal field and heterojunction transport [71,72].

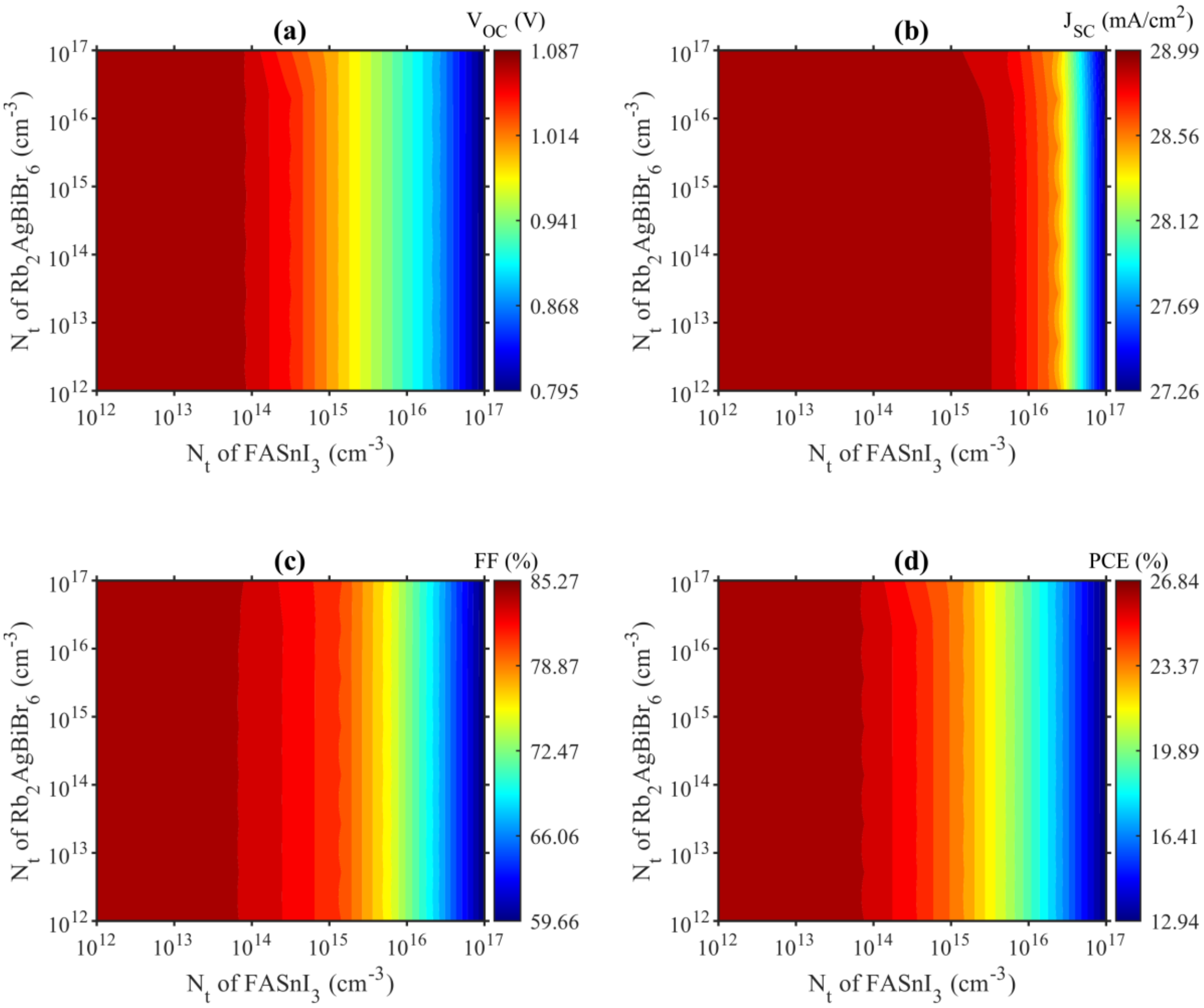

**Fig. 13.** Effects of effective bulk-defect concentrations ($N_t$) in $Rb_2AgBiBr_6$ and $FASnI_3$ on (a) $V_{OC}$, (b) $J_{SC}$, (c) FF, and (d) PCE.

Fig. 13(a) reveals that $V_{OC}$ is governed predominantly by the $FASnI_3$ defect setting, decreasing from ~ 1.087 to 0.795 V as its effective defect concentration increases, with significant deterioration above $10^{14}$ $cm^{-3}$. Enhanced SRH recombination reduces the excess carrier populations sustained under open-circuit conditions and hence the quasi-Fermi-level splitting available at the contacts [58,59]. By contrast, the nearly vertical contours indicate negligible sensitivity to $Rb_2AgBiBr_6$ defects within the investigated range.

The photocurrent exhibits a much weaker response [Fig. 13(b)], remaining close to 28.99 mA $cm^{-2}$ over most of the low-defect region before declining towards 27.26 mA $cm^{-2}$, particularly above $10^{16}$ $cm^{-3}$ in $FASnI_3$. This behavior is consistent with the dominant contribution of $FASnI_3$ to photogeneration and the shortening of carrier diffusion lengths at elevated defect concentrations. The relatively small current loss, compared with the voltage penalty, suggests that collection under short-circuit conditions remains comparatively effective even as recombination increasingly limits the carrier populations sustained at open circuit. The influence of $Rb_2AgBiBr_6$ defects on $J_{SC}$ is marginal in this sweep.

The FF decreases from 85.27% to 59.66% with increasing $FASnI_3$ defect concentration, without appreciable recovery [Fig. 13(c)]. The reduction becomes pronounced in the $10^{15}$–$10^{17}$ $cm^{-3}$ regime and is consistent with increased recombination losses under operating bias. Consequently, PCE decreases from 26.84% to 12.94% [Fig. 13(d)], primarily through the combined voltage and FF penalties rather than photocurrent loss.

These results identify suppression of bulk nonradiative recombination in $FASnI_3$ as a priority for device optimization, consistent with experimental studies linking background hole density and recombination in tin-halide perovskites [27,73]. The nominal defect concentrations represent effective SRH lifetime settings rather than measured populations of individual defect species; the apparent thresholds are therefore conditional on the adopted capture parameters and lifetime implementation. Maintaining efficient electron transport through $Rb_2AgBiBr_6$ remains important despite its limited sensitivity in the present sweep.

## *4.9. Interface defect sensitivity*

To investigate the influence of interfacial recombination on the proposed dual-absorber architecture, the effective defect settings at the three heterojunctions ($Rb_2AgBiBr_6/FASnI_3$, $SnO_2/Rb_2AgBiBr_6$, and $FASnI_3/Cu_2O$) were independently varied from $10^4$ to $10^{20}$ $cm^{-2}$, while the remaining device parameters were maintained at their reference values.

Interfacial SRH recombination depends on the availability of both carrier types and the local transport conditions [74]. The nominal defect densities used here represent effective recombination settings rather than experimentally calibrated sheet-trap concentrations; the analysis therefore establishes comparative interface sensitivities.

### *4.9.1. $Rb_2AgBiBr_6/FASnI_3$ interface*

The photovoltaic parameters remain nearly unchanged at low defect settings ($10^4$–$10^9$ $cm^{-2}$), with $V_{OC}$ ~ 1.087 V, $J_{SC}$ ~ 28.99 mA $cm^{-2}$, FF ~ 85.2%, and PCE ~ 26.85%. As the defect density increases, voltage deterioration precedes the pronounced photocurrent loss, with both parameters approaching saturation near $10^{16}$ $cm^{-2}$. At the upper end of the sweep, $V_{OC}$ and $J_{SC}$ decrease to ~ 0.903 V and 24.8 mA $cm^{-2}$, respectively [Fig. 14(a,b)]. Electrons generated in $FASnI_3$ and holes generated in $Rb_2AgBiBr_6$ must traverse this heterojunction to reach the front and back contact respectively; enhanced interfacial recombination can therefore compromise their collection while limiting the quasi-Fermi-level splitting sustained under illumination [58,59].

After a slight rise to 85.5%, the FF decreases sharply to ~ 65% once the defect density exceeds ~ $10^{11}$ $cm^{-2}$ [Fig. 14(c)]. The subsequent combined voltage, current and FF losses reduce PCE from ~ 26% to ~ 14.5% [Fig. 14(d)], highlighting the importance of suppressing recombination at the absorber-absorber interface.

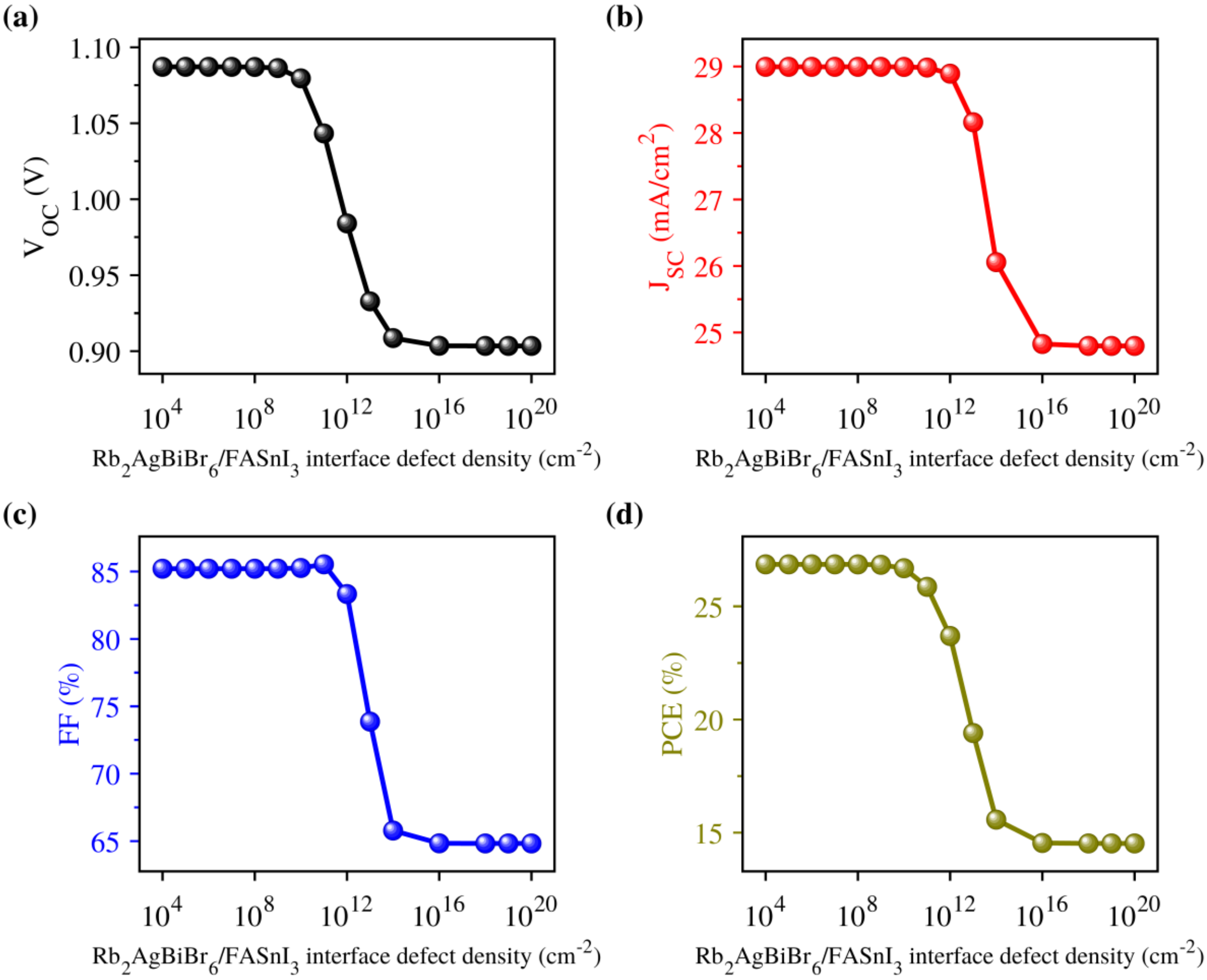

**Fig. 14.** Effects of $Rb_2AgBiBr_6/FASnI_3$ interface-defect density on (a) $V_{OC}$, (b) $J_{SC}$, (c) FF, and (d) PCE.

### *4.9.2. $SnO_2/Rb_2AgBiBr_6$ and $FASnI_3/Cu_2O$ interfaces*

The $SnO_2/Rb_2AgBiBr_6$ interface exhibits negligible sensitivity throughout the investigated range. In contrast, increasing the $FASnI_3/Cu_2O$ defect setting reduces $V_{OC}$ from ~ 1.087 to 0.775 V, while $J_{SC}$ decreases only marginally from 28.99 to 28.70 mA $cm^{-2}$ [Fig. 15(a,b)]. The voltage loss develops primarily around $10^{10}$–$10^{13}$ $cm^{-2}$, whereas the photocurrent approaches saturation at higher settings. The markedly different relative losses (~ 29% in voltage and 1% in current) suggest that short-circuit collection remains comparatively effective even when recombination substantially limits the carrier populations sustained at open circuit.

The valence-band discontinuity of ~ 1.84 eV at $SnO_2/Rb_2AgBiBr_6$ disfavors hole transfer into $SnO_2$, whereas the conduction-band discontinuity of ~ 0.97 eV at $FASnI_3/Cu_2O$ supports electron blocking [67]. Such selectivity does not preclude recombination on the absorber side of either junction. The pronounced voltage sensitivity of the rear interface is consistent with enhanced nonradiative recombination adjacent to $FASnI_3$ [70,74].

At the rear interface, FF decreases from ~ 85.2% to 70% near $10^{12}$ $cm^{-2}$, then recovers to about 82% before stabilizing near 81% [Fig. 15(c)]. PCE continues to decline, approaching 18.1% at high defect settings [Fig. 15(d)]. Thus, the recovery in FF need not imply improved extraction, since FF can increase if the product of $V_{OC}$ and $J_{SC}$ decreases proportionally faster than $P_{max}$ (equation (12)). This normalization accounts for the coexistence of increasing FF and declining output power, but does not identify the microscopic origin of the change in J–V shape. Together, Figs. 14 and 15 identify the two interfaces adjoining $FASnI_3$ as the principal recombination-sensitive regions under the adopted model.

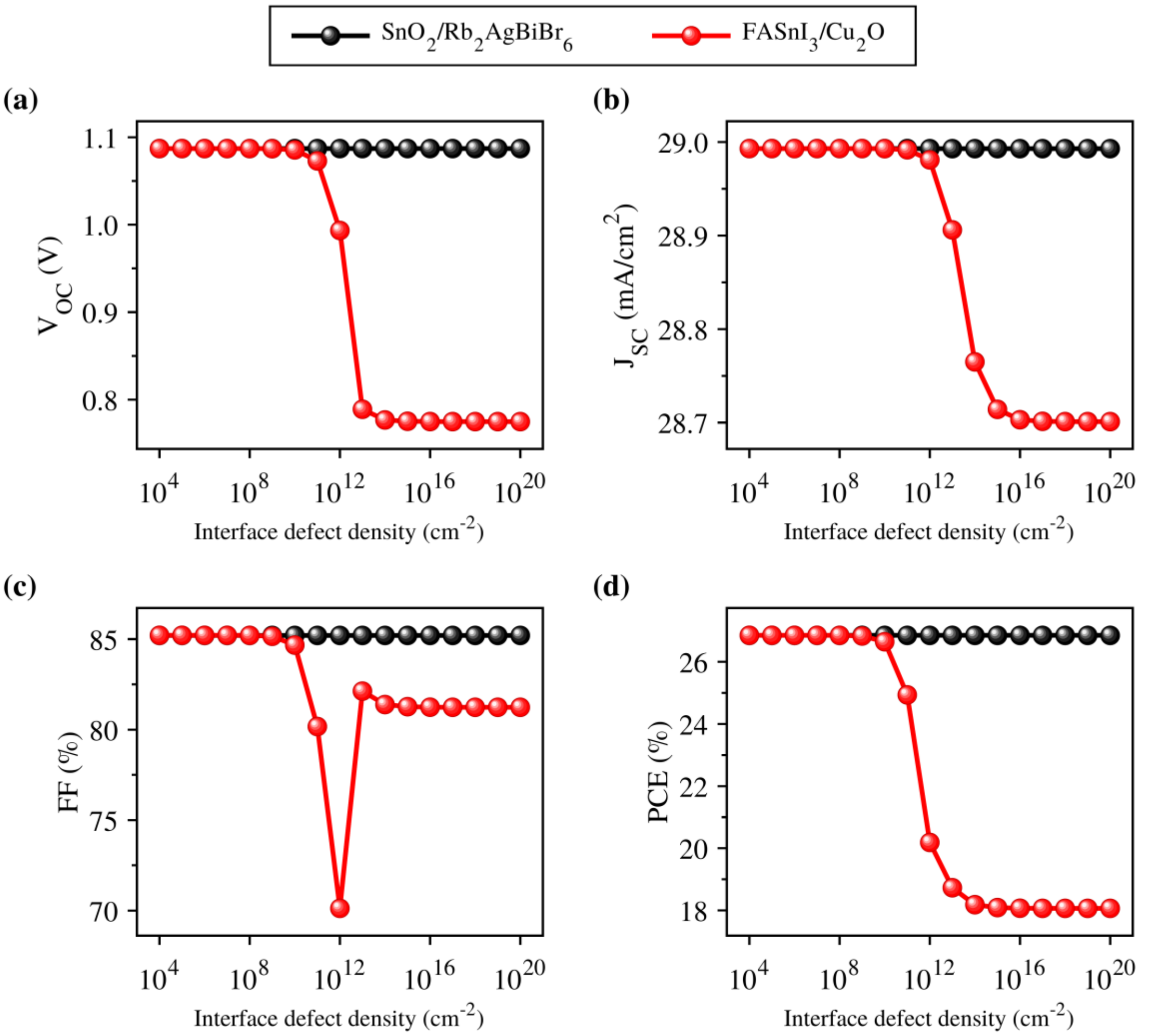

**Fig. 15.** Effects of $SnO_2/Rb_2AgBiBr_6$ and $FASnI_3/Cu_2O$ interface-defect densities on (a) $V_{OC}$, (b) $J_{SC}$, (c) FF, and (d) PCE.

### *4.10. Rear-contact work function*

The effect of the rear-contact work function was examined for nominal metal contacts, namely Ag (4.26 eV), Cu (4.65 eV), Au (5.10 eV), and Pt (5.65 eV). The semiconductor stack, illumination, doping concentrations, and recombination settings were kept fixed for this comparison, and the front contact was not varied. Fig. 16(a,b) shows the corresponding variations in $V_{OC}$, $J_{SC}$, FF, and PCE.

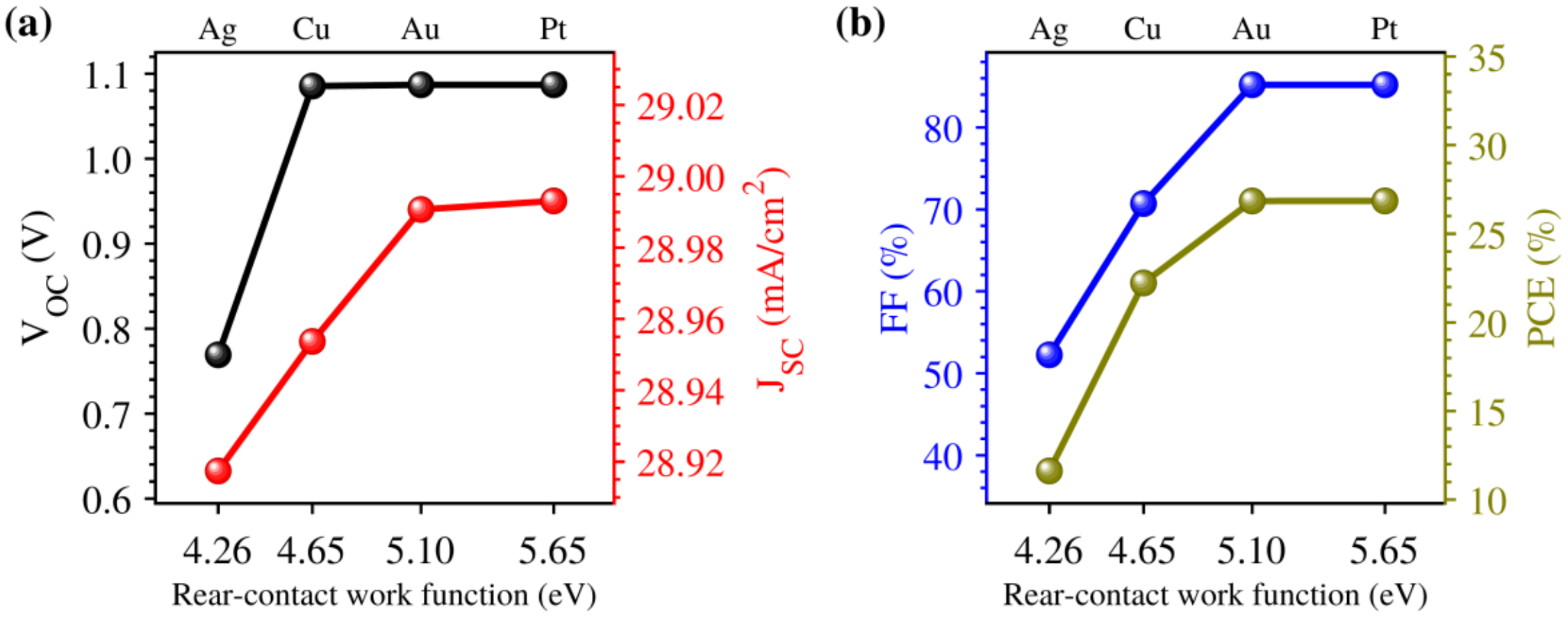

**Fig. 16.** Effects of rear-contact work function on (a) $V_{OC}$ and $J_{SC}$ and (b) FF and PCE.

Increasing the rear-contact work function from 4.26 to 4.65 eV raises $V_{OC}$ from ~ 0.77 to 1.086 V and FF from 52.3% to 70.7%, increasing PCE from 11.6% to 22.2%. While $V_{OC}$ is nearly saturated at 4.65 eV, FF continues to increase up to 5.10 eV. At 5.10–5.65 eV, $V_{OC}$, $J_{SC}$, FF, and PCE approach 1.087 V, 28.99 mA $cm^{-2}$, 85.2%, and 26.85%, respectively. Across the entire range, $J_{SC}$ increases by only ~ 0.24%, indicating that the efficiency enhancement is governed predominantly by voltage and FF rather than photocurrent.

The observed trends are consistent with improved energetic alignment at the $Cu_2O$/rear-electrode contact. Under the ideal Schottky-Mott approximation, the nominal hole barrier energy is given by [75]

$$\Phi_{\mathrm{p}} = \chi + E_{\mathrm{g}} - \Phi_{\mathrm{m}} \tag{20}$$

where $\chi$ and $E_{\mathrm{g}}$ denote the electron affinity and bandgap of $Cu_2O$, respectively, and $\Phi_{\mathrm{m}}$ is the metal work function. With an adopted $Cu_2O$ ionization energy of 5.37 eV, the nominal barrier decreases from 1.11 eV for Ag to 0.72 eV for Cu and 0.27 eV for Au; for Pt, the ideal expression yields −0.28 eV, indicating no positive hole barrier in this approximation. The pronounced voltage and FF improvements are consistent with reduced contact-related limitations under operating bias, whereas short-circuit collection remains nearly unchanged [46,67,70].

The comparable performance at 5.10 and 5.65 eV indicates diminishing benefits from further increases in work function under the adopted contact model. Since only the work-function boundary condition is varied, the metal labels represent nominal energetic conditions rather than fully resolved metal/oxide interfaces. Practical electrode selection should additionally consider interface chemistry, Fermi-level pinning, and contact resistance [70].

### *4.11. Series and shunt resistance*

The influence of parasitic resistances on photovoltaic performance was evaluated by independently varying the area-normalized series resistance ($R_{series}$) from 0 to 10 $\Omega \cdot cm^2$ and shunt resistance ($R_{shunt}$) from 10 to $10^7$ $\Omega \cdot cm^2$ (as represented in the equivalent-circuit model in Fig. 17), while maintaining the remaining device parameters at their reference values. Fig. 18(a–h) presents the corresponding variations in $V_{OC}$, $J_{SC}$, FF, and PCE.

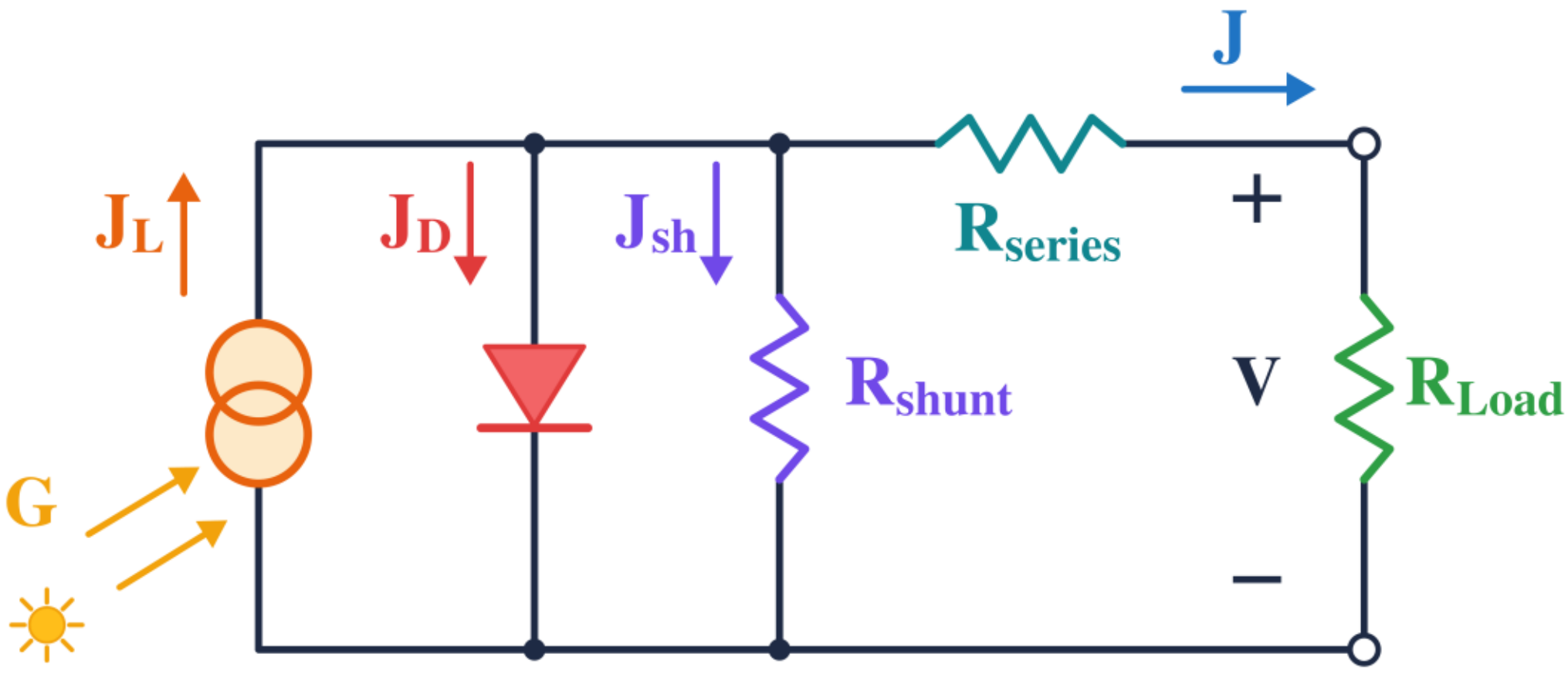

**Fig. 17.** Single-diode equivalent circuit of a solar cell incorporating parasitic series ($R_{series}$) and shunt ($R_{shunt}$) resistances. $J_L$, $J_D$, and $J_{sh}$ denote the photogenerated, diode, and shunt leakage current densities, respectively, while $J$ represents the net current density delivered to the external load ($R_{Load}$). $V$ denotes the terminal voltage, and $G$ represents the photogeneration rate under illumination.

As shown in Fig. 18(a–d), increasing $R_{series}$ at a fixed $R_{shunt}$ of $10^5$ $\Omega \cdot cm^2$ leaves $V_{OC}$ unchanged at ~ 1.087 V and reduces $J_{SC}$ only marginally, from 28.99 to 28.94 mA $cm^{-2}$. In contrast, FF decreases from ~ 85.2% to 61.6%, reducing PCE from 26.85% to 19.4%. For a lumped series resistance, the voltage loss under load is given by [76]

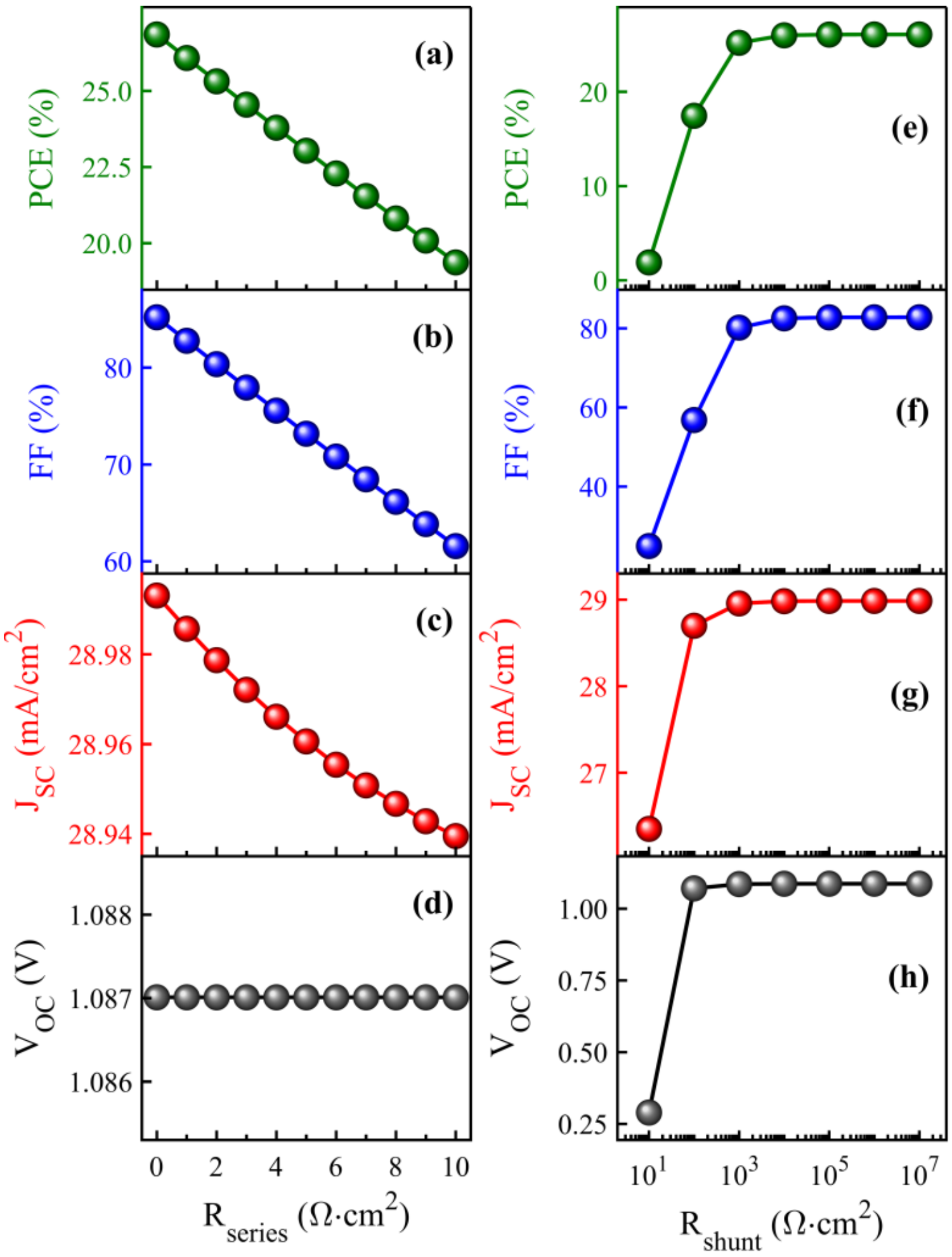

**Fig. 18.** Effects of $R_{series}$ (a–d) and $R_{shunt}$ (e–h) on $V_{OC}$, $J_{SC}$, FF, and PCE.

$$\Delta V = JR_{\text{series}} \tag{21}$$

where $J$ is the delivered current density. At open circuit, $J = 0$ and the resistive voltage drop vanishes. Under operating bias, however, the associated power dissipation ($J^2R_{series}$) reduces the extractable power. The magnitude of this loss can be assessed relative to the characteristic resistance [76]:

$$R_{\text{ch}} = V_{\text{OC}}/J_{\text{SC}} \approx 37.5\ \Omega \cdot \text{cm}^2 \tag{22}$$

At $R_{series} = 10\ \Omega \cdot cm^2$, the normalized series resistance $R_{series}/R_{ch}$ is ~ 0.27, consistent with the pronounced FF deterioration. Under short-circuit conditions, although a finite series resistance introduces an internal forward bias of $J_{SC}R_{series}$, the associated diode and shunt leakage currents remain small relative to the photogenerated current. Consequently, $J_{SC}$ remains nearly unchanged. Near the maximum power point, however, the resistive voltage drop substantially reduces the terminal voltage and extractable power, accounting for the much stronger sensitivity of FF and PCE to $R_{series}$ [76].

For the shunt-resistance sweep, $R_{series}$ is fixed at $1\ \Omega \cdot cm^2$ [Fig. 18(e–h)]. Increasing $R_{shunt}$ from 10 to $10^7\ \Omega \cdot cm^2$ raises $V_{OC}$ from ~ 0.29 to 1.087 V, $J_{SC}$ from 26.3 to 28.99 mA $cm^{-2}$, FF from ~ 25% to 83%, and PCE from about 2% to 26.1%. Most of the improvement occurs below $10^3\ \Omega \cdot cm^2$, with the parameters approaching saturation around $10^3$–$10^4\ \Omega \cdot cm^2$. In the equivalent-circuit description, the shunt leakage current density is [76]

$$J_{\text{sh}} = (V + JR_{\text{series}})/R_{\text{shunt}} \tag{23}$$

where V is the terminal voltage. A low $R_{shunt}$ diverts current through the parallel leakage pathway, reducing the voltage attainable at open circuit and the power delivered under load. Although the terminal voltage is zero under short-circuit conditions, the finite series resistance produces an internal voltage of $J_{SC}R_{series}$, resulting in a nonzero shunt leakage current density given by

$$J_{\text{sh,SC}} = J_{\text{SC}}R_{\text{series}}/R_{\text{shunt}} \tag{24}$$

Consequently, decreasing $R_{shunt}$ increases the fraction of photogenerated current diverted through the shunt pathway, reducing the externally collected $J_{SC}$. Under forward bias, the additional voltage across the shunt resistance further increases leakage, accounting for the pronounced deterioration in FF. At high $R_{shunt}$, leakage becomes negligible and performance approaches the corresponding $R_{series} = 1\ \Omega\cdot cm^2$ response.

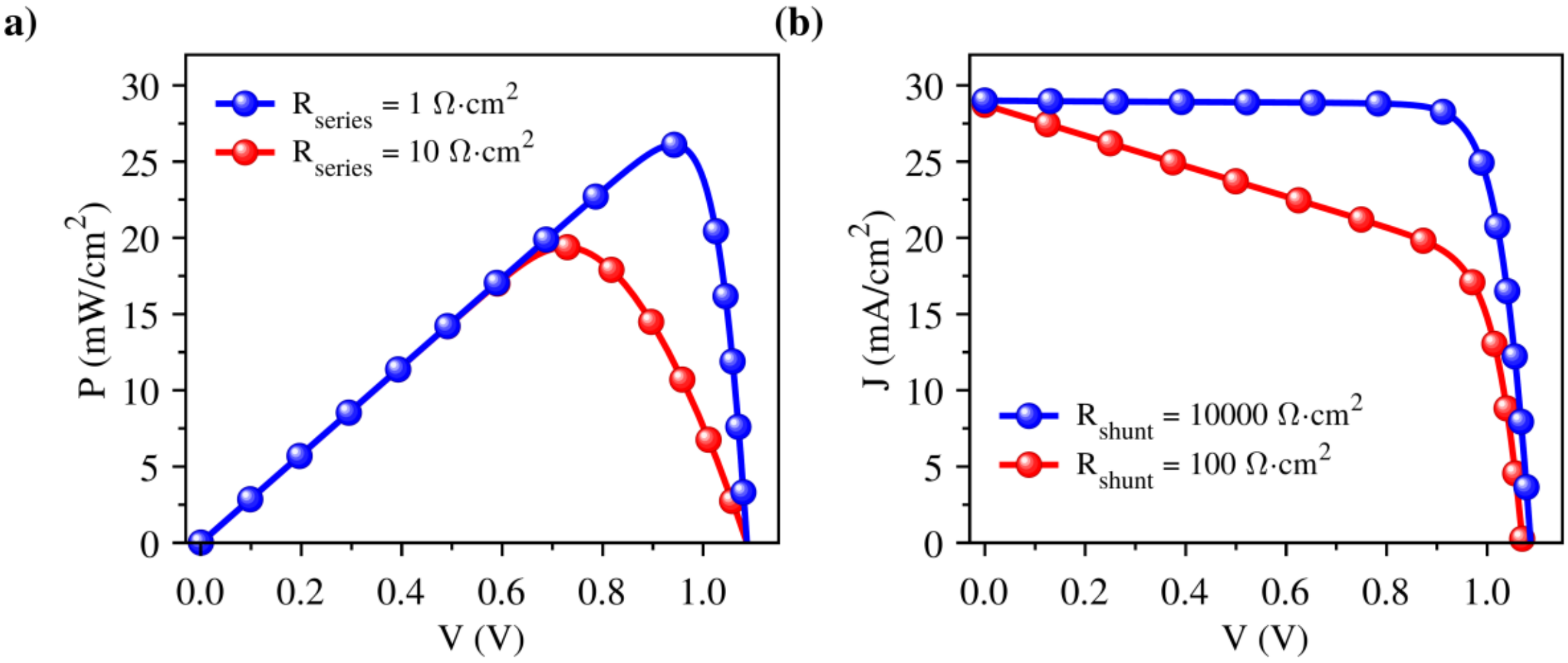

**Fig. 19.** Representative resistance-dependent operating characteristics: (a) power density ($P$) versus $V$ for two series resistances and (b) $J$ versus $V$ for two shunt resistances.

The operating characteristics in Fig. 19 corroborate these trends. Increasing $R_{series}$ from 1 to 10 $\Omega\cdot cm^2$ reduces the maximum power density from ~ 26 to 19 mW $cm^{-2}$ and shifts the maximum-power-point voltage from 0.94 to 0.73 V [Fig. 19(a)]. This shift reflects the increasing internal voltage loss, which reduces the terminal voltage available for power extraction. On the other hand, reducing $R_{shunt}$ from $10^4$ to $10^2\ \Omega\cdot cm^2$ introduces a pronounced current density decline with increasing voltage across the operating range [Fig. 19(b)], consistent with enhanced parallel leakage and reduced FF [61,76,77].

These results highlight the importance of minimizing series resistance and maintaining sufficiently high shunt resistance to preserve the photovoltaic performance of the proposed architecture. In particular, maintaining $R_{series}$ well below $R_{ch}$ and $R_{shunt}$ above approximately $10^3\ \Omega\cdot cm^2$ is favorable for limiting parasitic resistive losses under the investigated conditions.

### *4.12. Temperature dependence*

The temperature-dependent photovoltaic response of the proposed $Rb_2AgBiBr_6/FASnI_3$ dual-absorber solar cell was investigated over 275–500 K. Fig. 20(a–d) presents the variations in $V_{OC}$, $J_{SC}$, FF, and PCE, respectively, while Fig. 21 illustrates the corresponding illuminated J–V characteristics.

As shown in Fig. 20, $V_{OC}$ decreases almost linearly from ~ 1.13 to 0.70 V, with a fitted temperature coefficient of −1.91 mV $K^{-1}$. This trend is consistent with the temperature dependence of the diode saturation current. Under the single-diode approximation with negligible shunt leakage [78],

$$V_{\text{OC}} = \frac{nk_{\text{B}}T}{q} \ln(1 + \frac{J_{\text{SC}}}{J_0}) \tag{25}$$

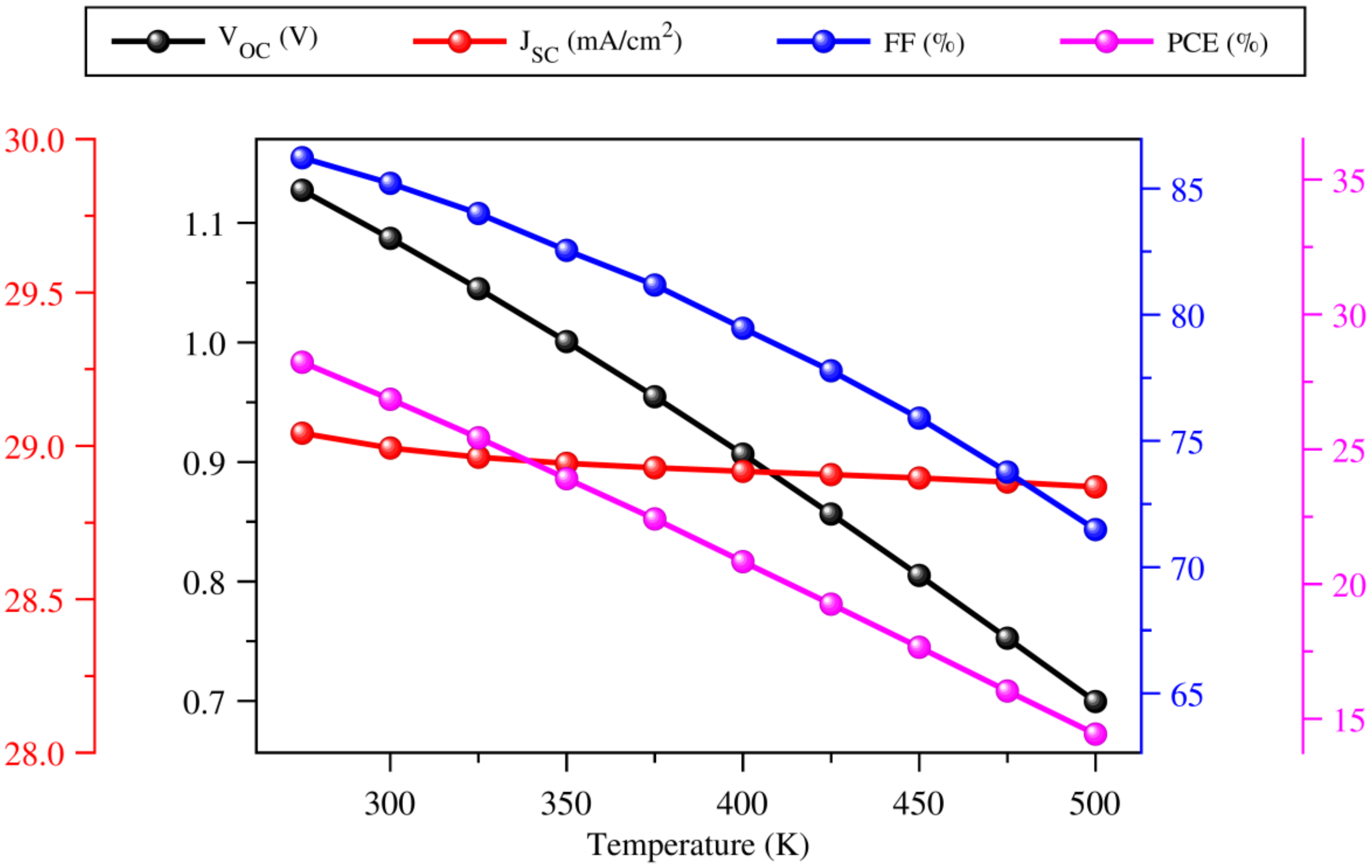

**Fig. 20.** Effects of temperature on (a) $V_{OC}$, (b) $J_{SC}$, (c) FF, and (d) PCE.

where n is the diode ideality factor, and $J_0$ is the dark saturation current density. Increasing temperature enhances the intrinsic carrier concentration and consequently the dark saturation current [78]. The resulting reduction in the $J_{SC}/J_0$ ratio outweighs the increase in thermal voltage, reducing the attainable quasi-Fermi-level splitting and hence $V_{OC}$.

In contrast, $J_{SC}$ decreases only slightly, from ~ 29.04 to 28.87 mA $cm^{-2}$ [Fig. 20]. Since the optical absorption coefficients are held temperature-independent, the observed photocurrent reduction primarily reflects changes in carrier collection rather than intrinsic photon absorption. Increasing temperature modifies carrier populations, transport, and recombination kinetics, which can increase carrier losses during extraction [78]. Nevertheless, the reduction in $J_{SC}$ remains below 0.6% across the investigated temperature range, indicating that short-circuit carrier collection is largely preserved despite the substantial voltage deterioration.

The FF decreases monotonically from ~ 86.2% to 71.5% [Fig. 20]. For an ideal diode with negligible parasitic resistive losses, Green’s empirical expression [79] relates FF to the normalized open-circuit voltage:

$$\mathrm{FF} = [v_{\mathrm{OC}} - \ln(v_{\mathrm{OC}} + 0.72)]/(v_{\mathrm{OC}} + 1) \tag{26}$$

$$v_{\mathrm{OC}} = qV_{\mathrm{OC}}/(nk_{\mathrm{B}}T) \tag{27}$$

For a constant ideality factor, the simultaneous reduction in $V_{OC}$ and increase in thermal voltage lower $v_{OC}$ and hence the ideal FF. This reduction is reflected in the progressive displacement and rounding of the knee of the illuminated J–V characteristics at elevated temperatures (Fig. 21).

Consequently, PCE decreases from ~ 28.2% to 14.4%, with a fitted coefficient of −0.0616% per Kelvin [Fig. 20]. The efficiency loss is dominated by the reduction in $V_{OC}$, compounded by the decline in FF, whereas $J_{SC}$ changes by less than 1%. The progressive displacement of the J–V curves towards lower voltages in Fig. 21 corroborates this interpretation. These results identify the preservation of voltage and carrier extraction under power-producing conditions as the principal considerations for improving the thermal tolerance of the proposed architecture.

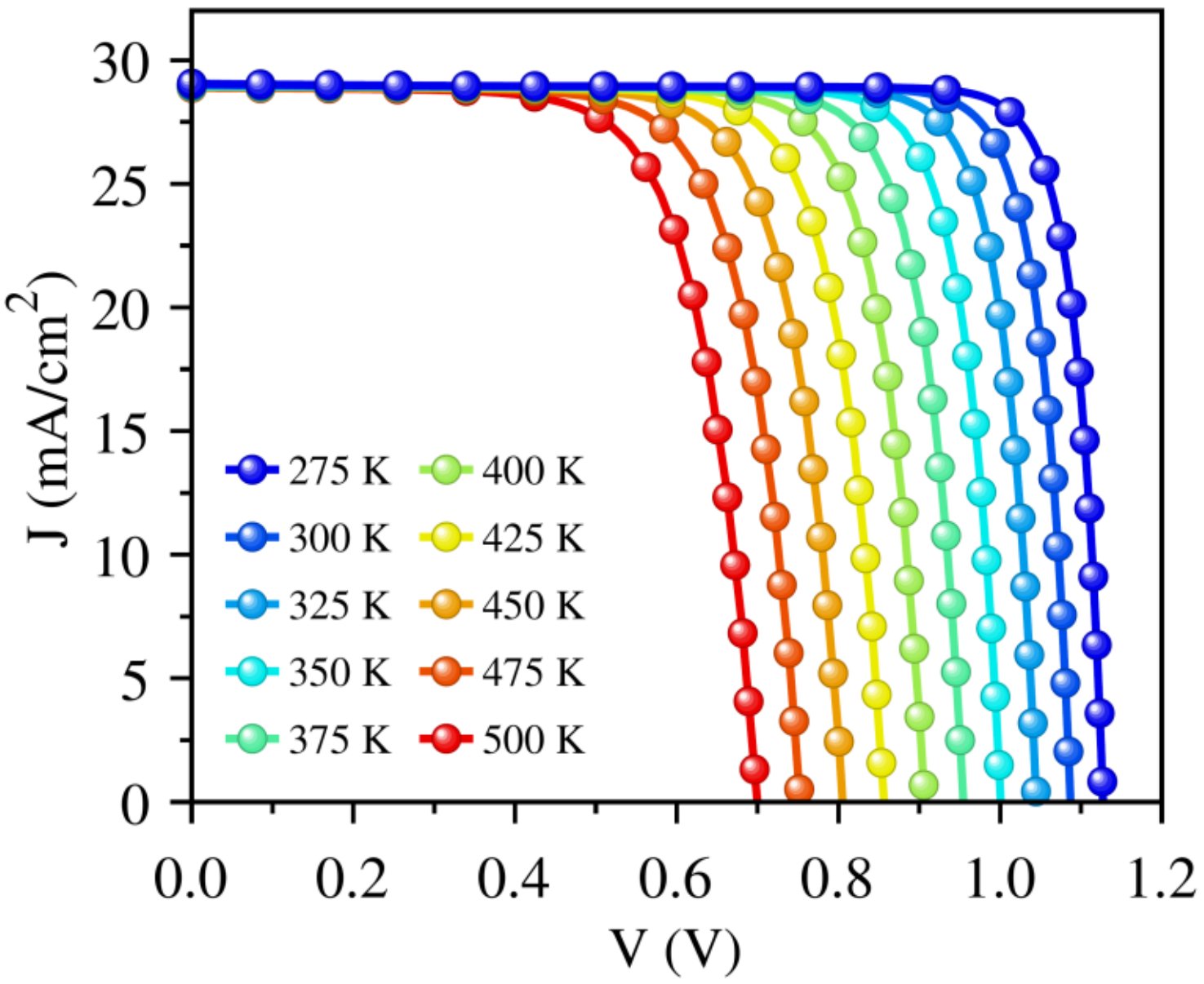

**Fig. 21.** Illuminated current density–voltage characteristics of the dual-absorber solar cell at different temperatures.

### *4.13. Optimized device performance and benchmarking against literature-reported solar cells*

Based on the preceding parametric investigations, the proposed dual-absorber solar cell is optimized by reducing the $Rb_2AgBiBr_6$ thickness from 700 to 100 nm and increasing the $FASnI_3$ thickness from 700 to 900 nm, resulting in a total device thickness of 1.30 µm. The remaining material and device parameters are retained at their baseline values (Tables 1 and 2). This redistribution increases $J_{SC}$ from 28.99 to 32.05 mA $cm^{-2}$, while $V_{OC}$ and FF remain nearly unchanged. The optimized device achieves a $V_{OC}$ of 1.086 V, $J_{SC}$ of 32.05 mA $cm^{-2}$, FF of 85.21%, and PCE of 29.65%.

Fig. 22(a) presents the illuminated J–V and P–V characteristics, with a maximum power density of ~ 29.65 mW $cm^{-2}$. The EQE approaches 98% between ~ 550 and 700 nm and declines towards longer wavelengths, reaching about 47% immediately before the simulated cutoff near 1020 nm [Fig. 22(b)]. The IQE remains close to unity across most of this spectral interval, suggesting that the long-wavelength decline in EQE is primarily associated with reduced absorptance under the adopted optical model. The cumulative short-circuit current density, $J_{SC}(\lambda)$ is calculated by weighting the EQE spectrum with the incident AM1.5G spectral irradiance [80]:

$$J_{\mathrm{SC}}(\lambda) = \frac{q}{hc} \int_{300\ \mathrm{nm}}^{\lambda} \lambda' \cdot \mathrm{EQE}(\lambda') \cdot \Gamma_{\mathrm{AM1.5G}}(\lambda')\ \mathrm{d}\lambda' \tag{28}$$

where h is Planck’s constant, c is the speed of light, and $\Gamma_{AM1.5G}$ is the incident spectral irradiance. The cumulative $J_{SC}$ approaches 32 mA $cm^{-2}$, in close agreement with the $J_{SC}$ of 32.05 mA $cm^{-2}$ extracted from the illuminated J–V characteristics. This agreement supports internal numerical consistency.

Tables 5 and 6 compare the spectral response and photovoltaic performance, respectively of the optimized device, with selected literature-reported architectures. The simulated spectral response extends beyond the reported long-wavelength limits of several dual-absorber designs (~ 775–1000 nm), although the comparison depends on the optical inputs and the criterion used to define the response limit. The predicted PCE of 29.65% exceeds the reported numerical efficiencies of $Rb_2AgBiBr_6$-based designs (23.33–24.98%) and lies within the range of the selected $FASnI_3$ single-absorber designs (19.30–32.22%). It is also competitive with the selected dual-absorber and tandem designs, whose predicted efficiencies span 23.47–35.00%. Notably, some of the higher numerical efficiencies reported for common-junction dual-absorber architectures appear to exceed the conventional Shockley-Queisser (SQ) limit, underscoring the importance of considering detailed-balance constraints alongside the adopted modelling assumptions when benchmarking numerical device performance [3]. These comparisons contextualize the performance of the proposed common-junction architecture rather than establish superiority under identical material or modelling conditions.

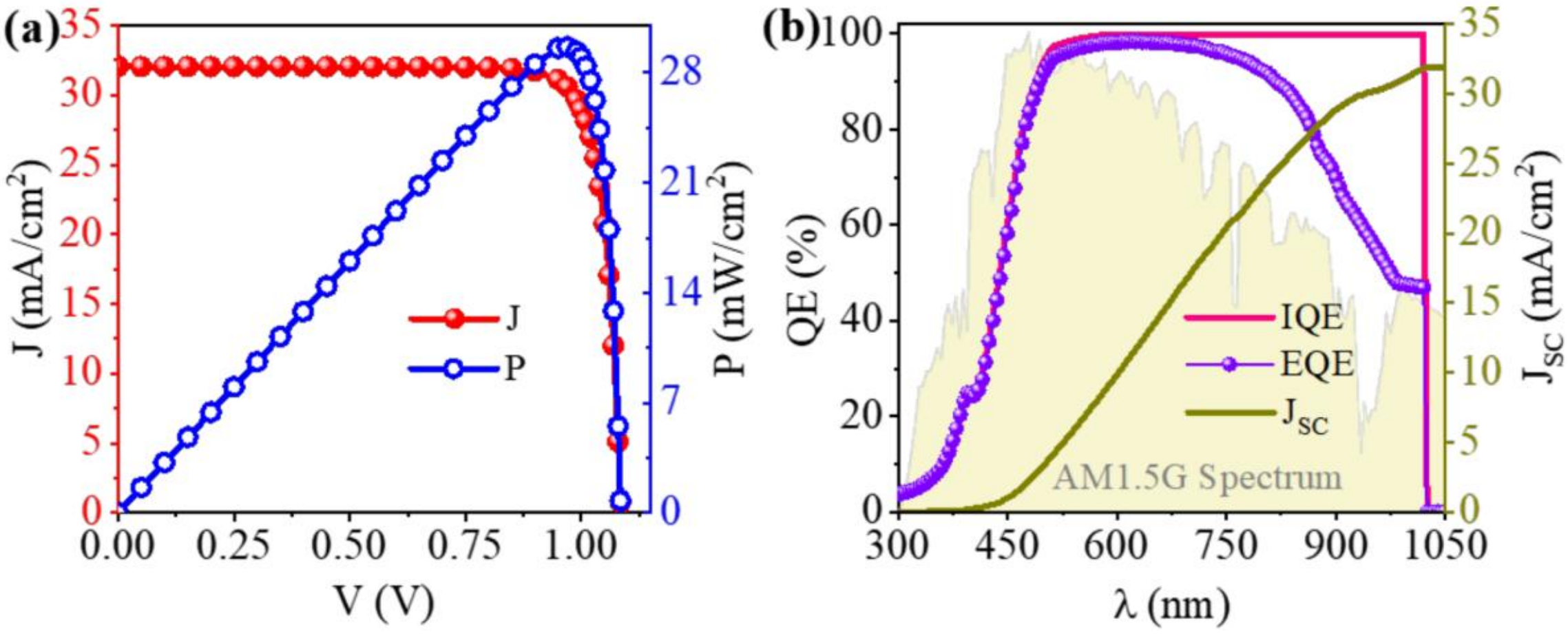

**Fig. 22.** (a) Illuminated J–V and P–V characteristics and (b) EQE, IQE, and cumulative short-circuit current density obtained by integrating the EQE spectrum over the AM1.5G spectrum for the optimized $Rb_2AgBiBr_6/FASnI_3$ dual-absorber solar cell.

The optimized performance should be interpreted within the adopted material, optical and interfacial parameters. The experimental efficiencies listed in Table 6 (1.44–13.82%) illustrate the continuing importance of material quality and interface engineering in related lead-free photovoltaic devices. The present investigation identifies design requirements for the $Rb_2AgBiBr_6/FASnI_3$ architecture, while the following section examines prospective thin-film deposition routes, material compatibility and sequential layer integration.

**Table 5**
Comparison of spectral response between the proposed structure and recently reported dual-absorber solar-cell designs.

| Device structure | Absorbers | Spectral response | Reference | Year |
| --- | --- | --- | --- | --- |
| Dual-absorber[a] | $Cs_2AgBi_{0.75}Sb_{0.25}Br_6/FASnI_3$ (tandem) | ~350–850 nm | [81] | 2025 |
| Dual-absorber | $Rb_2LiInBr_6/MASnI_3$ | ~300–960 nm | [82] | 2026 |
| Dual-absorber | $Cs_2TiCl_6/Cs_2AgBiI_6$ | ~350–775 nm | [83] | 2026 |
| Dual-absorber | $Cs_2AgInBr_5Cl/MASnBr_3$ | Up to ~860 nm[b] | [84] | 2026 |
| Dual-absorber | $Cs_2PtI_6/Cs_2TiI_6$ | ~300–910 nm | [85] | 2026 |
| Dual-absorber | $CuAgBeSnSe_4/FASnI_3$ | ~300–900 nm[c] | [86] | 2025 |
| Dual-absorber | $MASnBr_3/ZnSnN_2$ | ~400–900 nm[b] | [87] | 2025 |
| Dual-absorber | $CsSnGeI_3/CsSnI_3$ | ~300–950 nm | [88] | 2025 |
| Dual-absorber | $MAGeI_3/CsSnI_3$ | Up to ~1000 nm | [7] | 2025 |
| Dual-absorber | $MAGeI_3/Cs_2CuBiCl_6$ | ~350–1000 nm | [89] | 2026 |
| Dual-absorber | $CsSnI_3/La_2NiMnO_6$ | ~300–1180 nm | [90] | 2025 |
| Dual-absorber | $Rb_2AgBiBr_6/FASnI_3$ | ~300–1020 nm | This work | 2026 |

[a] The cited study describes its two-absorber stack as a tandem device.
[b] High-response interval or upper extent reported by the authors. The full EQE cutoff can differ.
[c] Wavelength evaluation interval reported by the authors.

**Table 6**
Comparison of photovoltaic performance between the proposed $Rb_2AgBiBr_6/FASnI_3$ dual-absorber solar cell and literature-reported experimental and numerical designs.

| Device structure | $V_{OC}$ (V) | $J_{SC}$ (mA $cm^{-2}$) | FF (%) | PCE (%) | Ref. | Year |
| --- | --- | --- | --- | --- | --- | --- |
| ***Experimental works*** | | | | | | |
| ITO/$SnO_2$/$Cs_2AgBiBr_6$/P3HT/Au | 1.04 | 1.78 | 78.0 | 1.44 | [91] | 2018 |
| ITO/$SnO_2$/H-$Cs_2AgBiBr_6$/Spiro-OMeTAD/Au | 0.920 | 11.40 | 60.93 | 6.37 | [17] | 2022 |
| ITO/PEDOT:PSS/gradient-$FASnI_3$/$C_{60}$/BCP/Ag | 0.85 | 22.74 | 71.5 | 13.82 | [30] | 2022 |
| ITO/PEDOT:PSS/$FASnI_3$-UiO-66/PCBM/BCP/Ag | 0.77 | 23.29 | 70.4 | 12.64 | [92] | 2025 |
| Glass/FTO/$TiO_2$/$Cs_2Ag_{0.95}Ga_{0.05}BiBr_6$/Spiro-OMeTAD/Au | 0.94 | 6.01 | 80.0 | 4.52 | [93] | 2024 |
| ***Simulation works — $Rb_2AgBiBr_6$ absorber*** | | | | | | |
| Al/ITO/ZnO/$Rb_2AgBiBr_6$/$MoS_2$/Pt | 0.7645 | 37.4853 | 81.41 | 23.33 | [23] | 2026 |
| FTO/$Nb_2O_5$/$Rb_2AgBiBr_6$/$MASnBr_3$/Au | 1.44 | 20.77 | 83.17 | 24.98 | [24] | 2026 |
| ***Simulation works — related double-perovskite absorber*** | | | | | | |
| ITO/Spiro-OMeTAD/H-$Cs_2AgBiBr_6$/ZnO/Au | 1.278 | 23.30 | 88.21 | 26.34 | [94] | 2024 |
| ***Simulation works — $FASnI_3$ single absorber*** | | | | | | |
| FTO/$TiO_2$/$FASnI_3$/Spiro-OMeTAD/Au | 0.96 | 25.10 | 80.20 | 19.30 | [95] | 2026 |
| FTO/$WO_3$/$FASnI_3$/$Cu_2O$/Au | 1.18 | 22.83 | 86.95 | 23.44 | [96] | 2024 |
| FTO/$C_{60}$/$FASnI_3$/Ag (HTL-free) | 0.87 | 27.86 | 81.0 | 19.63 | [97] | 2024 |
| FTO/$Sn(S_{0.92}Se_{0.08})_2$/$FASnI_3$/PTAA/Au | 1.2762 | 30.836 | 81.87 | 32.22 | [98] | 2025 |
| ***Simulation works — tin-perovskite bilayer*** | | | | | | |
| FTO/PCBM/$CsSnCl_3$/$CsSnI_3$/CFTS/Au | 1.05 | 32.09 | 88.54 | 30.02 | [9] | 2026 |
| ***Simulation works — related dual-absorber and tandem designs*** | | | | | | |
| FTO/$TiO_2$/$Cs_2AgBi_{0.75}Sb_{0.25}Br_6$/$FASnI_3$/$Cu_2O$/Au (2-terminal tandem) | 1.1402 | 27.886 | 88.74 | 28.22 | [81] | 2025 |
| FTO/PCBM/$CsGeI_2Br$/$FASnI_3$/PTAA/Au | 1.30 | 30.44 | 88.46 | 35.00 | [99] | 2026 |
| FTO/$SnO_2$/$Cs_2TiBr_6$/$La_2NiMnO_6$/GO/Au | 0.9158 | 43.47 | 83.85 | 33.38 | [100] | 2025 |
| FTO/$SrTiO_3$/$Cs_2TiI_6$/$Cs_4CuSb_2Cl_{12}$/CuSCN/C-doped C | 1.13 | 30.23 | 78.15 | 26.60 | [101] | 2025 |
| $Cs_2AgBiBr_6$/$AgBiS_2$ (2-terminal tandem) | 2.10 | 15.10 | 74.01 | 23.47 | [102] | 2026 |
| FTO/$SnS_2$/$Cs_2TiCl_6$/$Cs_2AgBiI_6$/$Sb_2S_3$/C | 1.39 | 26.06 | 90.24 | 32.72 | [83] | 2026 |
| $CuAgBeSnSe_4$/$FASnI_3$ (dual absorber) | 1.22 | 31.76 | 89.00 | 34.56 | [86] | 2025 |
| ***Proposed simulated device*** | | | | | | |
| ITO/$SnO_2$/$Rb_2AgBiBr_6$/$FASnI_3$/$Cu_2O$/Pt | 1.086 | 32.05 | 85.21 | 29.65 | This work | 2026 |

## 5. Experimental feasibility and prospective fabrication strategy

The proposed ITO/$SnO_2$/$Rb_2AgBiBr_6$/$FASnI_3$/$Cu_2O$/metal architecture comprises thin-film materials for which established or related deposition techniques provide a starting point for experimental realization. Fabrication could commence with commercially available ITO-coated glass, followed by the deposition of a compact $SnO_2$ electron-transport layer through low-temperature solution processing, a technique successfully employed in planar perovskite photovoltaics [44]. For the $Rb_2AgBiBr_6$ absorber, precursor-based solution processing followed by thermal annealing represents a prospective route, drawing on the successful fabrication of phase-pure films of the closely related $Cs_2AgBiBr_6$ double perovskite [103]. Alternatively, vacuum-assisted deposition could be explored to improve control over film thickness, stoichiometry, and surface morphology [104]. However, the processing conditions would require material-specific optimization to establish the phase purity and structural integrity of $Rb_2AgBiBr_6$.

The subsequent $FASnI_3$ layer could be deposited by solution processing under an inert atmosphere, employing solvent engineering and $SnF_2$-based additives to suppress $Sn^{2+}$ oxidation, mitigate excessive self-doping, and improve film morphology [30,105,106]. Particular attention should be paid to solvent compatibility, halide interdiffusion, and the preservation of the underlying $Rb_2AgBiBr_6$ film during sequential deposition. Considering the pronounced sensitivity to interfacial recombination identified in this study, controlling crystallization and passivating the absorber-absorber interface would be central to experimental realization. The $Cu_2O$ hole-transport layer could subsequently be deposited through carefully controlled reactive magnetron sputtering, for which deposition directly onto perovskite films has been experimentally demonstrated [107]. Minimizing deposition-induced damage and maintaining the desired copper oxidation state would be essential. Fabrication could be completed by vacuum evaporation of a suitable rear metal electrode, followed by encapsulation to limit environmental degradation.

Although these deposition strategies provide a plausible fabrication route, their sequential compatibility and the experimentally attainable material properties remain to be established. In particular, the formation of continuous 100-nm $Rb_2AgBiBr_6$ and 900-nm $FASnI_3$ absorber films, together with a low-defect mutual interface, represents a key experimental challenge. Structural and morphological characterization, spectroscopic determination of optical constants and band positions, and electrical assessment of carrier concentrations and recombination properties would be necessary to establish correspondence with the adopted simulation parameters. Subsequent J–V, EQE, and operational-stability measurements would enable assessment of the predicted photovoltaic performance and the practical viability of the proposed dual-absorber architecture.

## 6. Model limitations and future perspectives

The present investigation primarily focuses on the steady-state optoelectronic characteristics of the proposed dual-absorber architecture, providing physical insights into the interplay between material properties, interfacial recombination, and photovoltaic performance. Further refinement of the model through experimentally determined electronic and optical material parameters, and physically calibrated interface-recombination and contact parameters would enhance its quantitative predictive capabilities. Moreover, simultaneous multiparameter optimization could complement the present systematic parametric investigations and identify additional opportunities for performance enhancement. Future studies incorporating coupled ionic-electronic transport would extend the present framework towards understanding transient behaviour, current-voltage hysteresis, and operational stability [108]. Ultimately, experimental realization and characterization of the proposed architecture, supported by continued advances in thin-film processing and interface engineering, would represent a natural progression of the present work towards the development of efficient and stable lead-free dual-absorber solar cells.

## 7. Conclusion

This work presents a systematic computational investigation of a lead-free $Rb_2AgBiBr_6/FASnI_3$ dual-absorber perovskite solar cell with the configuration $ITO/SnO_2/Rb_2AgBiBr_6/FASnI_3/Cu_2O/Pt$, motivated by the complementary optoelectronic properties of inorganic double perovskites and tin-based perovskites. The numerical framework, implemented in Silvaco ATLAS and benchmarked against two experimentally demonstrated lead-free perovskite solar cells, enables a detailed assessment of the coupled optical and electrical processes governing device performance. Incorporating $FASnI_3$ beneath $Rb_2AgBiBr_6$ substantially enhances spectral utilization, increasing $J_{SC}$ from approximately 10.0 to 30.42 mA $cm^{-2}$, despite a reduction in $V_{OC}$. The simultaneous improvement in FF from 66.87% to 79.21% contributes to a substantial increase in PCE from 9.27% to 26.22%. Spatially resolved photogeneration and recombination profiles indicate substantial additional photogeneration in $FASnI_3$ and help explain the underlying trade-off between enhanced photon harvesting and photovoltage.

The parametric investigations reveal that the relative thicknesses and doping concentrations of the two absorbers are central to achieving a favorable balance between optical absorption, carrier transport, and recombination. A thinner $Rb_2AgBiBr_6$ layer combined with a thicker $FASnI_3$ layer and low acceptor concentrations is particularly favorable for photovoltaic performance. While adequate donor doping of $SnO_2$ is essential for minimizing transport-related losses, variations in $Cu_2O$ thickness and doping exert comparatively little influence. Defect sensitivity analyses identify bulk recombination within $FASnI_3$ and interfacial recombination at the $Rb_2AgBiBr_6/FASnI_3$ and $FASnI_3/Cu_2O$ junctions as the principal recombination-related constraints, highlighting the importance of absorber quality and selective interface passivation. Rear-contact analysis reveals that performance approaches saturation at work functions of 5.10–5.65 eV under the adopted contact model, while minimizing series resistance and maintaining sufficiently high shunt resistance are critical to mitigating power losses. Thermal analysis further reveals a decline in PCE with increasing operating temperature, primarily driven by reductions in $V_{OC}$ and FF, with an absolute efficiency temperature coefficient of -0.0616% per Kelvin. With the optimized material and device parameters, the proposed dual-absorber solar cell achieves a predicted $V_{OC}$ of 1.086 V, $J_{SC}$ of 32.05 mA $cm^{-2}$, FF of 85.21%, and PCE of 29.65% under standard operating conditions (AM1.5G, 1000 $Wm^{-2}$, and 300 K).

Future investigations should prioritize experimental realization of the proposed heterostructure, suppression of tin oxidation and excessive self-doping, and development of effective interface passivation strategies. Experimental assessment of optical response and operational stability, complemented by coupled ionic-electronic transport modelling, would further establish the practical merits of this architecture. Overall, the present work provides a device-physics-guided foundation for integrating inorganic double perovskites with tin-based absorbers, offering material selection and interface engineering guidelines for the development of efficient and stable lead-free perovskite photovoltaics.

## References

[1] M. Noman, Z. Khan, and S. T. Jan, “A comprehensive review on the advancements and challenges in perovskite solar cell technology,” *RSC Adv.*, vol. 14, pp. 5085–5131, 2024, doi: 10.1039/d3ra07518d.

[2] W. Ke and M. G. Kanatzidis, “Prospects for low-toxicity lead-free perovskite solar cells,” *Nat. Commun.*, vol. 10, art. no. 965, 2019, doi: 10.1038/s41467-019-08918-3.

[3] W. Shockley and H. J. Queisser, “Detailed balance limit of efficiency of p-n junction solar cells,” *J. Appl. Phys.*, vol. 32, no. 3, pp. 510–519, 1961, doi: 10.1063/1.1736034.

[4] T. Leijtens, K. A. Bush, R. Prasanna, and M. D. McGehee, “Opportunities and challenges for tandem solar cells using metal halide perovskite semiconductors,” *Nat. Energy*, vol. 3, no. 10, pp. 828–838, 2018, doi: 10.1038/s41560-018-0190-4.

[5] H. M. A. B. Farid and M. T. B. Kashem, “High-performance earth-abundant $Cu_2MnSnS_4/FeSi_2$ dual-absorber solar cells: Computational optimization using SCAPS-1D,” *Mater. Today Commun.*, vol. 56, art. no. 116040, 2026, doi: 10.1016/j.mtcomm.2026.116040.

[6] S. H. Cheragee, J. A. Akhi, M. Dev, M. M. Haque, A. Kabir, T. Hossain, M. T. Alam, and M. J. Alam, “Optimized non-toxic double absorber perovskite solar cell with efficiency beyond 33%,” *Results Opt.*, vol. 19, art. no. 100813, 2025, doi: 10.1016/j.rio.2025.100813.

[7] G. Vishnupriya and P. Sathya, “Computational study of a novel combination of dual-absorber structured perovskite solar cell with theoretical efficiency of 36.37%,” *Front. Energy Res.*, vol. 13, art. no. 1631201, 2025, doi: 10.3389/fenrg.2025.1631201.

[8] S. Islam, J. I. Chy, D. D. Ria, A. Bakkar, M. F. Hossain, A. Irfan, A. R. Chaudhry, and M. F. Rahman, “Next-generation dual absorber solar cell design with $Ca_3AsI_3$ and $Sr_3PBr_3$ perovskites and $MoO_3$ HTL achieves superior efficiency above 29%,” *Energy Adv.*, vol. 4, pp. 1383–1400, 2025, doi: 10.1039/d5ya00137d.

[9] H. Rajasekaran, T. Vasudevan, and L. Chen, “Numerical investigation of high-performance bilayer tin-based perovskite solar cells with SCAPS-1D,” *Mater. Adv.*, vol. 7, pp. 1884–1898, 2026, doi: 10.1039/d5ma01437a.

[10] A. Babayigit, A. Ethirajan, M. Muller, and B. Conings, “Toxicity of organometal halide perovskite solar cells,” *Nat. Mater.*, vol. 15, no. 3, pp. 247–251, 2016, doi: 10.1038/nmat4572.

[11] M. T. B. Kashem and S. A. Esha, “Advancing lead-free all-inorganic $NaSnCl_3$ based perovskite solar cell for high efficiency: Computational optimization of charge transport layers and material parameters,” *Mater. Today Commun.*, vol. 47, art. no. 113192, 2025, doi: 10.1016/j.mtcomm.2025.113192.

[12] M. S. Moed, A. A. Siddiquee, and M. T. B. Kashem, “Three-dimensional finite-element-based coupled optical-electrical modeling of $Cs_2AgBiBr_6$ double perovskite solar cells: Device-level optimization for enhanced efficiency,” *Sol. Energy Mater. Sol. Cells*, vol. 304, art. no. 114441, 2026, doi: 10.1016/j.solmat.2026.114441.

[13] G. Volonakis, M. R. Filip, A. A. Haghighirad, N. Sakai, B. Wenger, H. J. Snaith, and F. Giustino, “Lead-free halide double perovskites via heterovalent substitution of noble metals,” *J. Phys. Chem. Lett.*, vol. 7, no. 7, pp. 1254–1259, 2016, doi: 10.1021/acs.jpclett.6b00376.

[14] D. O. Obada, S. B. Akinpelu, S. A. Abolade, E. Okafor, A. M. Ukpong, S. R. Kumar, and A. Akande, “Lead-free double perovskites: A review of the structural, optoelectronic, mechanical, and thermoelectric properties derived from first-principles calculations, and materials design applicable for pedagogical purposes,” *Crystals*, vol. 14, no. 1, art. no. 86, 2024, doi: 10.3390/cryst14010086.

[15] A. H. Slavney, T. Hu, A. M. Lindenberg, and H. I. Karunadasa, “A bismuth-halide double perovskite with long carrier recombination lifetime for photovoltaic applications,” *J. Am. Chem. Soc.*, vol. 138, no. 7, pp. 2138–2141, 2016, doi: 10.1021/jacs.5b13294.

[16] A. Ullah, M. I. Khan, Ihtisham-ul-haq, B. S. Almutairi, D. B. N. AlResheedi, and J. R. Choi, “Bandgap engineering and enhancing optoelectronic performance of a lead-free double perovskite $Cs_2AgBiBr_6$ solar cell via Al doping,” *ACS Omega*, vol. 9, no. 16, pp. 18202–18211, 2024, doi: 10.1021/acsomega.3c10388.

[17] Z. Zhang, Q. Sun, Y. Lu, F. Lu, X. Mu, S.-H. Wei, and M. Sui, “Hydrogenated $Cs_2AgBiBr_6$ for significantly improved efficiency of lead-free inorganic double perovskite solar cell,” *Nat. Commun.*, vol. 13, art. no. 3397, 2022, doi: 10.1038/s41467-022-31016-w.

[18] M. R. Filip, S. Hillman, A. A. Haghighirad, H. J. Snaith, and F. Giustino, “Band gaps of the lead-free halide double perovskites $Cs_2BiAgCl_6$ and $Cs_2BiAgBr_6$ from theory and experiment,” *J. Phys. Chem. Lett.*, vol. 7, no. 13, pp. 2579–2585, 2016, doi: 10.1021/acs.jpclett.6b01041.

[19] C. N. Savory, A. Walsh, and D. O. Scanlon, “Can Pb-free halide double perovskites support high-efficiency solar cells?” *ACS Energy Lett.*, vol. 1, no. 5, pp. 949–955, 2016, doi: 10.1021/acsenergylett.6b00471.

[20] C. J. Bartel, C. Sutton, B. R. Goldsmith, R. Ouyang, C. B. Musgrave, L. M. Ghiringhelli, and M. Scheffler, “New tolerance factor to predict the stability of perovskite oxides and halides,” *Sci. Adv.*, vol. 5, no. 2, art. no. eaav0693, 2019, doi: 10.1126/sciadv.aav0693.

[21] D. J. Adams and S. V. Churakov, “Classification of perovskite structural types with dynamical octahedral tilting,” *IUCrJ*, vol. 10, no. 3, pp. 309–320, 2023, doi: 10.1107/S2052252523002208.

[22] A. Soultati, M. Tountas, K. K. Armadorou, A. R. bin Mohd Yusoff, M. Vasilopoulou, and M. K. Nazeeruddin, “Synthetic approaches for perovskite thin films and single-crystals,” *Energy Adv., vol. 2, no. 8, pp.* 1075–1115, 2023, doi: 10.1039/d3ya00098b.

[23] S. Hossain, F. R. Haroon, M. A. A. Munna, M. Y. H. Khan, M. M. Hossen, M. H. Mia, M. Rasheduzzaman, Y. Arafat, and M. Z. Hasan, “Engineering lead-free $Rb_2AgBiBr_6$ double perovskites: Linking materials properties with photovoltaic performance,” *Mater. Today Commun.*, vol. 57, art. no. 116628, 2026, doi: 10.1016/j.mtcomm.2026.116628.

[24] A. Ullah, M. Asad, Ihtisham-ul-haq, R. Ullah, M. Rafiq, A. Zulfiqar, and M. Atif, “High-efficiency lead-free $Rb_2AgBiBr_6$ perovskite solar cells: Computational design and optimization using DFT and SCAPS-1D simulations,” *J. Electron. Mater.*, vol. 55, no. 9, pp. 7715–7735, 2026, doi: 10.1007/s11664-026-12987-8.

[25] L. Yu and A. Zunger, “Identification of potential photovoltaic absorbers based on first-principles spectroscopic screening of materials,” *Phys. Rev. Lett.*, vol. 108, no. 6, art. no. 068701, 2012, doi: 10.1103/PhysRevLett.108.068701.

[26] R. L. Milot, G. E. Eperon, T. Green, H. J. Snaith, M. B. Johnston, and L. M. Herz, “Radiative monomolecular recombination boosts amplified spontaneous emission in $HC(NH_2)_2SnI_3$ perovskite films,” *J. Phys. Chem. Lett.*, vol. 7, no. 20, pp. 4178–4184, 2016, doi: 10.1021/acs.jpclett.6b02030.

[27] R. L. Milot, M. T. Klug, C. L. Davies, Z. Wang, H. Kraus, H. J. Snaith, M. B. Johnston, and L. M. Herz, “The effects of doping density and temperature on the optoelectronic properties of formamidinium tin triiodide thin films,” *Adv. Mater.*, vol. 30, no. 44, art. no. 1804506, 2018, doi: 10.1002/adma.201804506.

[28] Monika, S. Pachori, R. Agrawal, B. L. Choudhary, and A. S. Verma, “An efficient and stable lead-free organic–inorganic tin iodide perovskite for photovoltaic device: Progress and challenges,” *Energy Rep.*, vol. 8, pp. 5753–5763, 2022, doi: 10.1016/j.egyr.2022.03.183.

[29] N. K. Noel, S. D. Stranks, A. Abate, C. Wehrenfennig, S. Guarnera, A.-A. Haghighirad, A. Sadhanala, G. E. Eperon, S. K. Pathak, M. B. Johnston, A. Petrozza, L. M. Herz, and H. J. Snaith, “Lead-free organic-inorganic tin halide perovskites for photovoltaic applications,” *Energy Environ. Sci.*, vol. 7, no. 9, pp. 3061–3068, 2014, doi: 10.1039/c4ee01076k.

[30] T. Wu, X. Liu, X. Luo, H. Segawa, G. Tong, Y. Zhang, L. K. Ono, Y. Qi, and L. Han, “Heterogeneous $FASnI_3$ absorber with enhanced electric field for high-performance lead-free perovskite solar cells,” *Nano-Micro Lett.*, vol. 14, art. no. 99, 2022, doi: 10.1007/s40820-022-00842-4.

[31] P. Pandey, J. Ryu, H.-G. Lim, J. Kim, and D.-W. Kang, “Enhancing open-circuit voltage and fill factor in Sn-based perovskite solar cells: Challenges and opportunities for sustainable photovoltaics,” *SusMat*, vol. 5, no. 6, art. no. e70049, 2025, doi: 10.1002/sus2.70049.

[32] J. Hardy, H. Fiedler, and J. Kennedy, “A review on the current status and chemistry of tin halide perovskite films for photovoltaics,” *Prog. Mater. Sci.*, vol. 151, art. no. 101446, 2025, doi: 10.1016/j.pmatsci.2025.101446.

[33] T. J. Macdonald, L. Lanzetta, X. Liang, D. Ding, and S. A. Haque, “Engineering stable lead-free tin halide perovskite solar cells: Lessons from materials chemistry,” *Adv. Mater., vol. 35, no. 25, art.* no. 2206684, 2023, doi: 10.1002/adma.202206684.

[34] L. Lanzetta, T. Webb, N. Zibouche, X. Liang, D. Ding, G. Min, R. J. E. Westbrook, B. Gaggio, T. J. Macdonald, M. S. Islam, and S. A. Haque, “Degradation mechanism of hybrid tin-based perovskite solar cells and the critical role of tin (IV) iodide,” *Nat. Commun.*, vol. 12, art. no. 2853, 2021, doi: 10.1038/s41467-021-22864-z.

[35] E. Aktas, N. Rajamanickam, J. Pascual, S. Hu, M. H. Aldamasy, D. Di Girolamo, W. Li, G. Nasti, E. Martínez-Ferrero, A. Wakamiya, E. Palomares, and A. Abate, “Challenges and strategies toward long-term stability of lead-free tin-based perovskite solar cells,” *Commun. Mater.*, vol. 3, art. no. 104, 2022, doi: 10.1038/s43246-022-00327-2.

[36] J. Wen, Y. Zhao, P. Wu, Y. Liu, X. Zheng, R. Lin, S. Wan, K. Li, H. Luo, Y. Tian, L. Li, and H. Tan, “Heterojunction formed via 3D-to-2D perovskite conversion for photostable wide-bandgap perovskite solar cells,” *Nat. Commun.*, vol. 14, art. no. 7118, 2023, doi: 10.1038/s41467-023-43016-5.

[37] S.-W. Lee, S. Kim, S. Bae, K. Cho, T. Chung, L. E. Mundt, S. Lee, S. Park, H. Park, M. C. Schubert, S. W. Glunz, Y. Ko, Y. Jun, Y. Kang, H.-S. Lee, and D. Kim, “UV degradation and recovery of perovskite solar cells,” *Sci. Rep.*, vol. 6, art. no. 38150, 2016, doi: 10.1038/srep38150.

[38] S. Al-Shujaa, P. Zhao, D. He, B. Al-Anesi, Y. Feng, J. Xia, B. Zhang, and Y. Zhang, “Improving the efficiency and stability of perovskite solar cells by refining the perovskite-electron transport layer interface and shielding the absorber from UV effects,” *ACS Appl. Mater. Interfaces*, vol. 16, no. 22, pp. 28493–28504, 2024, doi: 10.1021/acsami.4c03329.

[39] A. Kowsar, S. C. Debnath, M. Shafayet-Ul-Islam, M. J. Hossain, M. Hossain, A. F. M. K. Chowdhury, G. Hashmi, and S. F. U. Farhad, “An overview of solar cell simulation tools,” *Sol. Energy Adv.*, vol. 5, art. no. 100077, 2025, doi: 10.1016/j.seja.2024.100077.

[40] M. Burgelman, P. Nollet, and S. Degrave, “Modelling polycrystalline semiconductor solar cells,” *Thin Solid Films*, vol. 361–362, pp. 527–532, 2000, doi: 10.1016/S0040-6090(99)00825-1.

[41] N. Fakhri, M. S. Naderi, S. G. Farkoush, S. SaeidNahaei, S.-N. Park, and S.-B. Rhee, “Simulation of perovskite solar cells optimized by the inverse planar method in SILVACO: 3D electrical and optical models,” *Energies*, vol. 14, no. 18, art. no. 5944, 2021, doi: 10.3390/en14185944.

[42] R. Kumar, P. Kanjariya, A. Abu-Jrai, N. Patil, M. S. Ab Yajid, J. Kaur, R. Singh, P. Vijaya Kumar, S. K. Shah, and M. R. Khairandish, “Addressing fabrication challenges in perovskite-silicon tandem solar cells with advanced simulation techniques,” *Mater. Renew. Sustain. Energy*, vol. 14, art. no. 18, 2025, doi: 10.1007/s40243-024-00284-5.

[43] H. Chen, D. Liu, Y. Wang, C. Wang, T. Zhang, P. Zhang, H. Sarvari, Z. Chen, and S. Li, “Enhanced performance of planar perovskite solar cells using low-temperature solution-processed Al-doped $SnO_2$ as electron transport layers,” *Nanoscale Res. Lett.*, vol. 12, art. no. 238, 2017, doi: 10.1186/s11671-017-1992-1.

[44] Q. Jiang, L. Zhang, H. Wang, X. Yang, J. Meng, H. Liu, Z. Yin, J. Wu, X. Zhang, and J. You, “Enhanced electron extraction using $SnO_2$ for high-efficiency planar-structure $HC(NH_2)_2PbI_3$-based perovskite solar cells,” *Nat. Energy*, vol. 2, art. no. 16177, 2017, doi: 10.1038/nenergy.2016.177.

[45] M. Stolterfoht, P. Caprioglio, C. M. Wolff, J. A. Márquez, J. Nordmann, S. Zhang, D. Rothhardt, U. Hörmann, Y. Amir, A. Redinger, L. Kegelmann, F. Zu, S. Albrecht, N. Koch, T. Kirchartz, M. Saliba, T. Unold, and D. Neher, “The impact of energy alignment and interfacial recombination on the internal and external open-circuit voltage of perovskite solar cells,” *Energy Environ. Sci.*, vol. 12, no. 9, pp. 2778–2788, 2019, doi: 10.1039/c9ee02020a.

[46] C. Zuo and L. Ding, “Solution-processed $Cu_2O$ and CuO as hole transport materials for efficient perovskite solar cells,” *Small*, vol. 11, no. 41, pp. 5528–5532, 2015, doi: 10.1002/smll.201501330.

[47] P. D. Borges, L. M. R. Scolfaro, H. W. Leite Alves, and E. F. da Silva Jr., “DFT study of the electronic, vibrational, and optical properties of $SnO_2$,” *Theor. Chem. Acc.*, vol. 126, no. 1–2, pp. 39–44, 2010, doi: 10.1007/s00214-009-0672-3.

[48] M. K. Tahir Malik, M. Fakhr-e-Alam, F. Ullah, S. M. Ramay, and M. Saleem, “Effect of strontium doping on structural, electronic, and optical properties of $Cu_2O$ by comparative analysis of DFT and experimental studies,” *Ceram. Int.*, vol. 51, no. 23, pp. 39269–39278, 2025, doi: 10.1016/j.ceramint.2025.06.164.

[49] J. Borah, S. Baruah, and S. Rajasekaran, “Device engineering of a novel lead-free solar cell architecture utilizing inorganic $CsSnCl_3$ and $CsSnI_3$ perovskite-based dual absorbers for sustainable powering of wireless networks,” *J. Electron. Mater.*, vol. 54, no. 2, pp. 944–961, 2025, doi: 10.1007/s11664-024-11605-9.

[50] R. Mosalanezhad, M. R. Shayesteh, and M. Pourahmadi, “Silvaco TCAD modeling, optical simulation, and optimization for high-current perovskite and u-CIGS tandem solar cells with efficiencies above 30%,” *Sci. Rep.*, vol. 16, art. no. 8611, 2026, doi: 10.1038/s41598-026-39816-6.

[51] Silvaco, *ATLAS User's Manual: Device Simulation Software*, Silvaco Inc., Santa Clara, CA, USA, Oct. 2004. [Online]. Available: https://www.eng.buffalo.edu/~wie/silvaco/atlas_user_manual.pdf (accessed Nov. 2026).

[52] D. L. Scharfetter and H. K. Gummel, “Large-signal analysis of a silicon Read diode oscillator,” *IEEE Trans. Electron Devices*, vol. 16, no. 1, pp. 64–77, 1969, doi: 10.1109/T-ED.1969.16566.

[53] J. W. Slotboom and H. C. de Graaff, “Measurements of bandgap narrowing in Si bipolar transistors,” *Solid-State Electron.*, vol. 19, no. 10, pp. 857–862, 1976, doi: 10.1016/0038-1101(76)90043-5.

[54] W. Shockley and W. T. Read, “Statistics of the recombinations of holes and electrons,” *Phys. Rev.*, vol. 87, no. 5, pp. 835–842, 1952, doi: 10.1103/PhysRev.87.835.

[55] R. N. Hall, “Electron-hole recombination in germanium,” *Phys. Rev.*, vol. 87, p. 387, 1952, doi: 10.1103/PhysRev.87.387.

[56] A. Barthel, S.-I. Sato, L. Sayre, J. Li, T. Nakamura, T. Ohshima, M. Imaizumi, and L. C. Hirst, “Open-circuit voltage degradation and trap-assisted tunneling in electron and proton-irradiated ultra-thin GaAs solar cells,” *J. Appl. Phys.*, vol. 135, no. 22, art. no. 224505, 2024, doi: 10.1063/5.0205238.

[57] G. A. M. Hurkx, D. B. M. Klaassen, and M. P. G. Knuvers, “A new recombination model for device simulation including tunneling,” *IEEE Trans. Electron Devices*, vol. 39, no. 2, pp. 331–338, 1992, doi: 10.1109/16.121690.

[58] C. M. Wolff, P. Caprioglio, M. Stolterfoht, and D. Neher, “Nonradiative recombination in perovskite solar cells: The role of interfaces,” *Adv. Mater.*, vol. 31, no. 52, art. no. 1902762, 2019, doi: 10.1002/adma.201902762.

[59] T. S. Sherkar, C. Momblona, L. Gil-Escrig, J. Ávila, M. Sessolo, H. J. Bolink, and L. J. A. Koster, “Recombination in perovskite solar cells: Significance of grain boundaries, interface traps, and defect ions,” *ACS Energy Lett.*, vol. 2, no. 5, pp. 1214–1222, 2017, doi: 10.1021/acsenergylett.7b00236.

[60] D. Kouklaki, S. Kazadzis, I.-P. Raptis, K. Papachristopoulou, I. Fountoulakis, and K. Eleftheratos, “Photovoltaic spectral responsivity and efficiency under different aerosol conditions,” *Energies*, vol. 16, no. 18, art. no. 6644, 2023, doi: 10.3390/en16186644.

[61] J. M. Álvarez, D. Alfonso-Corcuera, E. Roibás-Millán, J. Cubas, J. Cubero-Estalrrich, A. Gonzalez-Estrada, R. Jado-Puente, M. Sanabria-Pinzón, and S. Pindado, “Analytical modeling of current-voltage photovoltaic performance: An easy approach to solar panel behavior,” *Appl. Sci.*, vol. 11, no. 9, art. no. 4250, 2021, doi: 10.3390/app11094250.

[62] F. J. Berger, I. Poli, E. Aktas, S. Martani, D. Meggiolaro, L. Gregori, M. D. Albaqami, A. Abate, F. De Angelis, and A. Petrozza, “How halide alloying influences the optoelectronic quality in tin-halide perovskite solar absorbers,” *ACS Energy Lett.*, vol. 8, pp. 3876–3882, 2023, doi: 10.1021/acsenergylett.3c01241.

[63] T. Handa, A. Wakamiya, and Y. Kanemitsu, “Photophysics of lead-free tin halide perovskite films and solar cells,” *APL Mater.*, vol. 7, art. no. 080903, 2019, doi: 10.1063/1.5109704.

[64] R. Saive, “Light trapping in thin silicon solar cells: A review on fundamentals and technologies,” *Prog. Photovolt.: Res. Appl.*, vol. 29, no. 10, pp. 1125–1137, 2021, doi: 10.1002/pip.3440.

[65] M. Z. Kabir, “Analytical model for current-voltage characteristics in perovskite solar cells incorporating bulk and surface recombination,” *Micromachines*, vol. 15, no. 8, art. no. 972, 2024, doi: 10.3390/mi15080972.

[66] G. Nasti and A. Abate, “Tin halide perovskite ($ASnX_3$) solar cells: A comprehensive guide toward the highest power conversion efficiency,” *Adv. Energy Mater.*, vol. 10, no. 13, art. no. 1902467, 2020, doi: 10.1002/aenm.201902467.

[67] Y. Gan, G. Qiu, C. Yan, Z. Zeng, B. Qin, X. Bi, and Y. Liu, “Numerical analysis on the effect of the conduction band offset in Dion-Jacobson perovskite solar cells,” *Energies*, vol. 16, no. 23, art. no. 7889, 2023, doi: 10.3390/en16237889.

[68] Y. Kuang, V. Zardetto, R. van Gils, S. Karwal, D. Koushik, M. A. Verheijen, L. E. Black, C. Weijtens, S. Veenstra, R. Andriessen, W. M. M. Kessels, and M. Creatore, “Low-temperature plasma-assisted atomic-layer-deposited $SnO_2$ as an electron transport layer in planar perovskite solar cells,” *ACS Appl. Mater. Interfaces*, vol. 10, no. 36, pp. 30367–30378, 2018, doi: 10.1021/acsami.8b09515.

[69] A. L. Pellegrino, F. Lo Presti, E. Smecca, S. Valastro, G. Greco, S. Di Franco, F. Roccaforte, A. Alberti, and G. Malandrino, “A low temperature growth of $Cu_2O$ thin films as hole transporting material for perovskite solar cells,” *Materials*, vol. 15, no. 21, art. no. 7790, 2022, doi: 10.3390/ma15217790.

[70] E. Aydin, M. De Bastiani, and S. De Wolf, “Defect and contact passivation for perovskite solar cells,” *Adv. Mater.*, vol. 31, art. no. 1900428, 2019, doi: 10.1002/adma.201900428.

[71] S. D. Stranks, G. E. Eperon, G. Grancini, C. Menelaou, M. J. P. Alcocer, T. Leijtens, L. M. Herz, A. Petrozza, and H. J. Snaith, “Electron-hole diffusion lengths exceeding 1 micrometer in an organometal trihalide perovskite absorber,” *Science*, vol. 342, no. 6156, pp. 341–344, 2013, doi: 10.1126/science.1243982.

[72] L. M. Herz, “Charge-carrier mobilities in metal halide perovskites: Fundamental mechanisms and limits,” *ACS Energy Lett.*, vol. 2, no. 7, pp. 1539–1548, 2017, doi: 10.1021/acsenergylett.7b00276.

[73] R. J. E. Westbrook, M. Taddei, R. Giridharagopal, M. Jiang, S. M. Gallagher, K. N. Guye, A. I. Warga, S. A. Haque, and D. S. Ginger, “Local background hole density drives nonradiative recombination in tin halide perovskites,” *ACS Energy Lett.*, vol. 9, no. 2, pp. 732–739, 2024, doi: 10.1021/acsenergylett.3c02701.

[74] P. Caprioglio, J. A. Smith, R. D. J. Oliver, A. Dasgupta, S. Choudhary, M. D. Farrar, A. J. Ramadan, Y.-H. Lin, M. G. Christoforo, J. M. Ball, J. Diekmann, J. Thiesbrummel, K.-A. Zaininger, X. Shen, M. B. Johnston, D. Neher, M. Stolterfoht, and H. J. Snaith, “Open-circuit and short-circuit loss management in wide-gap perovskite p-i-n solar cells,” *Nat. Commun.*, vol. 14, art. no. 932, 2023, doi: 10.1038/s41467-023-36141-8.

[75] S. M. Sze and K. K. Ng, *Physics of Semiconductor Devices*, 3rd ed. Hoboken, NJ, USA: Wiley-Interscience, 2007, doi: 10.1002/0470068329.

[76] M. Yamaguchi, F. Dimroth, N. J. Ekins-Daukes, N. Kojima, and Y. Ohshita, “Overview and loss analysis of III-V single-junction and multi-junction solar cells,” *EPJ Photovolt.*, vol. 13, art. no. 22, 2022, doi: 10.1051/epjpv/2022020.

[77] Y. Ma, J. Liu, J. Huang, and W. Deng, “An analytical algorithm for extracting model parameters in a lumped-parameter equivalent circuit of solar cells,” *Energies*, vol. 15, no. 6, art. no. 2221, 2022, doi: 10.3390/en15062221.

[78] M. A. Green, “General temperature dependence of solar cell performance and implications for device modelling,” *Prog. Photovolt.: Res. Appl.*, vol. 11, no. 5, pp. 333–340, 2003, doi: 10.1002/pip.496.

[79] M. A. Green, “Solar cell fill factors: General graph and empirical expressions,” *Solid-State Electron.*, vol. 24, pp. 788–789, 1981, doi: 10.1016/0038-1101(81)90062-9.

[80] O. Almora, D. Baran, G. C. Bazan, C. Berger, C. I. Cabrera, K. R. Catchpole, S. Erten-Ela, F. Guo, J. Hauch, A. W. Y. Ho-Baillie, T. J. Jacobsson, R. A. J. Janssen, T. Kirchartz, N. Kopidakis, Y. Li, M. A. Loi, R. R. Lunt, X. Mathew, M. D. McGehee, J. Min, D. B. Mitzi, M. K. Nazeeruddin, J. Nelson, A. F. Nogueira, U. W. Paetzold, N.-G. Park, B. P. Rand, U. Rau, H. J. Snaith, E. Unger, L. Vaillant-Roca, H.-L. Yip, and C. J. Brabec, “Device performance of emerging photovoltaic materials (Version 1),” *Adv. Energy Mater.*, vol. 11, no. 11, art. no. 2002774, 2021, doi: 10.1002/aenm.202002774.

[81] S. B. Almahsen and G. A. Al-Dahash, “High-efficiency lead-free all-perovskite tandem solar cells achieving 28.22% power conversion efficiency: A $Cs_2AgBi_{0.75}Sb_{0.25}Br_6/FASnI_3$ heterostructure design,” *Results Opt.*, vol. 21, art. no. 100882, 2025, doi: 10.1016/j.rio.2025.100882.

[82] A. H. Mehedi, M. M. Haque, and M. S. Islam, “Numerical modeling and performance optimization of $Rb_2LiInBr_6/MASnI_3$ double-absorber perovskite solar cells for next-generation photovoltaics,” *Discov. Appl. Sci.*, vol. 8, art. no. 1158, 2026, doi: 10.1007/s42452-026-09106-x.

[83] S. Elewa, N. F. F. Areed, B. Yousif, and M. E. A. Abo-Elsoud, “Machine learning prediction of dual absorber lead-free perovskite solar cells for boosting PCE,” *Sci. Rep.*, vol. 16, art. no. 16027, 2026, doi: 10.1038/s41598-026-51970-5.

[84] U. Paul and A. Khaleque, “Interface-engineered eco-friendly $Cs_2AgInBr_5Cl/MASnBr_3$ based perovskite solar cell achieving high efficiency and enhanced stability,” *Next Mater.*, vol. 12, art. no. 102383, 2026, doi: 10.1016/j.nxmate.2026.102383.

[85] M. R. Hasan, M. M. Haque, and M. S. Islam, “Design and optimization of lead-free double-absorber perovskite solar cells using $Cs_2PtI_6$ and $Cs_2TiI_6$,” *Mater. Des.*, vol. 265, art. no. 115962, 2026, doi: 10.1016/j.matdes.2026.115962.

[86] M. R. B. Thoha, M. M. Haque, and M. E. Ali, “Modeling of a novel $CuAgBeSnSe_4/FASnI_3$-based perovskite solar cell with optimized device parameters,” *Results Eng.*, vol. 28, art. no. 108103, 2025, doi: 10.1016/j.rineng.2025.108103.

[87] M. M. Hasan, M. A. Siddika, M. F. Ali, M. R. I. Sheikh, A. Al Mamun, and M. J. Hossen, “Next-generation lead-free solar cells with $MASnBr_3/ZnSnN_2$ dual absorbers for high efficiency,” *Front. Mater., vol. 12, art. no. 1652733, 2025*, doi: 10.3389/fmats.2025.1652733.

[88] M. F. Rahman, R. Akter, M. F. Hossain, N. Badi, and A. Irfan, “Unraveling a novel $CsSnI_3$ and $CsSnGeI_3$ double absorber perovskite solar cell,” *Int. J. Energy Res.*, vol. 2025, art. no. 1804390, 2025, doi: 10.1155/er/1804390.

[89] V. Gopinathan and S. Pichandi, “Enhanced performance of a lead-free double perovskite solar cell using the dual absorber architecture and D-PBTTT-14 as hole transport layer: A SCAPS study,” *Front. Phys.*, vol. 14, art. no. 1914997, 2026, doi: 10.3389/fphy.2026.1914997.

[90] B. Sultana, M. M. Mia, L. B. Farhat, A. Brahmia, O. Saidani, M. F. Rahman, and R. Paul, “Introducing a sustainable novel double absorber perovskite solar cell using $CsSnI_3$ and $La_2NiMnO_6$: A strategy to achieve 32.73% efficiency,” *Int. J. Energy Res.*, 2025, doi: 10.1155/er/6693434.

[91] C. Wu, Q. Zhang, Y. Liu, W. Luo, X. Guo, Z. Huang, H. Ting, W. Sun, X. Zhong, S. Wei, S. Wang, Z. Chen, and L. Xiao, “The dawn of lead-free perovskite solar cell: Highly stable double perovskite $Cs_2AgBiBr_6$ film,” *Adv. Sci.*, vol. 5, art. no. 1700759, 2018, doi: 10.1002/advs.201700759.

[92] Y. Yin, X. Zhang, H. N. Nam, Q. M. Phung, K. Yuan, B. Li, F. Kong, A. Alowasheeir, B. Wang, L. Li, and Y. Yamauchi, “Enhanced efficiency and stability of tin halide perovskite solar cells through MOF integration,” *Small*, 2025, doi: 10.1002/smll.202411346.

[93] Ihtisham-ul-haq, M. I. Khan, A. Ullah, A. Mujtaba, B. S. Almutairi, W. Shahid, A. Ali, and J. R. Choi, “Bandgap reduction and efficiency enhancement in $Cs_2AgBiBr_6$ double perovskite solar cells through gallium substitution,” *RSC Adv., vol. 14, no. 8, pp. 5440–5448, 2024,* doi: 10.1039/d3ra08965g.

[94] H. Sabbah, Z. Abdel Baki, R. Mezher, and J. Arayro, “SCAPS-1D modeling of hydrogenated lead-free $Cs_2AgBiBr_6$ double perovskite solar cells with a remarkable efficiency of 26.3%,” *Nanomaterials,* 2024, doi: 10.3390/nano14010048.

[95] Z. Wang, Y. Wang, B. Hu, C. Zheng, J. Qu, Y. Zhang, and Q. Zhang, “Comparative performance analysis of lead-free perovskite solar cells based on $FASnI_3$, $CsSnI_3$, $KGeCl_3$, and $CsGeI_3$ absorbers with optimized charge transport layers,” *RSC Adv.*, vol. 16, p. 44365, 2026, doi: 10.1039/d6ra02463g.

[96] K. Dixit and G. Ahmad, “Study of high efficiency lead free $FASnI_3$ perovskite solar cell with $WO_3$ ETL and $Cu_2O$ HTL using numerical analysis,” *Indian J. Pure Appl. Phys.*, vol. 62, no. 7, pp. 553–561, 2024, doi: 10.56042/ijpap.v62i7.8644.

[97] T. AlZoubi, W. J. Kadhem, M. Al Gharram, G. Makhadmeh, M. A. O. Abdelfattah, A. Abuelsamen, A. M. AL-Diabat, O. Abu Noqta, B. Lazarevic, S. H. Zyoud, and B. Mourched, “Advanced optoelectronic modeling and optimization of HTL-free $FASnI_3/C_{60}$ perovskite solar cell architecture for superior performance,” *Nanomaterials*, 2024, doi: 10.3390/nano14121062.

[98] A. A. Verma and D. K. Dwivedi, “Revolutionizing environment friendly $FASnI_3$ perovskite solar cells with pioneering selenium doped metal chalcogenide charge transport layer unlocking 32% efficiency,” *Sci. Rep.*, 2025, doi: 10.1038/s41598-025-93786-9.

[99] M. A. Morshed, M. A. Mannan, and M. R. Hazari, “Numerical simulation and optimization of lead-free $CsGeI_2Br/FASnI_3$ dual-absorber perovskite solar cell with organic charge transport layer,” *AIUB J. Sci. Eng.*, vol. 25, no. 1, 2026, doi: 10.53799/sj1pdd74.

[100] S. H. Cheragee, J. A. Akhi, M. M. Tarek, M. T. Alam, and M. J. Alam, “Simulation of lead-free double-absorber solar cell using $Cs_2TiBr_6/La_2NiMnO_6$ over 33% efficiency,” *IET Optoelectron.*, 2025, doi: 10.1049/ote2.70013.

[101] X. Li, Y. Fang, and J. Zhao, “Optimizing inorganic $Cs_4CuSb_2Cl_{12}/Cs_2TiI_6$ dual-absorber solar cells: SCAPS-1D simulations and machine learning,” *Nanomaterials*, 2025, doi: 10.3390/nano15161245.

[102] K. Kumar, S. Shahnewaz, and M. Hossain, “Design and optimization of $Cs_2AgBiBr_6/AgBiS_2$ two-terminal tandem solar cells for high-efficiency lead-free photovoltaics,” *ACS Omega*, vol. 11, pp. 55153–55163, 2026, doi: 10.1021/acsomega.6c02691.

[103] E. Greul, M. L. Petrus, A. Binek, P. Docampo, and T. Bein, “Highly stable, phase pure $Cs_2AgBiBr_6$ double perovskite thin films for optoelectronic applications,” *J. Mater. Chem. A*, vol. 5, no. 37, pp. 19972–19981, 2017, doi: 10.1039/c7ta06816f.

[104] P. Fan, H.-X. Peng, Z.-H. Zheng, Z.-H. Chen, S.-J. Tan, X.-Y. Chen, Y.-D. Luo, Z.-H. Su, J.-T. Luo, and G.-X. Liang, “Single-source vapor-deposited $Cs_2AgBiBr_6$ thin films for lead-free perovskite solar cells,” *Nanomaterials*, vol. 9, no. 12, art. no. 1760, 2019, doi: 10.3390/nano9121760.

[105] J. Pascual, M. Flatken, R. Félix, G. Li, S.-H. Turren-Cruz, M. H. Aldamasy, C. Hartmann, M. Li, D. Di Girolamo, G. Nasti, E. Hüsam, R. G. Wilks, A. Dallmann, M. Bär, A. Hoell, and A. Abate, “Fluoride chemistry in tin halide perovskites,” *Angew. Chem. Int. Ed.*, vol. 60, no. 39, pp. 21583–21591, 2021, doi: 10.1002/anie.202107599.

[106] J. Zillner, H.-G. Boyen, P. Schulz, J. Hanisch, N. Gauquelin, J. Verbeeck, J. Küffner, D. Desta, L. Eisele, E. Ahlswede, and M. Powalla, “The role of $SnF_2$ additive on interface formation in all lead-free $FASnI_3$ perovskite solar cells,” *Adv. Funct. Mater.*, vol. 32, no. 28, art. no. 2109649, 2022, doi: 10.1002/adfm.202109649.

[107] T.-H. Chuang, Y.-H. Chen, S. Sakalley, W.-C. Cheng, C. K. Chan, C.-P. Chen, and S.-C. Chen, “Highly stable and enhanced performance of p-i-n perovskite solar cells via cuprous oxide hole-transport layers,” *Nanomaterials*, vol. 13, no. 8, art. no. 1363, 2023, doi: 10.3390/nano13081363.

[108] C. Eames, J. M. Frost, P. R. F. Barnes, B. C. O’Regan, A. Walsh, and M. S. Islam, “Ionic transport in hybrid lead iodide perovskite solar cells,” *Nat. Commun.*, vol. 6, art. no. 7497, 2015, doi: 10.1038/ncomms8497.